\ifdefined\pdfminorversion
\fi
\documentclass[11pt]{article}
\usepackage{lmodern}

\usepackage[margin=1in]{geometry}
\usepackage[T1]{fontenc}
\usepackage[utf8]{inputenc}
\usepackage{setspace}
\usepackage{amsmath,amssymb,amsfonts,bm}
\usepackage{mathtools}

\usepackage{graphicx}

\usepackage{booktabs}
\usepackage{multirow}
\usepackage{adjustbox}
\usepackage{microtype}
\usepackage{xurl}
\usepackage{xcolor}
\usepackage[numbers,sort&compress]{natbib}

\usepackage{amsthm}
\usepackage{subcaption}

\newtheorem{proposition}{Supplementary Proposition}
\usepackage[colorlinks=true,linkcolor=blue!60!black,citecolor=blue!60!black,urlcolor=blue!60!black]{hyperref}

\newcommand{\affil}[1]{\textsuperscript{#1}}
\newcommand{\ket}[1]{\lvert #1 \rangle}

\begin{document}

\begin{center}

{\LARGE\bfseries Quantum-kernel diagnostics for
multivariate time-series forecasting\par}

\vspace{1em}

{\large
Bruna G.\ M.\ Ara\'ujo\affil{1,*},
Jenny Holzbauer\affil{2},
Mitchell Bordelon\affil{2},
Jean Utke\affil{2},
and David E.\ Bernal Neira\affil{1,*}\par
}

\vspace{0.6em}

{\small
\affil{1}Davidson School of Chemical Engineering,
Purdue University, West Lafayette, Indiana 47907, USA\\

\affil{2}Allstate Insurance Company, USA\\

\affil{*}Correspondence:
\href{mailto:bruna.gabriellyma@gmail.com}
{bruna.gabriellyma@gmail.com};
\href{mailto:dbernaln@purdue.edu}
{dbernaln@purdue.edu}\\

ORCID:
B.G.M.A.~\href{https://orcid.org/0000-0001-9729-6001}
{0000-0001-9729-6001};
J.H.~\href{https://orcid.org/0009-0004-4445-0377}
{0009-0004-4445-0377};
M.B.~\href{https://orcid.org/0000-0001-5611-5315}
{0000-0001-5611-5315};\\

J.U.~\href{https://orcid.org/0000-0002-3377-1990}
{0000-0002-3377-1990};
D.E.B.N.~\href{https://orcid.org/0000-0002-8308-5016}
{0000-0002-8308-5016}
}

\end{center}

\vspace{0.8em}


\begin{abstract}
\noindent
Quantum kernel methods map classical data into high-dimensional quantum state spaces for prediction, and geometric diagnostics have been proposed to screen promising circuits before training.
Geometric difference measures how strongly a quantum similarity matrix departs from a classical reference, yet its reliability on real-world time series under regularization and hardware noise remains unclear.
Here we show across five electricity markets, multi-season tests, and IBM superconducting processors that geometric difference fails to rank time-series forecasters and inverts against accuracy when regularized or minimized over rich classical kernel families.
Spectral bounds and synthetic controls link this inversion to unit-diagonal trace conservation and exponential quantum-state concentration, whereas target-aware alignment preserves shortlist quality and a Weyl bound with finite-shot and Bloch-vector diagnostics quantifies how measurement perturbations inflate geometric difference without degrading accuracy.
These results establish target-subspace alignment, temporal baselines, and perturbation checks as essential foundations for evaluating quantum kernels on sequential data.
\end{abstract}

\section*{Introduction}

Kernel methods measure similarity between inputs through inner products in a high-dimensional feature space and pair the resulting pairwise similarity matrix (the Gram matrix) with classical learners such as support-vector regression (SVR), kernel ridge regression (KRR), and Gaussian processes~\cite{scholkopf2001learning,rasmussen2006gaussian}.
Quantum kernel methods embed classical inputs into quantum states in a complex vector space (a Hilbert space) and construct similarity matrices from state overlaps or local expectation values~\cite{Havlicek2019,Schuld2019,Schuld2021,Cerezo2022}.
Because evaluating quantum Gram matrices across large circuit libraries is computationally expensive~\cite{Thanasilp2024}, pre-training diagnostics have been widely proposed to screen candidate encodings before model fitting~\cite{Huang2021,Kubler2021,DiMarcantonio2023QuASK,Hubregtsen2022,Tung2026Qmes,Wadhwa2026QBET,Bhowmick2026QBETBlog}.
In particular, Reference ~\cite{Huang2021} introduced the unregularized geometric difference $g_{\mathrm{CQ}}$ as a worst-case model-complexity bound establishing a necessary condition for large classical-to-quantum complexity separation, whereas applied workflows~\cite{DiMarcantonio2023QuASK,pennylane_demo} frequently repurpose its numerically regularized form $g_\epsilon$ as a target-free ranking score.

Evaluating geometric pre-screening on time-series forecasting introduces structure that static, independent classification benchmarks omit.
Many real-world time series, such as hourly electricity prices and demand, exhibit strong autocorrelation, daily and weekly periodicity, and regime shifts, so candidate quantum kernels must be evaluated alongside temporal persistence, seasonal, and linear baselines~\cite{Hyndman2021,zengAreTransformersEffective2023,wangTimeXerEmpoweringTransformers2024} without discretizing continuous targets into class labels~\cite{garcia2013discretization}.
Recent studies show that quantum-kernel benchmarks depend sensitively on classical hyperparameter tuning and bandwidth scaling~\cite{Bowles2024,Egginger2024,Schnabel2025}, that well-generalizing fidelity kernels often exhibit shrinking geometric difference as qubit counts grow~\cite{Slattery2023}, that bandwidth-tuned quantum kernels can closely track classical radial-basis-function (RBF) and polynomial kernels~\cite{FlorezAblan2025}, and that large regularized geometric differences need not predict walk-forward financial forecasting skill~\cite{Shen2026Stock}.
Parallel work has applied quantum kernels and reservoir models to continuous regression, utility load, solar irradiance, geospatial series, and chaotic dynamics~\cite{Paine2023,Kobayashi2024QRC,chittoorQuLTSFLongTermTime2025,Aaraba2024QuaCK,Jones2024Benchmarking,tripathy2026seasonal,polche2026hybridquantumclassicalmachinelearning,MechicheAlami2025QFT,Wang2026StructuredQK}, alongside finite-shot Gram reconstruction on superconducting hardware~\cite{Wang2021NISQ,Miroszewski2024Shots,Sipakov2026HardwareQK}.
What remains missing is a mechanistic account of how quantum kernel geometry, exponential state concentration, target-subspace alignment, and superconducting hardware noise interact when pre-training diagnostics are applied to real-world forecasting tasks.

\begin{figure}[tbp]
  \centering
  \includegraphics[width=\textwidth]{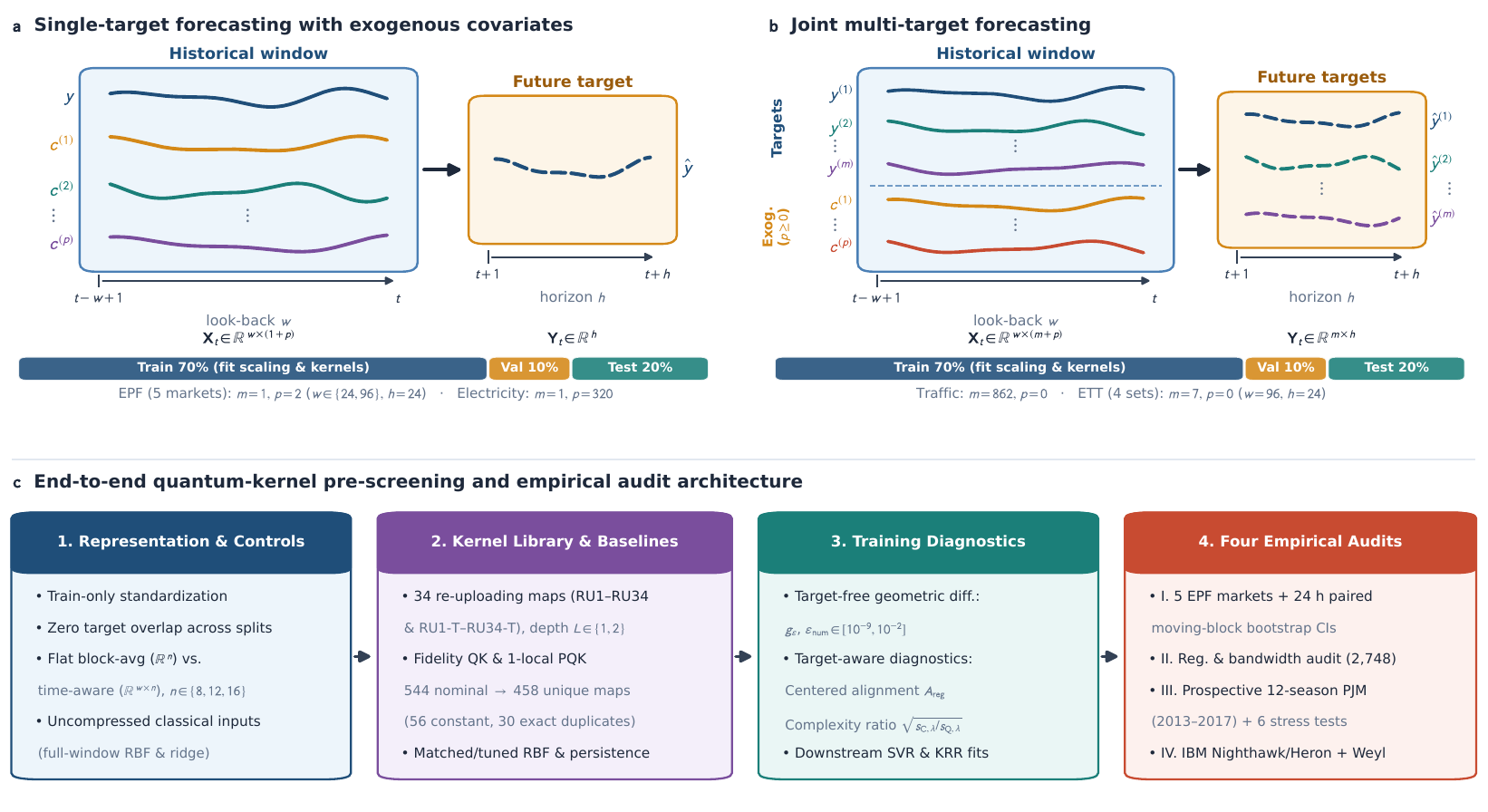}
  \caption{\textbf{Chronological multivariate forecasting formulations and end-to-end quantum-kernel evaluation architecture.}
  Both task families follow TimeXer~\cite{wangTimeXerEmpoweringTransformers2024} under strict chronological 70\%/10\%/20\% splitting with train-only standardization and zero target overlap across partition boundaries (schematic trajectories).
  \textbf{a}, Single-target forecasting with exogenous covariates ($m=1$ target, $p$ covariates, look-back window $w$, forecast horizon $h$) used across five electricity-price forecasting (EPF) markets (PJM, NP, BE, FR, and DE; $p=2$, $w\in\{24,96\}$ hours, $h=24$ hours) and the Electricity benchmark ($p=320$).
  \textbf{b}, Joint multi-target forecasting used for the out-of-domain Traffic ($m=862$, $p=0$) and Electricity Transformer Temperature (ETT; $m=7$, $p=0$) benchmarks over $h=24$ steps.
  \textbf{c}, End-to-end workflow linking dimension matching and uncompressed classical controls, 34 data re-uploading circuits across fidelity (QK) and one-local projected (PQK) families (458 distinct active kernels after removing 56 constant and 30 duplicate-fidelity entries), target-free geometric difference ($g_\epsilon$) versus target-aware diagnostics (centered regression alignment $A_{\mathrm{reg}}$ and realized classical-to-quantum model complexity ratio $\sqrt{s_{\mathrm{C},\lambda}/s_{\mathrm{Q},\lambda}}$ at KRR regularization $\lambda=10^{-2}$}), and four empirical studies spanning five EPF markets, regularization sensitivity, 12-season prospective PJM validation, and IBM hardware execution.
  \label{fig:forecasting_formulations}
\end{figure}

Here we establish the theoretical mechanism and empirical scope of quantum-kernel diagnostics for time-series forecasting across statevector simulations and IBM superconducting processors (Fig.~\ref{fig:forecasting_formulations}).
First, we derive deterministic spectral bounds linking unit-diagonal trace conservation and exponential Hilbert-space concentration~\cite{Thanasilp2024} to regularized geometric difference $g_\epsilon$, showing why raising regularization or expanding the classical reference to a 20-kernel convex hull ($g_{\epsilon,\mathrm{MKL}}$) favors concentrated, poorly aligned quantum circuits on smooth targets while controlled synthetic benchmarks restore positive ranking within a matched encoding library when targets reside in a quantum tail subspace.
Second, we quantify the gap between retrospective and prospective quantum forecasting across 34 data re-uploading circuits, five electricity markets, 12 multi-season PJM blocks, and six higher-dimensional benchmarks, demonstrating how temporal persistence baselines narrow retrospective gains and prospective validation eliminates them across strictly out-of-sample seasonal blocks while characterizing where target-aware centered regression alignment ($A_{\mathrm{reg}}$) succeeds as a shortlist filter.
Third, we combine superconducting hardware executions on IBM Nighthawk R2 and Heron R2 processors with a two-sided Weyl spectral perturbation bound, finite-shot simulations, and Bloch-vector diagnostics to quantify how finite sampling and localized, input-dependent measurement residuals inflate $g_\epsilon$ despite stable forecasting accuracy, exposing a direct tradeoff between measurement stability and diagnostic ranking fidelity.

\section*{Results}

\subsection*{Matched baselines and paired uncertainty narrow retrospective quantum gains}

Before evaluating pre-training diagnostics, we establish how much quantum kernels improve forecasting accuracy once realistic classical and temporal controls are enforced.
We study short-term electricity price forecasting (EPF) across five hourly markets: Pennsylvania--New Jersey--Maryland (PJM), Nord Pool (NP), Belgium (BE), France (FR), and Germany (DE)~\cite{Lago2021EPF,wangTimeXerEmpoweringTransformers2024}.
Each series combines 500 consecutive hourly prices with two exogenous load or generation forecasts, split chronologically 70\%/10\%/20\% into training, validation, and held-out test partitions (Fig.~\ref{fig:forecasting_formulations}).
In every market, we use historical look-back windows of length $w\in\{24,96\}$ hours to predict a fixed forecast horizon of $h=24$ hours across 34 data re-uploading circuits (RU1--RU34) that alternate input-dependent rotations with entangling gates across $L\in\{1,2\}$ layers~\cite{PerezSalinas2020}, evaluated at $n\in\{8,12\}$ qubits under SVR and KRR (Methods; Supplementary Note~1; Supplementary Tables~1 and~3--5; Supplementary Figs.~1--3).
We compare flat encoding, which averages $n$ contiguous blocks of the flattened $w(m+p)$-coordinate historical window ($m=1$ price target and $p=2$ covariates) onto $n$ qubits once per layer, with time-aware encoding (RU1-T--RU34-T), which encodes each of the $w$ historical steps sequentially with a relative temporal phase marker and scales circuit depth linearly with $w$.
From each prepared state $\ket{\psi(\mathbf{x})}$, we construct two unit-diagonal kernel families: global fidelity quantum kernels (QK) given by squared state overlaps $k_{\mathrm{QK}}(\mathbf{x}_i,\mathbf{x}_j)=|\langle\psi(\mathbf{x}_i)\mid\psi(\mathbf{x}_j)\rangle|^2$, and one-local projected quantum kernels (PQK) defined as RBF similarities over concatenated single-qubit Pauli Bloch vectors $\mathbf{r}_q(\mathbf{x})=(\langle X_q\rangle_{\mathbf{x}},\langle Y_q\rangle_{\mathbf{x}},\langle Z_q\rangle_{\mathbf{x}})\in\mathbb{R}^3$.
This grid yields $34\text{ circuits}\times 2\text{ encodings}\times 2\text{ widths}\times 2\text{ depths}\times 2\text{ kernel families}=544$ nominal configurations per market and look-back window.
Of these 544 configurations, 56 collapse to a constant all-ones similarity matrix because the circuit preserves $\ket{0}^{\otimes n}$ up to a global phase.
Another 30 fidelity configurations duplicate a distinct circuit exactly because a fixed terminal entangling unitary $W$ applied after the last data upload maps the pre-$W$ state $\ket{\phi(\mathbf{x})}$ to the final prepared state $\ket{\psi(\mathbf{x})}=W\ket{\phi(\mathbf{x})}$, cancelling inside fidelity overlaps ($|\langle\phi(\mathbf{x}_i)|W^\dagger W|\phi(\mathbf{x}_j)\rangle|^2=|\langle\phi(\mathbf{x}_i)\mid\phi(\mathbf{x}_j)\rangle|^2$) while still transforming single-qubit Bloch vectors in PQK (Supplementary Note~1).
Removing these degenerate entries leaves 458 distinct active kernels (212 flat and 246 time-aware) without altering any reported PJM winner.

Retrospective comparisons against a single fixed-bandwidth RBF kernel overstate quantum forecasting gains, because simple temporal baselines and paired uncertainty eliminate almost all positive margins (Table~\ref{tab:strict_temporal_screening}).
When selecting the highest test $R^2$ across the circuit library against a fixed RBF reference alone, quantum kernels post positive point margins in seven of ten market--regressor combinations (Supplementary Fig.~4).
Adding target-only temporal persistence rules (24-hour daily and 168-hour weekly lags) on the 77 common held-out 24-hour test origins reduces that count to four of ten pairs on point estimates (PJM SVR, PJM KRR, NP SVR, and DE SVR) and zero of ten at $w=96$ hours (Supplementary Tables~13--15).
Notably, BE and FR prices exhibit a Pearson linear correlation of $r=0.999$ with identical exogenous series across the 500 shared hours; in both markets, weekly persistence reaches $R^2=0.943$, outperforming every quantum kernel by at least $0.217$ and the strongest classical kernel by at least $0.165$ even where quantum KRR beats fixed RBF.
Under paired 24-hour moving-block bootstrap uncertainty (2,000 resamples, conditional on the test-selected models without multiplicity correction), only one of the ten 24-hour pairs, PJM SVR (flat QK-RU4, $n=8$, $L=2$), keeps its 95\% confidence interval strictly above zero against both fixed RBF ($[+0.050,+0.263]$) and daily persistence ($[+0.566,+1.115]$).
All remaining point-margin leaders cross zero on at least one reference, and uncompressed linear ridge and validation-tuned RBF controls confirm the same overall ordering (Table~\ref{tab:strict_temporal_screening}; full classical sensitivity checks in Supplementary Note~3 and Supplementary Tables~12--16).

\begin{table}[t]
\centering
\caption{\textbf{Matched baselines and paired uncertainty narrow retrospective 24-hour quantum gains to 1 of 10 market--regressor pairs.}
Across the 77 common held-out origins per market (look-back $w=24$ hours, forecast horizon $h=24$ hours, uniform lead-averaged $R^2$), 4 of 10 pairs exceed both the matched fixed-setting radial-basis-function kernel (bandwidth $\gamma=1/n$, $R^2_{\mathrm{RBF}}$) and the best temporal reference ($R^2_{\mathrm{naive}}$) on point estimates, while only PJM support-vector regression (SVR; QK-RU4) has conditional 95\% confidence intervals strictly above zero against both references.
In Belgium (BE) and France (FR), which form a coupled market pair (price Pearson correlation $0.999$), leading kernel ridge regression (KRR) quantum models exceed $R^2_{\mathrm{RBF}}$ yet trail weekly persistence by $0.344$.
All listed quantum winners ($R^2_{\mathrm{Q}}$; qubit count $n$, re-uploading layers $L$) are test-split-selected and use flat encoding; $R^2_{\mathrm{naive}}$ is 24-hour daily persistence for PJM and DE and 168-hour weekly persistence for NP, BE, and FR, and $R^2_{\mathrm{ridge}}$ reports validation-tuned uncompressed linear ridge.
Differences are computed before rounding, with conditional 2,000-resample 24-hour paired moving-block 95\% confidence intervals reported without multiple-comparison adjustment over 544 nominal configurations.}
\label{tab:strict_temporal_screening}
\footnotesize
\setlength{\tabcolsep}{4pt}
\begin{adjustbox}{max width=\linewidth}
\begin{tabular}{lllrrrrrr}
\toprule
Market & Regr. & Best quantum ($n,L$) & $R^2_{\mathrm Q}$ & $R^2_{\mathrm{RBF}}$ & $R^2_{\mathrm{ridge}}$ & $R^2_{\mathrm{naive}}$ & $\Delta R^2_{\mathrm{RBF}}$ [95\% CI] & $\Delta R^2_{\mathrm{naive}}$ [95\% CI] \\
\midrule
PJM & SVR & QK-RU4 (8, 2) & 0.763 & 0.661 & 0.424 & 0.087 & $+0.102$ [$+0.050,+0.263$] & $+0.676$ [$+0.566,+1.115$] \\
PJM & KRR & QK-RU13 (12, 2) & 0.784 & 0.712 & 0.424 & 0.087 & $+0.072$ [$-0.028,+0.117$] & $+0.697$ [$+0.526,+0.972$] \\
NP & SVR & PQK-RU13 (12, 1) & 0.382 & 0.196 & 0.013 & 0.343 & $+0.186$ [$+0.100,+0.562$] & $+0.039$ [$-0.733,+0.416$] \\
NP & KRR & PQK-RU13 (12, 1) & 0.048 & $-0.354$ & 0.013 & 0.343 & $+0.401$ [$-2.984,+0.790$] & $-0.295$ [$-4.561,-0.187$] \\
BE & SVR & QK-RU13 (8, 1) & 0.725 & 0.776 & 0.732 & 0.943 & $-0.050$ [$-0.068,-0.018$] & $-0.217$ [$-0.245,-0.181$] \\
BE & KRR & PQK-RU30 (8, 1) & 0.598 & 0.567 & 0.732 & 0.943 & $+0.032$ [$-0.124,+0.190$] & $-0.344$ [$-0.453,-0.286$] \\
FR & SVR & QK-RU13 (8, 1) & 0.724 & 0.778 & 0.737 & 0.943 & $-0.054$ [$-0.072,-0.022$] & $-0.218$ [$-0.246,-0.182$] \\
FR & KRR & PQK-RU30 (8, 1) & 0.599 & 0.570 & 0.737 & 0.943 & $+0.029$ [$-0.123,+0.185$] & $-0.344$ [$-0.452,-0.286$] \\
DE & SVR & PQK-RU12 (12, 2) & 0.615 & 0.549 & 0.467 & 0.611 & $+0.066$ [$-0.006,+0.093$] & $+0.004$ [$-0.022,+0.028$] \\
DE & KRR & QK-RU2 (12, 2) & 0.281 & 0.286 & 0.467 & 0.611 & $-0.006$ [$-0.272,+0.038$] & $-0.330$ [$-0.571,-0.094$] \\
\bottomrule
\end{tabular}
\end{adjustbox}
\end{table}

\subsection*{Spectral trace conservation and target alignment govern geometric pre-screening}

We next ask whether pre-training diagnostics can identify high-performing quantum encodings before downstream model fitting.
Given classical and quantum training Gram matrices $K_{\mathrm{C}},K_{\mathrm{Q}}\in\mathbb{R}^{N\times N}$ on $N$ training windows and the multistep training target matrix $Y\in\mathbb{R}^{N\times d_y}$ with output dimension $d_y$ ($d_y=h=24$ for single-target EPF and $d_y=mh$ for joint $m$-target forecasting), we compare the target-free numerically regularized geometric difference~\cite{Huang2021},
\begin{equation}
  g_\epsilon
  =
  \sqrt{\lambda_{\max}\!\left(K_{\mathrm{Q}}^{1/2}\left(K_{\mathrm{C}}+\epsilon_{\mathrm{num}}I\right)^{-1}K_{\mathrm{Q}}^{1/2}\right)},
  \label{eq:g_numerical}
\end{equation}
against target-aware centered regression kernel--target alignment~\cite{cristianini2001alignment,Cortes2012,Hubregtsen2022},
\begin{equation}
  A_{\mathrm{reg}}(K,Y)
  =
  \frac{\langle K_c, K_{Y,c}\rangle_F}{\|K_c\|_F\,\|K_{Y,c}\|_F},
  \qquad
  K_c = HKH,\quad K_{Y,c} = HYY^{\mathrm{T}}H,
  \label{eq:regression_alignment}
\end{equation}
where $I_N$ (abbreviated $I$) is the $N\times N$ identity matrix, $H=I_N - N^{-1}\mathbf{1}\mathbf{1}^{\mathrm{T}}$ is the centering matrix (with all-ones vector $\mathbf{1}\in\mathbb{R}^N$), and $\langle\cdot,\cdot\rangle_F$ and $\|\cdot\|_F$ denote the Frobenius inner product and norm (implementation conventions appear in Methods).
Here $g_\epsilon$ measures the worst-case classical-to-quantum model-complexity ratio over all targets in the $\epsilon_{\mathrm{num}}$-regularized classical metric $K_{\mathrm{C}}+\epsilon_{\mathrm{num}}I$ (default $\epsilon_{\mathrm{num}}=10^{-7}$), independent of $Y$.
By contrast, $A_{\mathrm{reg}}(K,Y)$ measures the Frobenius cosine similarity between the centered input Gram matrix $K_c$ and the centered target Gram matrix $K_{Y,c}$.

\begin{figure}[tbp]
  \centering
  \includegraphics[width=\textwidth]{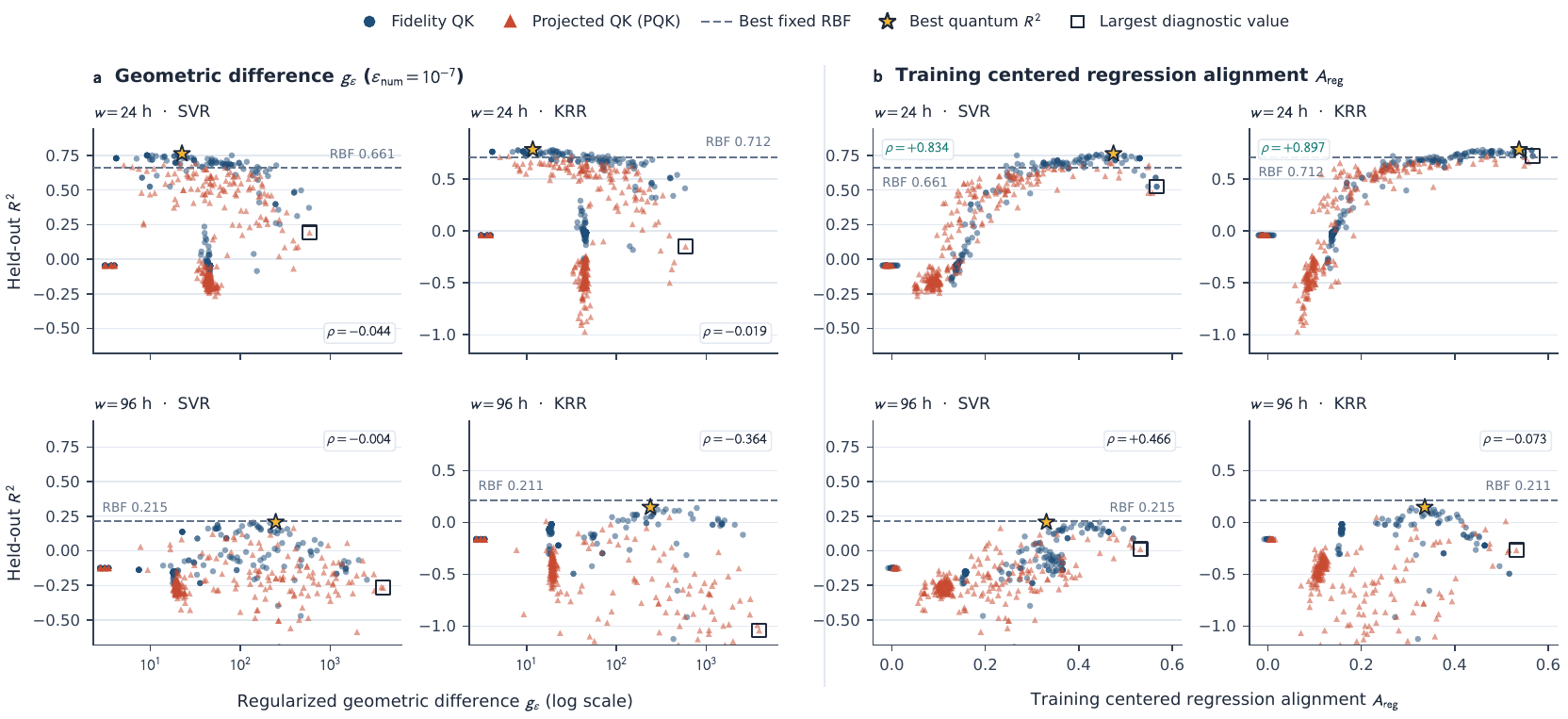}
  \caption{\textbf{Training centered regression alignment tracks 24-hour PJM forecasting accuracy, whereas geometric difference does not.}
  Both halves plot all 544 nominal fidelity (QK, blue circles) and one-local projected (PQK, red triangles) quantum configurations across $w=24$ hours (top row) and $w=96$ hours (bottom row) for SVR (left sub-column) and KRR (right sub-column) on 77 held-out test origins ($h=24$ hours), with full-grid Spearman rank correlations $\rho$ with test $R^2$ inset.
  Dashed horizontal lines mark the highest fixed RBF test score (exceeded by no quantum map at $w=96$ hours), stars mark the highest quantum test score, and open squares mark the largest training diagnostic value.
  \textbf{a}, Regularized geometric difference $g_\epsilon$ ($\epsilon_{\mathrm{num}}=10^{-7}$, logarithmic horizontal axis) correlates weakly or negatively with test $R^2$ ($\rho=-0.364$ to $-0.004$) and peaks at a poorly performing configuration (PQK-RU21, $g_\epsilon=3888.26$ at $w=96$ hours, test $R^2=-0.266$ for SVR and $-1.040$ for KRR).
  \textbf{b}, Training centered regression alignment $A_{\mathrm{reg}}$ tracks test $R^2$ closely at $w=24$ hours ($\rho=+0.834$ for SVR and $+0.897$ for KRR on all 544 configurations; $+0.939$ and $+0.955$ across the 458 distinct active kernels), while weakening at $w=96$ hours ($\rho=+0.466$ for SVR and $-0.073$ for KRR); $A_{\mathrm{reg}}$ is formally undefined for constant kernels ($K_c=0$), whose archived finite values are shown in the 544-configuration scatter and excluded from all 458-kernel summaries}.
  \label{fig:pjm_diagnostics}
\end{figure}

On the EPF benchmarks, target-free geometric difference $g_\epsilon$ fails as a ranking score because it measures worst-case separation without referencing the forecasting target.
Across the 458 distinct active kernels in PJM at $w=24$ hours, training centered regression alignment $A_{\mathrm{reg}}$ correlates strongly with held-out test $R^2$ (Spearman rank correlation $\rho=+0.939$ for SVR and $+0.955$ for KRR; Fig.~\ref{fig:pjm_diagnostics}b), whereas default geometric difference $g_\epsilon$ ($\epsilon_{\mathrm{num}}=10^{-7}$) yields $\rho=-0.014$ (SVR) and $-0.065$ (KRR) on the same 458 kernels (and spans $\rho=-0.364$ to $-0.004$ across all four full-grid panels; Fig.~\ref{fig:pjm_diagnostics}a).
The PJM $w=96$ outlier illustrates why: flat PQK-RU21 attains the largest geometric difference in the library ($g_\epsilon=3888$) yet delivers negative forecasting scores ($-0.266$ SVR and $-1.040$ KRR).
Evaluating the regularized training model complexity $s_{K,\epsilon}(Y)=\operatorname{Tr}[Y^{\mathrm T}(K+\epsilon_{\mathrm{num}}I)^{-1}Y]$ and its counterpart $s_{K,\lambda}(Y)=\operatorname{Tr}[Y^{\mathrm T}(K+\lambda I)^{-1}Y]$ at the KRR regularization scale $\lambda=10^{-2}$ resolves this disconnect.
In the unregularized positive-definite limit, the realized complexity ratio satisfies $\sqrt{s_{\mathrm{C},0}(Y)/s_{\mathrm{Q},0}(Y)}\le g_{\mathrm{CQ}}$ for every nonzero target (Methods), and at the KRR regularization scale ($\lambda=10^{-2}$) a value $\sqrt{s_{\mathrm{C},\lambda}/s_{\mathrm{Q},\lambda}}>1$ indicates lower quantum model complexity for the observed targets.
On PJM, PQK-RU21 achieves a realized complexity ratio $\sqrt{s_{\mathrm{C},\lambda}/s_{\mathrm{Q},\lambda}}$ of only $1.11$ at $\lambda=10^{-2}$ alongside high absolute quantum complexity, whereas the PJM SVR winner QK-RU4 ($g_\epsilon=22.4$) achieves both the lowest quantum complexity and the largest KRR-scale reduction ($2.15$; full complexity leaderboards in Supplementary Note~2 and Supplementary Tables~6--11).
Pooled across all 20 market--look-back--regressor tasks on the 458 distinct kernels, a top-quarter ($115/458$) shortlist by $A_{\mathrm{reg}}$ retains 15 of 20 test winners and $67.4\%$ ($620/920$) of test top-decile models, whereas default $g_{10^{-7}}$ retains only 5 of 20 winners and $25.4\%$ ($234/920$) of top-decile models, matching a random shortlist ($25.1\%$).

\begin{figure}[tbp]
  \centering
  \includegraphics[width=0.95\textwidth]{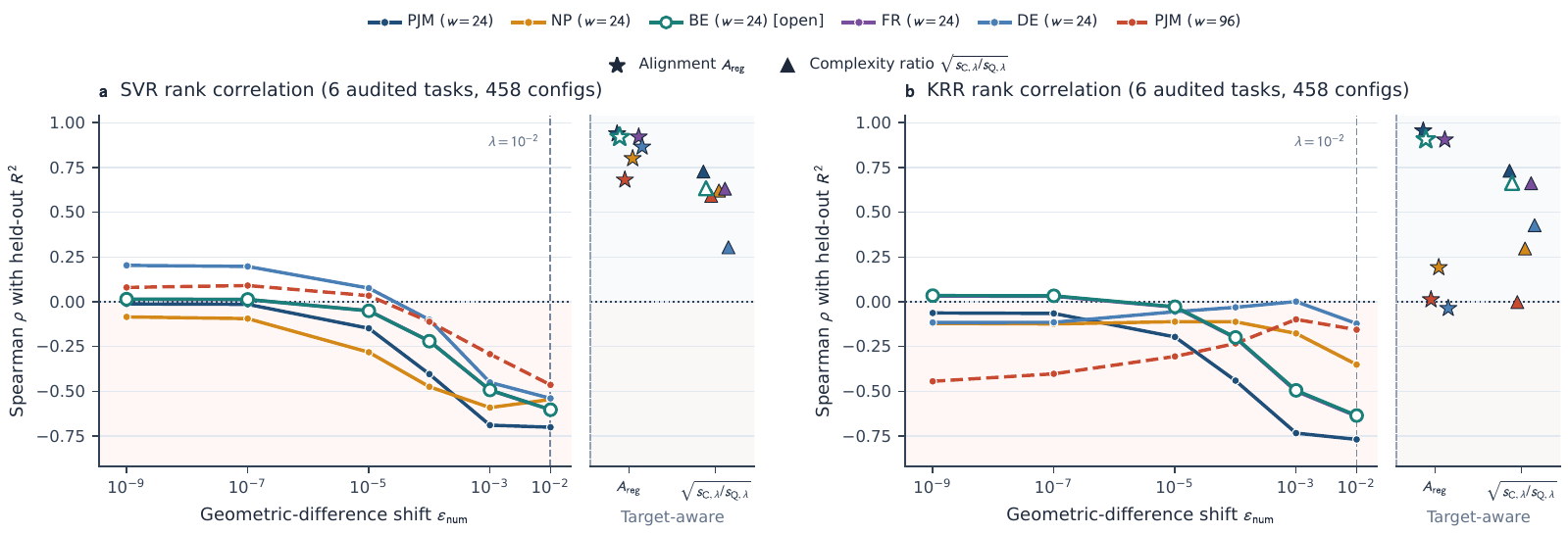}
  \caption{\textbf{Increasing regularization turns geometric difference anti-correlated with test accuracy, whereas target-aware diagnostics restore ranking signal.}
  Spearman rank correlation $\rho$ with held-out test $R^2$ across the 458 distinct active kernels as $\epsilon_{\mathrm{num}}$ sweeps from $10^{-9}$ to $10^{-2}$ over 12 EPF comparisons (all five markets at $w=24$ hours and PJM at $w=96$ hours).
  \textbf{a}, SVR rank correlations showing that increasing $\epsilon_{\mathrm{num}}$ toward the KRR penalty ($\lambda=10^{-2}$, vertical dashed line) drives the Spearman correlation between $g_\epsilon$ and test $R^2$ strictly negative in every comparison.
  \textbf{b}, KRR rank correlations displaying the same strictly negative shift (pooled median $\rho=-0.575$ across SVR and KRR).
  Right-hand target-aware strips show centered regression alignment $A_{\mathrm{reg}}$ (stars) and the realized classical-to-quantum complexity ratio $\sqrt{s_{\mathrm{C},\lambda}/s_{\mathrm{Q},\lambda}}$ at $\lambda=10^{-2}$ (triangles) on the same 458 kernels; open BE markers nearly coincide with FR because their 500-hour price series correlate at $r=0.999$.
  Regularizing $g_\epsilon$ toward the KRR scale therefore trades finite-shot robustness (Fig.~\ref{fig:hardware_shot_scaling}c) for an inverted ranking, whereas target-aware diagnostics use the forecasting target directly.}
  \label{fig:epf_reg_sensitivity}
\end{figure}

To determine whether the poor ranking of $g_\epsilon$ stems from an overly small numerical shift ($\epsilon_{\mathrm{num}}=10^{-7}$) or a fixed-bandwidth classical reference, we swept $\epsilon_{\mathrm{num}}\in[10^{-9},10^{-2}]$ and evaluated validation-tuned RBF references across 12 EPF comparisons (all five markets at $w=24$ hours and PJM at $w=96$ hours; Fig.~\ref{fig:epf_reg_sensitivity} and Table~\ref{tab:reg_sensitivity}).
Raising $\epsilon_{\mathrm{num}}$ to match the KRR regularization scale ($\lambda=10^{-2}$) systematically inverts the diagnostic: $g_\epsilon$ becomes strictly negatively correlated with test $R^2$ in all 12 comparisons (median $\rho=-0.575$), and top-decile retention falls to $5.1\%$ ($28/552$), fivefold below random selection.
Tuning the classical RBF bandwidth on validation data still leaves top-decile retention below random ($18.5\%$ at $10^{-7}$ and $14.3\%$ at $10^{-2}$).
Conversely, introducing the training target immediately restores ranking signal: the realized complexity ratio $\sqrt{s_{\mathrm{C},\lambda}/s_{\mathrm{Q},\lambda}}$ retains $54.7\%$ of top-decile models (median $\rho=+0.627$), and $A_{\mathrm{reg}}$ reaches $68.5\%$ ($378/552$, 9 of 12 winners, median $\rho=+0.885$; Table~\ref{tab:reg_sensitivity}).

\begin{figure}[tbp]
  \centering
  \includegraphics[width=\textwidth]{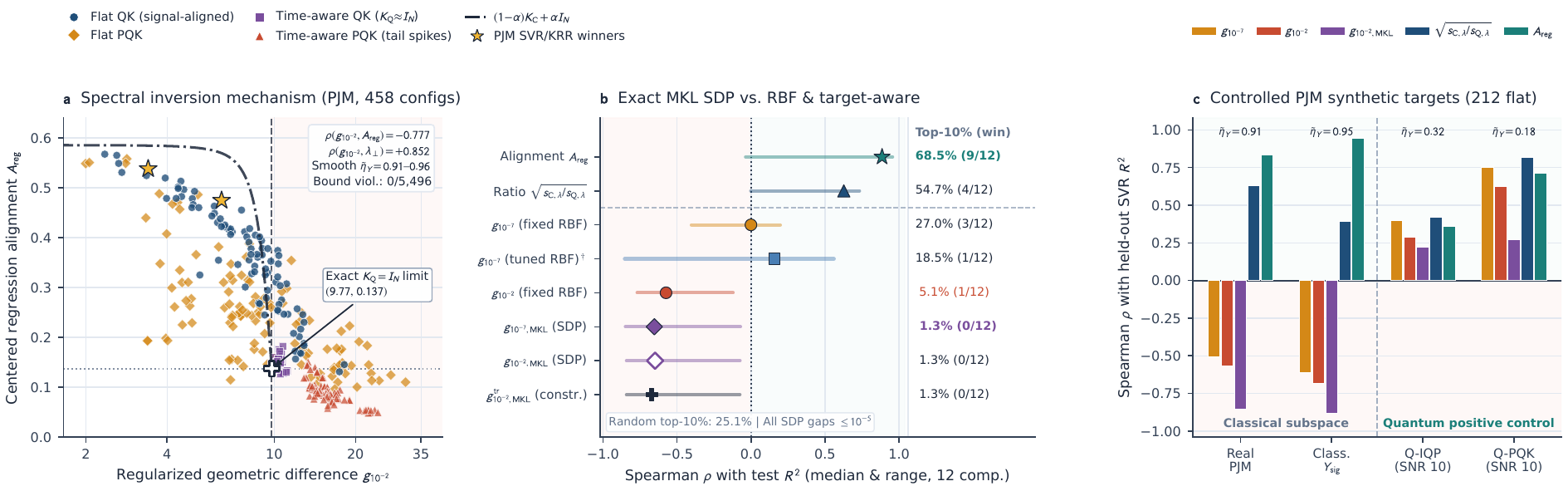}
  \caption{\textbf{Spectral regularization inversion, 20-kernel convex reference minimization, and controlled PJM synthetic benchmarks isolate target-subspace dependence.}
  \textbf{a}, Centered regression alignment $A_{\mathrm{reg}}$ versus $g_{10^{-2}}$ across all 458 distinct active PJM ($w=24$ hours) kernels ($\rho=-0.777$; $\rho(g_{10^{-2}},\lambda_\perp)=+0.852$; centered target subspace energy $\tilde{\eta}_Y=0.91$--$0.96$ at spectral cutoff $\tau_{\mathrm{spec}}=0.1$, distinct from the flat-tail split $\tau_{\mathrm{spec}}=10^{-2}$}).
  Smooth flat QK maps (blue circles, including gold-star PJM SVR and KRR winners) follow the trace-conservation mixture trajectory $(1-\alpha)K_{\mathrm{C}}+\alpha I_N$ (mixing weight $\alpha\in[0,1]$, dash-dotted curve, evaluated on the PJM $w=24$ time-aware $n=12$ matched $K_{\mathrm{C}}$) into the closed-form identity limit $(g_{10^{-2}}(I_N),A_{\mathrm{reg}}(I_N,Y))=(9.77,0.137)$ (white plus) populated by all 122 time-aware QK maps (purple squares), while time-aware PQK maps (red triangles) form off-signal tail spikes with lower alignment.
  \textbf{b}, Median and $[\min,\max]$ range of Spearman $\rho$ with test $R^2$ across all 12 EPF comparisons, with top-decile shortlist retention and winner counts on the right (random expectation $25.1\%$).
  Convex 20-kernel reference minimization ($g_{\epsilon,\mathrm{MKL}}$ and training-loss-constrained $g_{\epsilon,\mathrm{MKL}}^{\mathrm{tr}}$) sharpens anti-correlation to strictly negative values in all 12 comparisons ($1.3\%$ top-decile retention, $0/12$ winners).
  \textbf{c}, Controlled PJM $w=24$ synthetic targets sharing identical input windows and the 212 flat kernels (SVR).
  At $\tau_{\mathrm{spec}}=0.1$, real PJM ($\tilde{\eta}_Y=0.91$) and the inductive classical-subspace control $Y_{\mathrm{sig}}$ ($\tilde{\eta}_Y=0.95$) yield strictly negative geometric-difference correlations, whereas inductive quantum tail-subspace positive controls built from QK-RU6 ($\tilde{\eta}_Y=0.32$, $\mathrm{SNR}=10$) and PQK-RU11 ($\tilde{\eta}_Y=0.18$, $\mathrm{SNR}=10$) flip $g_{10^{-7}}$, $g_{10^{-2}}$, and $g_{10^{-2},\mathrm{MKL}}$ strictly positive alongside target-aware diagnostics with 100\% winner retention.
  \label{fig:spectral_mkl_synthetic}
\end{figure}

Deterministic spectral bounds on the classical Gram matrix $K_{\mathrm{C}}$ explain why raising regularization turns $g_\epsilon$ anti-correlated with smooth-target accuracy (Methods; proof and full six-task verification in Supplementary Note~6 and Supplementary Table~23).
Ordering the eigenvalues of $K_{\mathrm{C}}$ as $\mu_1\ge\cdots\ge\mu_N=\lambda_{\min}(K_{\mathrm{C}})$ and choosing a spectral cutoff $\tau_{\mathrm{spec}}$ with $r_{\mathrm{sig}}=\#\{j:\mu_j\ge\tau_{\mathrm{spec}}\}$, we split $\mathbb{R}^N$ by orthogonal projectors $P_{\mathrm{sig}}$ onto the leading $r_{\mathrm{sig}}$ smooth modes (with smallest leading eigenvalue $\mu_{\mathrm{sig}}=\mu_{r_{\mathrm{sig}}}$) and $P_\perp=I_N-P_{\mathrm{sig}}$ onto the remaining tail modes (largest tail eigenvalue $\delta=\mu_{r_{\mathrm{sig}}+1}$).
Denoting the tail spectral norm by $\lambda_\perp(K_{\mathrm{Q}})=\lambda_{\max}(P_\perp K_{\mathrm{Q}}P_\perp)$, the squared geometric difference satisfies the tail lower bound $g_\epsilon^2\ge\lambda_\perp(K_{\mathrm{Q}})/(\delta+\epsilon_{\mathrm{num}})$ and is bounded above by the sum of a leading-subspace contribution and a tail-subspace contribution weighted by the regularized inverse classical eigenvalues (full two-sided sandwich in Supplementary Proposition~2).
Because every normalized quantum kernel obeys unit-diagonal trace conservation ($\operatorname{Tr}(K_{\mathrm{Q}})=N$), kernels with high effective rank $r_{\mathrm{eff}}(K_{\mathrm{Q}})=N^2/\|K_{\mathrm{Q}}\|_F^2$ (the number of effectively occupied spectral directions) necessarily push at least $\max(0,\,1-\sqrt{r_{\mathrm{sig}}/r_{\mathrm{eff}}(K_{\mathrm{Q}})})$ of their spectral mass into the tail subspace $P_\perp$.
Electricity-price targets, however, concentrate in the leading smooth eigenspace of $K_{\mathrm{C}}$ (the centered target subspace energy $\tilde{\eta}_Y$, measuring the fraction of centered target variance inside $P_{\mathrm{sig}}$, reaches $0.66$--$0.97$ for flat encodings and $0.98$--$1.00$ for time-aware encodings at $n=8$ under the flat-tail split $\tau_{\mathrm{spec}}=10^{-2}$).
Once $\epsilon_{\mathrm{num}}$ rises to $10^{-2}$, all tail inverse weights $(\mu_j+\epsilon_{\mathrm{num}})^{-1}$ under the flat-tail split $\tau_{\mathrm{spec}}=10^{-2}$ flatten to within a factor of two of $\epsilon_{\mathrm{num}}^{-1}$, so $g_{10^{-2}}^2$ tracks $\lambda_\perp(K_{\mathrm{Q}})/\epsilon_{\mathrm{num}}$ within a factor of two when the tail contribution dominates the leading-subspace contribution.
Empirically across all six EPF tasks, $g_{10^{-2}}$ correlates closely with $\lambda_\perp(K_{\mathrm{Q}})$ evaluated at the $\tau_{\mathrm{spec}}=0.1$ decomposition ($\rho=+0.83$ to $+0.88$) while anti-correlating with $A_{\mathrm{reg}}$ across every market ($\rho=-0.78$ to $-0.55$; Fig.~\ref{fig:spectral_mkl_synthetic}a).
This mechanism directly connects exponential kernel concentration~\cite{Thanasilp2024} to the geometric difference~\cite{Huang2021}: exponentially concentrated time-aware fidelity kernels ($K_{\mathrm{Q}}\approx I_N$) have per-width medians within $0.8\%$ of the closed-form identity limit $((\mu_N+\epsilon_{\mathrm{num}})^{-1/2},\sqrt{r_Y/(N-1)})$ (where $r_Y$ is the effective rank of the centered targets; Methods) across all six tasks, while one-local time-aware PQK maps form off-signal spectral spikes with still higher $g_{10^{-2}}$ and lower target alignment (Supplementary Table~23).

Next, to test whether a richer classical reference resolves this inversion, we extend the classical-reference search of Ref.~\cite{Huang2021} from a single RBF kernel to the exact convex hull of a 20-kernel unit-diagonal classical dictionary spanning multi-scale RBF, Mat\'ern, Laplacian, polynomial, and uncompressed linear kernels, obtaining $g_{\epsilon,\mathrm{MKL}}$ via certified cutting-plane semidefinite programming (Methods; solver certificates and full results in Supplementary Note~6 and Supplementary Table~24).
Minimizing $g_{\epsilon,\mathrm{MKL}}$ places weight on rougher generalizing classical kernels (short-scale Mat\'ern-$1/2$, sharp RBF, and $\ell_1$ Laplacian), which raises the median minimum eigenvalue $\lambda_{\min}(K_{\mathrm{C}}(\boldsymbol{\omega}^*))$ of the optimal convex combination $K_{\mathrm{C}}(\boldsymbol{\omega}^*)=\sum_{b=1}^{20}\omega_b^* K_b$ of the 20 classical kernels by several orders of magnitude (from $6\times 10^{-10}$--$4\times 10^{-6}$ for fixed RBF up to $4\times 10^{-3}$--$2\times 10^{-2}$ on flat $n=8$ encodings).
Because this elevated spectral floor already exceeds $\epsilon_{\mathrm{num}}=10^{-7}$ by more than four orders of magnitude, the classical tail inverse stays well-conditioned at both $\epsilon_{\mathrm{num}}=10^{-7}$ and $10^{-2}$.
Empirically, this elevated classical spectral floor produces similar strictly negative correlations with test $R^2$ across all 12 comparisons at both shifts (median $\rho=-0.654$ at $10^{-7}$ and $-0.648$ at $10^{-2}$, retaining $7/552=1.3\%$ of top-decile models and $0/12$ winners; Fig.~\ref{fig:spectral_mkl_synthetic}b and Table~\ref{tab:reg_sensitivity}).
Adding a convex KRR training-loss constraint analogous to the training-error condition of Ref.~\cite{Huang2021} ($g_{\epsilon,\mathrm{MKL}}^{\mathrm{tr}}$) leaves this ranking virtually unchanged (median $\rho=-0.666$ and $-0.670$; Table~\ref{tab:reg_sensitivity}).

\begin{table}[t]
\centering
\caption{\textbf{Regularization tuning, validation-tuned RBF references, and 20-kernel convex references fail to produce accurate geometric-difference shortlists, whereas target-aware diagnostics recover top-decile retention.}
Raising $\epsilon_{\mathrm{num}}$ to $10^{-2}$ lowers fixed-RBF $g_\epsilon$ top-decile retention to $5.1\%$ ($28/552$), validation-tuned RBF references remain below random ($18.5\%$ and $14.3\%$), and 20-kernel convex minimization ($g_{\epsilon,\mathrm{MKL}}$ and training-loss-constrained $g_{\epsilon,\mathrm{MKL}}^{\mathrm{tr}}$) yields strictly negative Spearman $\rho$ in all 12 EPF comparisons ($7/552$--$8/552$, $0/12$ winners), whereas $\sqrt{s_{\mathrm{C},\lambda}/s_{\mathrm{Q},\lambda}}$ retains $54.7\%$ ($302/552$) and $A_{\mathrm{reg}}$ retains $68.5\%$ ($378/552$, 9 of 12 winners, median $\rho=+0.885$).
Each row evaluates top-quarter ($115/458$) shortlist retention and Spearman rank correlation $\rho$ with held-out test $R^2$ across 12 EPF comparisons (five markets at $w=24$ hours, with BE and FR coupled at $r=0.999$, and PJM at $w=96$ hours across SVR and KRR; 552 test top-decile entries total versus $25.1\%$ expected at random).
Rows marked $\dagger$ use a validation-tuned classical RBF reference and rows marked $\ddagger$ enforce the convex KRR training-loss constraint $J_\lambda(\boldsymbol{\omega})\le 1.10\min_b J_\lambda(K_b)$ at $\lambda=10^{-2}$, where $J_\lambda(\boldsymbol{\omega})$ is the KRR training loss of the convex mixture $K_{\mathrm{C}}(\boldsymbol{\omega})=\sum_{b=1}^{20}\omega_b K_b$}.
\label{tab:reg_sensitivity}
\footnotesize
\begin{adjustbox}{max width=\linewidth}
\begin{tabular}{lcccc}
\toprule
Diagnostic (training-only unless marked $\dagger$) & Winners retained & Top-decile retained & Median $\rho$ & Range $[\min,\max]$ \\
\midrule
$g_\epsilon$, fixed RBF ($\epsilon_{\mathrm{num}}=10^{-9}$) & 1 / 12 & 139 / 552 (25.2\%) & $+0.001$ & $[-0.445,\,+0.203]$ \\
$g_\epsilon$, fixed RBF ($\epsilon_{\mathrm{num}}=10^{-7}$) & 3 / 12 & 149 / 552 (27.0\%) & $-0.001$ & $[-0.403,\,+0.197]$ \\
$g_\epsilon$, fixed RBF ($\epsilon_{\mathrm{num}}=10^{-5}$) & 3 / 12 & 145 / 552 (26.3\%) & $-0.053$ & $[-0.306,\,+0.076]$ \\
$g_\epsilon$, fixed RBF ($\epsilon_{\mathrm{num}}=10^{-4}$) & 3 / 12 & 117 / 552 (21.2\%) & $-0.211$ & $[-0.475,\,-0.031]$ \\
$g_\epsilon$, fixed RBF ($\epsilon_{\mathrm{num}}=10^{-3}$) & 3 / 12 & 75 / 552 (13.6\%) & $-0.494$ & $[-0.734,\,+0.001]$ \\
$g_\epsilon$, fixed RBF ($\epsilon_{\mathrm{num}}=10^{-2}$) & 1 / 12 & 28 / 552 (5.1\%) & $-0.575$ & $[-0.769,\,-0.122]$ \\
$g_\epsilon$, validation-tuned RBF$^\dagger$ ($\epsilon_{\mathrm{num}}=10^{-7}$) & 1 / 12 & 102 / 552 (18.5\%) & $+0.156$ & $[-0.855,\,+0.561]$ \\
$g_\epsilon$, validation-tuned RBF$^\dagger$ ($\epsilon_{\mathrm{num}}=10^{-2}$) & 2 / 12 & 79 / 552 (14.3\%) & $+0.064$ & $[-0.918,\,+0.350]$ \\
$g_{\epsilon,\mathrm{MKL}}$, 20-kernel SDP ($\epsilon_{\mathrm{num}}=10^{-7}$) & 0 / 12 & 7 / 552 (1.3\%) & $-0.654$ & $[-0.849,\,-0.072]$ \\
$g_{\epsilon,\mathrm{MKL}}$, 20-kernel SDP ($\epsilon_{\mathrm{num}}=10^{-2}$) & 0 / 12 & 7 / 552 (1.3\%) & $-0.648$ & $[-0.841,\,-0.075]$ \\
$g_{\epsilon,\mathrm{MKL}}^{\mathrm{tr}}$, training-constrained SDP$^\ddagger$ ($\epsilon_{\mathrm{num}}=10^{-7}$) & 0 / 12 & 8 / 552 (1.4\%) & $-0.666$ & $[-0.849,\,-0.073]$ \\
$g_{\epsilon,\mathrm{MKL}}^{\mathrm{tr}}$, training-constrained SDP$^\ddagger$ ($\epsilon_{\mathrm{num}}=10^{-2}$) & 0 / 12 & 7 / 552 (1.3\%) & $-0.670$ & $[-0.841,\,-0.076]$ \\
Complexity ratio $\sqrt{s_{\mathrm C,\epsilon}/s_{\mathrm Q,\epsilon}}$ ($\epsilon_{\mathrm{num}}=10^{-7}$) & 5 / 12 & 277 / 552 (50.2\%) & $+0.749$ & $[+0.036,\,+0.837]$ \\
Complexity ratio $\sqrt{s_{\mathrm C,\lambda}/s_{\mathrm Q,\lambda}}$ ($\lambda=10^{-2}$) & 4 / 12 & 302 / 552 (54.7\%) & $+0.627$ & $[-0.002,\,+0.732]$ \\
Negative quantum complexity $-s_{\mathrm Q,\lambda}$ ($\lambda=10^{-2}$) & 2 / 12 & 119 / 552 (21.6\%) & $+0.131$ & $[-0.446,\,+0.814]$ \\
Centered regression alignment $A_{\mathrm{reg}}$ & 9 / 12 & 378 / 552 (68.5\%) & $+0.885$ & $[-0.037,\,+0.955]$ \\
\bottomrule
\end{tabular}
\end{adjustbox}
\end{table}

To isolate target-subspace alignment as the physical factor controlling the sign of the correlation between $g_\epsilon$ and test $R^2$, we construct controlled synthetic benchmarks on the exact PJM $w=24$ input windows and the same 458 quantum kernels (Methods; Fig.~\ref{fig:spectral_mkl_synthetic}c and Supplementary Table~25).
When targets are generated inductively from the leading smooth classical eigenspace ($Y_{\mathrm{sig}}$, $\tilde{\eta}_Y=0.95$ at $\tau_{\mathrm{spec}}=0.1$), classical RBF succeeds ($R^2=0.913$ SVR) and every geometric diagnostic mirrors real PJM prices by anti-correlating strongly with test accuracy ($\rho=-0.88$ to $-0.61$ on the 212 flat kernels), while $A_{\mathrm{reg}}$ reaches $\rho=+0.943$.
Conversely, when targets are constructed inductively in the classical tail subspace using two representative flat quantum generators (QK-RU6 and PQK-RU11, following the separation construction of Ref.~\cite{Huang2021}), classical RBF collapses ($R^2<0$) while quantum models reach $R^2=0.82$--$0.88$ at a signal-to-noise ratio (SNR) of $10$.
Within the matched 212-kernel flat library, every geometric diagnostic ($g_{10^{-7}}$, $g_{10^{-2}}$, $g_{10^{-7},\mathrm{MKL}}$, and $g_{10^{-2},\mathrm{MKL}}$) flips strictly positive across all clean and noisy quantum controls and retains the generating test winner in every case (Fig.~\ref{fig:spectral_mkl_synthetic}c).
When all 246 unrelated concentrated time-aware kernels are pooled into the library, default $g_{10^{-7}}$ remains strictly positive across all 12 quantum settings, whereas $g_{10^{-2}}$ and $g_{\epsilon,\mathrm{MKL}}$ revert to negative correlations in 11 or 12 of 12 settings because unrelated concentrated circuits carry large tail norms without aligning to the flat target subspace (Supplementary Table~25).

\subsection*{Prospective seasonal validation and out-of-domain benchmarks bound practical transferability}

\begin{figure}[tbp]
  \centering
  \includegraphics[width=0.96\textwidth]{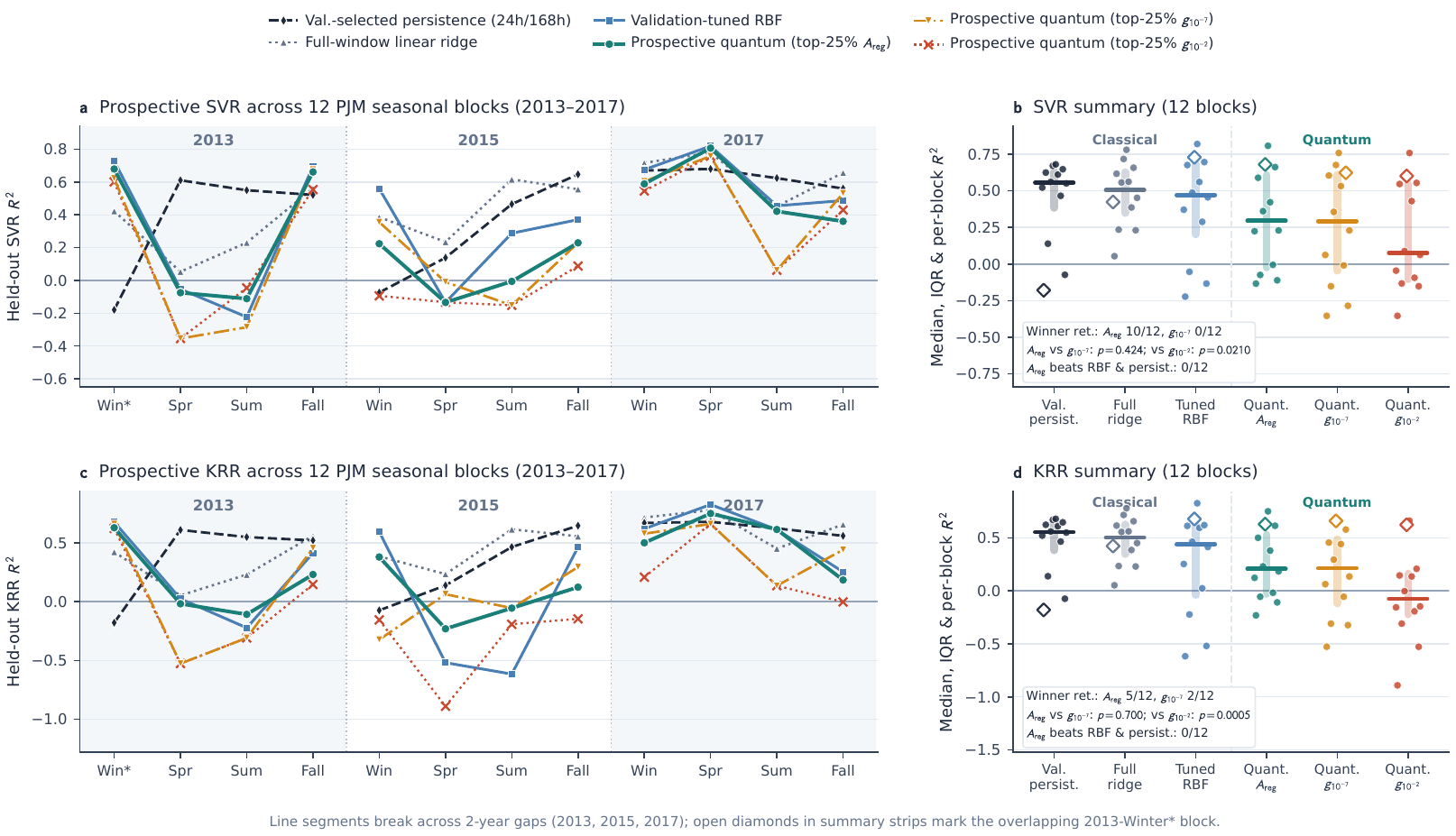}
  \caption{\textbf{Prospective multi-season screening across 12 PJM blocks preserves alignment's shortlist retention without outperforming classical baselines.}
  Each non-overlapping 500-hour block (2013--2017) uses $w=h=24$ hours (303 training, 27 validation, and 77 test origins) over all 212 flat kernels with top-25\% (53/212) training shortlists; the asterisk marks \texttt{2013-Winter}, which overlaps the main PJM slice.
  \textbf{a},\textbf{c}, Per-block held-out SVR (\textbf{a}) and KRR (\textbf{c}) test $R^2$ (line segments break across 2-year gaps) for prospectively selected quantum models alongside validation-tuned classical and validation-selected persistence baselines.
  \textbf{b},\textbf{d}, Aggregate medians, interquartile-range (IQR) bands, and per-block distributions (open diamonds mark \texttt{2013-Winter*}) with winner retention counts and exploratory two-sided Wilcoxon signed-rank $p$-values comparing $A_{\mathrm{reg}}$ against $g_{10^{-7}}$ and $g_{10^{-2}}$ for SVR (\textbf{b}) and KRR (\textbf{d}).
  Alignment retains 10/12 SVR winners versus 0/12 for $g_{10^{-7}}$ and beats $g_{10^{-2}}$, yet shows no statistically detectable $R^2$ difference from $g_{10^{-7}}$ ($p=0.424$ SVR, $p=0.700$ KRR), and alignment-screened models beat both validation-tuned RBF and validation-selected persistence in 0/12 blocks.
  All printed $p$-values are unadjusted; after Holm--Bonferroni correction across the 12 exploratory paired tests, only KRR $A_{\mathrm{reg}}$ versus $g_{10^{-2}}$ ($p=0.0005$, $p_{\mathrm{Holm}}=0.0059$) remains below $0.05$.}
  \label{fig:pjm_prospective_multiseason}
\end{figure}

Because the five-market grid evaluates candidates retrospectively on a single winter slice per market, we test strictly prospective model selection across 12 non-overlapping 500-hour PJM blocks spanning four seasons across 2013, 2015, and 2017 ($w=h=24$ hours; Fig.~\ref{fig:pjm_prospective_multiseason} and Table~\ref{tab:prospective_multiseason}).
Each block screens the 212 flat kernels using training diagnostics alone to form a top-quarter ($53/212$) shortlist, selects one model strictly on the 27 chronological validation origins, and evaluates that model once on the 77 held-out test origins alongside validation-selected classical and persistence baselines (restricting to flat kernels based on 24-hour retrospective winners is a hindsight library restriction noted as a limitation, and we report both all 12 blocks and the 11 strictly out-of-sample blocks excluding the overlapping \texttt{2013-Winter} slice).

Removing retrospective selection eliminates the apparent quantum advantage against classical baselines.
Across all 12 seasonal blocks (and all 11 strictly out-of-sample blocks), neither alignment-screened nor unscreened prospective quantum models outperform both validation-tuned RBF and validation-selected persistence in a single block (0 of 12 for both SVR and KRR; across all tested diagnostics, only complexity-ratio screening beats both references in the overlapping \texttt{2013-Winter} block, leaving 0 of 11 strictly out-of-sample blocks for every tested rule; Table~\ref{tab:prospective_multiseason}).
Aggregate medians across the 12 blocks consistently favor daily persistence ($0.621$), validation-selected persistence ($0.555$), full-window linear ridge ($0.504$), and validation-tuned matched RBF ($0.471$ SVR; $0.440$ KRR) over alignment-screened quantum kernels ($0.295$ SVR; $0.208$ KRR).

Within the quantum library, centered regression alignment delivers substantially higher shortlist fidelity than geometric difference, while finite validation noise limits downstream accuracy separation.
Alignment retains the block's best SVR kernel in 10 of 12 blocks (9 of 11 out-of-sample) versus 0 of 12 for $g_{10^{-7}}$ and 2 of 12 for $g_{10^{-2}}$, cuts downstream validation fits by 75\%, and avoids the sharp accuracy loss caused by $g_{10^{-2}}$ (notably under KRR: median $0.208$ vs.\ $-0.074$, $p=0.0005$, $p_{\mathrm{Holm}}=0.0059$; Table~\ref{tab:prospective_multiseason}).
On held-out $R^2$, however, alignment shows no statistically detectable difference from default $g_{10^{-7}}$ ($p=0.424$ SVR, $p=0.700$ KRR) or unscreened full-grid validation selection ($p=0.469$ SVR, $p=0.734$ KRR), reflecting the finite-sample variance of 27-origin chronological validation blocks.

\begin{table}[t]
\centering
\caption{\textbf{Daily persistence, linear ridge, and validation-tuned RBF exceed every prospective quantum rule in median and mean $R^2$ across 12 PJM blocks (11 strictly out-of-sample).}
Across both 12-block (2013--2017) and 11-block summaries, daily persistence, validation-selected persistence, full-window linear ridge, and validation-tuned matched RBF outperform every prospective quantum rule on both median and mean $R^2$, and alignment-screened and unscreened quantum models beat both validation-tuned RBF and validation-selected persistence in 0/12 (0/11) blocks despite alignment retaining 10/12 (9/11) SVR winners.
Every quantum model and classical baseline is selected strictly without test access using 303 training and 27 validation origins and evaluated once on 77 held-out test origins ($w=h=24$ hours); $\to\text{val}$ denotes a top-25\% (53/212) training shortlist over the 212 flat kernels followed by validation selection, and validation-selected persistence chooses between 24-hour and 168-hour lags on validation data.
Values outside parentheses summarize all 12 blocks, values in parentheses exclude the overlapping \texttt{2013-Winter} block, and winner retention counts shortlists containing the block's retrospective quantum test oracle (n/a, not applicable).}
\label{tab:prospective_multiseason}
\scriptsize
\setlength{\tabcolsep}{4pt}
\begin{adjustbox}{max width=\linewidth}
\begin{tabular}{lrrrrrr}
\toprule
& \multicolumn{3}{c}{SVR} & \multicolumn{3}{c}{KRR} \\
\cmidrule(lr){2-4}\cmidrule(lr){5-7}
Method (prospective unless noted) & Median $R^2$ & Mean $R^2$ & Winners & Median $R^2$ & Mean $R^2$ & Winners \\
\midrule
Daily persistence (24h, fixed lag) & $0.621$ ($0.630$) & $0.496$ ($0.534$) & n/a & $0.621$ ($0.630$) & $0.496$ ($0.534$) & n/a \\
Weekly persistence (168h, fixed lag) & $0.366$ ($0.466$) & $0.132$ ($0.160$) & n/a & $0.366$ ($0.466$) & $0.132$ ($0.160$) & n/a \\
Val.-selected persistence (24h/168h) & $0.555$ ($0.561$) & $0.435$ ($0.491$) & n/a & $0.555$ ($0.561$) & $0.435$ ($0.491$) & n/a \\
Full-window linear ridge (val-tuned) & $0.504$ ($0.557$) & $0.473$ ($0.477$) & n/a & $0.504$ ($0.557$) & $0.473$ ($0.477$) & n/a \\
Validation-tuned matched RBF & $0.471$ ($0.455$) & $0.389$ ($0.359$) & n/a & $0.440$ ($0.415$) & $0.261$ ($0.223$) & n/a \\
Fixed-setting matched RBF (val-sel.) & $0.571$ ($0.504$) & $0.347$ ($0.319$) & n/a & $0.259$ ($0.227$) & $0.084$ ($0.027$) & n/a \\
\midrule
Quantum: top-25\% $A_{\mathrm{reg}}\to$ val & $0.295$ ($0.230$) & $0.304$ ($0.270$) & 10/12 (9/11) & $0.208$ ($0.185$) & $0.251$ ($0.216$) & 5/12 (4/11) \\
Quantum: full grid (no screen) $\to$ val & $0.227$ ($0.224$) & $0.256$ ($0.218$) & 12/12 (11/11) & $0.216$ ($0.136$) & $0.179$ ($0.138$) & 12/12 (11/11) \\
Quantum: top-25\% $g_{10^{-7}}\to$ val & $0.293$ ($0.230$) & $0.253$ ($0.220$) & 0/12 (0/11) & $0.216$ ($0.136$) & $0.173$ ($0.129$) & 2/12 (2/11) \\
Quantum: top-25\% $\sqrt{s_{\mathrm C,\lambda}/s_{\mathrm Q,\lambda}}\to$ val & $0.289$ ($0.222$) & $0.243$ ($0.197$) & 1/12 (1/11) & $0.216$ ($0.136$) & $0.161$ ($0.113$) & 4/12 (4/11) \\
Quantum: top-25\% $g_{10^{-2}}\to$ val & $0.075$ ($0.062$) & $0.188$ ($0.151$) & 2/12 (2/11) & $-0.074$ ($-0.146$) & $-0.037$ ($-0.097$) & 1/12 (1/11) \\
Quantum: random 25\% (200 draws) $\to$ val & $0.281$ ($0.202$) & $0.266$ ($0.228$) & n/a & $0.148$ ($0.071$) & $0.136$ ($0.088$) & n/a \\
Quantum test oracle (retrospective) & $0.570$ ($0.532$) & n/a & n/a & $0.420$ ($0.380$) & n/a & n/a \\
\bottomrule
\end{tabular}
\end{adjustbox}
\end{table}

Longer look-back windows and higher-dimensional benchmarks point to the same transferability limits.
Extending the EPF look-back from $w=24$ to $w=96$ hours degrades the top quantum SVR and KRR scores across all five markets even as maximum $g_\epsilon$ rises sharply, while uncompressed full-window RBF also declines in three markets (Supplementary Tables~14 and~15).
Likewise, in descriptive out-of-domain tests across six standard multivariate benchmarks (Traffic, four Electricity Transformer Temperature datasets, and Electricity; 1,500 observations, $w=96$, $h=24$), fixed RBF or temporal persistence leads on five of six tasks, leaving only a small retrospective quantum margin on ETTm2 SVR ($0.129$ vs.\ $0.040$ RBF; Supplementary Note~4 and Supplementary Tables~17--20).

\subsection*{Geometric difference is sensitive to hardware perturbations despite stable forecasting accuracy}

To evaluate how forecasting accuracy and geometric pre-screening behave on superconducting hardware, we executed four shallow flat-encoded circuits (PQK-RU12, PQK-RU26, PQK-RU19, and QK-RU30) on a 200-hour PJM cohort across IBM Nighthawk R2 (\texttt{ibm\_chicago}, \texttt{ibm\_phoenix}) and Heron R2 (\texttt{ibm\_fez}) processors at 1,024 unmitigated shots per circuit (Methods; circuit parameters in Supplementary Table~21).
Across all four circuits, hardware forecasting $R^2$ tracks exact statevector simulation closely, showing that shallow one- and two-layer encodings tolerate current device noise well (Table~\ref{tab:hardware}; for single-layer QK-RU30, all 4,455 Table~\ref{tab:hardware} overlap circuits, as well as all 9,416 overlap circuits in the unsubsampled diagnostic run below, compile to depth~5 and zero two-qubit depth after cancelling the data-independent trailing CZ block).
Placing these hardware forecasts against matched classical controls echoes the simulation results: PQK-RU12 and PQK-RU26 beat matched flat RBF under KRR only while trailing it under SVR, matched RBF beats both PQK-RU19 and QK-RU30, and 24-hour daily persistence ($R^2=0.916$--$0.919$) exceeds every quantum and classical kernel model on this 8.3-day slice (Table~\ref{tab:hardware}).

\begin{table}[t]
\centering
\caption{\textbf{IBM hardware forecasting $R^2$ tracks statevector simulation while trailing daily persistence, whereas 16-qubit PQK-RU19 exhibits sharp $g_\epsilon$ inflation.}
Forecasting $R^2$ and regularized geometric difference $g_\epsilon$ ($\epsilon_{\mathrm{num}}=10^{-7}$) measured at 1,024 unmitigated shots per Pauli basis or overlap circuit on the 200-hour PJM cohort across IBM Nighthawk R2 (\texttt{ibm\_chicago} and \texttt{ibm\_phoenix} combined; mean $\pm$ sample s.d.\ over 3 runs for PQK-RU12, 5 for PQK-RU26, 4 for PQK-RU19, and 3 for QK-RU30) and Heron R2 (\texttt{ibm\_fez}; single run), compared with noiseless statevector simulation ($R^2_{\mathrm{sim}}$, $g_{\epsilon,\mathrm{sim}}$), matched flat RBF (bandwidth $\gamma=1/n$), and 24-hour daily persistence ($R^2_{\mathrm{daily}}$) on identical windows.
PQK-RU12 and PQK-RU26 use $w=24$ hours, $h=12$ hours, $n=12$, and $L=2$ ($R^2_{\mathrm{daily}}=0.916$), whereas PQK-RU19 ($n=16$, $L=1$) and QK-RU30 ($n=12$, $L=1$) use $w=48$ hours and $h=6$ hours ($R^2_{\mathrm{daily}}=0.919$).
Daily persistence exceeds every tested kernel model across all four circuits, while PQK-RU19 $g_\epsilon$ rises from $2.475$ in simulation to $10.69$ ($4.32\times$) on Heron R2 and $19.40\pm 0.69$ ($7.84\times$ mean) on Nighthawk R2 despite stable KRR $R^2$ ($0.838$ versus $0.838$).
QK-RU30 was omitted on Heron R2 (N/A) due to quadratic overlap circuit cost and uses 30 uniformly spaced training windows on both hardware and simulation.}
\label{tab:hardware}
\scriptsize
\setlength{\tabcolsep}{3.5pt}
\begin{adjustbox}{max width=\linewidth}
\begin{tabular}{llrrrrrrr}
\toprule
Kernel & Regr. & $R^2_{\mathrm{Nighthawk}}$ & $R^2_{\mathrm{Heron}}$ & $R^2_{\mathrm{sim}}$ & $R^2_{\mathrm{RBF}}$ & $R^2_{\mathrm{daily}}$ & $g_{\epsilon,\mathrm{Nighthawk}}$ / $g_{\epsilon,\mathrm{Heron}}$ & $g_{\epsilon,\mathrm{sim}}$ \\
\midrule
PQK-RU12 & SVR & $0.716\pm 0.004$ & $0.718$ & $0.728$ & $0.770$ & $0.916$ & \multirow{2}{*}{$21.27\pm 0.85$ / $21.31$} & \multirow{2}{*}{$20.38$} \\
PQK-RU12 & KRR & $0.705\pm 0.014$ & $0.687$ & $0.721$ & $0.570$ & $0.916$ & & \\
PQK-RU26 & SVR & $0.721\pm 0.004$ & $0.734$ & $0.729$ & $0.770$ & $0.916$ & \multirow{2}{*}{$19.06\pm 0.45$ / $17.89$} & \multirow{2}{*}{$17.25$} \\
PQK-RU26 & KRR & $0.705\pm 0.018$ & $0.731$ & $0.723$ & $0.570$ & $0.916$ & & \\
PQK-RU19 & SVR & $0.807\pm 0.006$ & $0.804$ & $0.807$ & $0.832$ & $0.919$ & \multirow{2}{*}{$19.40\pm 0.69$ / $10.69$} & \multirow{2}{*}{$2.475$} \\
PQK-RU19 & KRR & $0.838\pm 0.003$ & $0.821$ & $0.838$ & $0.868$ & $0.919$ & & \\
QK-RU30 & SVR & $0.722\pm 0.014$ & N/A & $0.704$ & $0.761$ & $0.919$ & \multirow{2}{*}{$1.602\pm 0.077$ / N/A} & \multirow{2}{*}{$1.709$} \\
QK-RU30 & KRR & $0.756\pm 0.005$ & N/A & $0.767$ & $0.856$ & $0.919$ & & \\
\bottomrule
\end{tabular}
\end{adjustbox}
\end{table}

\begin{figure}[tbp]
  \centering
  \includegraphics[width=0.96\textwidth]{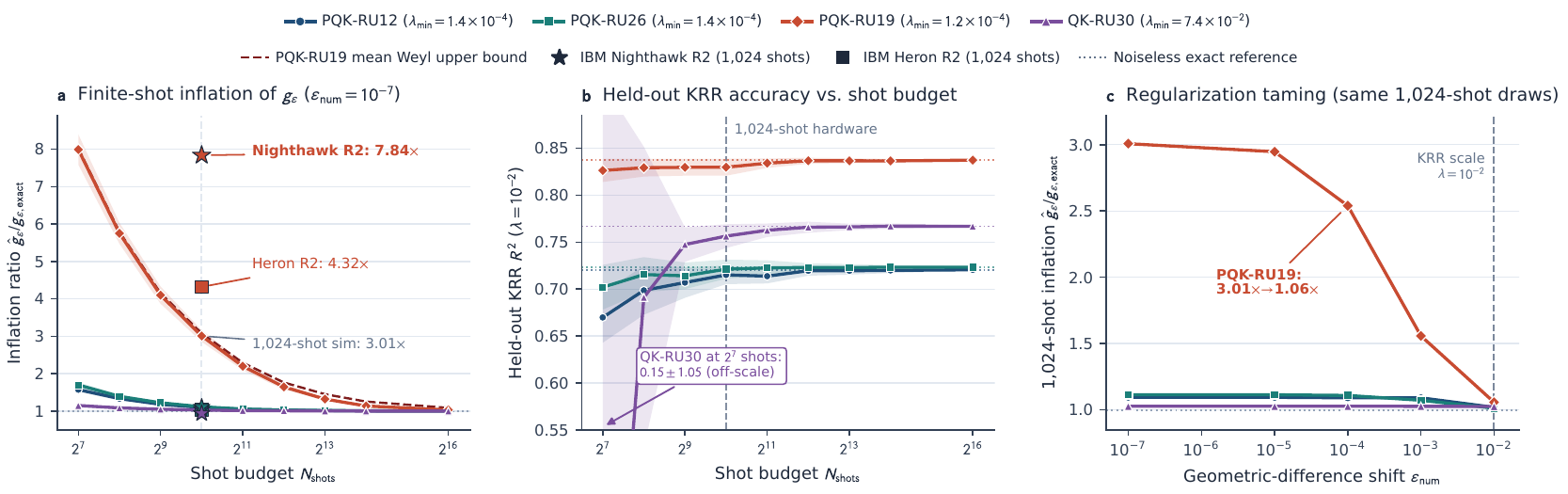}
  \caption{\textbf{Finite-shot noise and device perturbations inflate $g_\epsilon$ on 16-qubit PQK-RU19 even while KRR accuracy remains stable.}
  Points average 50 independent-marginal zero-noise binomial sampling draws per circuit (re-estimating the PQK bandwidth $\eta$ per draw) across nine shot budgets $N_{\mathrm{shots}}\in\{2^7,\ldots,2^{14},2^{16}\}$ per Pauli basis (PQK) or per pairwise overlap circuit (QK-RU30) with $\pm 1$ s.d.\ bands; legend values list $\lambda_{\min}=\lambda_{\min}(K_{\mathrm{C}})$ of each matched classical RBF Gram matrix.
  \textbf{a}, Relative inflation $\hat{g}_\epsilon/g_{\epsilon,\mathrm{exact}}$ ($\epsilon_{\mathrm{num}}=10^{-7}$) alongside the mean simulated relative exact Weyl upper bound from Eq.~\eqref{eq:weyl_g_bound} for PQK-RU19 (dashed curve) and observed IBM Nighthawk R2 (stars) and Heron R2 (squares) values at 1,024 shots.
  Zero-noise 1,024-shot sampling inflates PQK-RU19 by $3.01\times$, while Heron R2 ($4.32\times$) and Nighthawk R2 ($7.84\times$ mean) exceed simulation due to additional device perturbations and localized, input-dependent $Y$-basis residuals on Nighthawk R2; the other three circuits sit near or below simulation.
  \textbf{b}, Held-out KRR $R^2$ ($\lambda=10^{-2}$, dotted noiseless references; off-scale 128-shot QK-RU30 point at $0.15\pm 1.05$ annotated) remains stable at 1,024 shots because KRR regularizes $K_{\mathrm{Q}}$ without inverting $K_{\mathrm{C}}+\epsilon_{\mathrm{num}}I$.
  \textbf{c}, Raising $\epsilon_{\mathrm{num}}$ toward $\lambda=10^{-2}$ tames 1,024-shot PQK-RU19 inflation from $3.01\times$ to $1.06\times$, exposing a direct tradeoff with the strictly negative test correlation in Fig.~\ref{fig:epf_reg_sensitivity} and Table~\ref{tab:reg_sensitivity}.}
  \label{fig:hardware_shot_scaling}
\end{figure}

In sharp contrast with forecasting stability, hardware $g_\epsilon$ on 16-qubit PQK-RU19 inflates from $2.475$ in exact simulation to $10.69$ ($4.32\times$) on Heron R2 and $19.40\pm 0.69$ ($7.84\times$ mean) on Nighthawk R2 even while KRR $R^2$ stays unchanged ($0.838$ vs.\ $0.838$).
A two-sided Weyl spectral perturbation bound explains this amplification.
Writing $M = K_{\mathrm{C}}+\epsilon_{\mathrm{num}}I$, denoting the spectral norm by $\|\cdot\|_\infty$, and setting $\Delta = \hat{K}_{\mathrm{Q},+}-K_{\mathrm{Q}}$ for the symmetric perturbation of the positive-semidefinite-clipped quantum Gram estimate $\hat{K}_{\mathrm{Q},+}$ (with $\hat{g}_\epsilon$ denoting Eq.~\eqref{eq:g_numerical} evaluated with $\hat{K}_{\mathrm{Q},+}$), Weyl's inequality yields
\begin{equation}
  \left|\hat{g}_\epsilon^2 - g_\epsilon^2\right|
  \le
  \left\|M^{-1/2}\Delta M^{-1/2}\right\|_\infty
  \le
  \frac{\|\Delta\|_\infty}{\lambda_{\min}(K_{\mathrm C}) + \epsilon_{\mathrm{num}}},
  \label{eq:weyl_g_bound}
\end{equation}
which holds across all 19 hardware runs (the 18 Table~\ref{tab:hardware} runs plus the unsubsampled QK-RU30 diagnostic, tight within $1\%$ on PQK-RU19 and within $0.25\%$ on unsubsampled QK-RU30; Supplementary Note~5) and accommodates slight downward shifts such as QK-RU30 ($1.602$ vs.\ $1.709$).
Because PQK-RU19 pairs a small noiseless value ($g_\epsilon^2=6.13$) with an ill-conditioned classical reference ($\lambda_{\min}(K_{\mathrm{C}})=1.16\times 10^{-4}$), even modest Gram perturbations amplify strongly in $g_\epsilon$, whereas KRR solves $(K_{\mathrm{Q}}+\lambda I)^{-1}Y$ at $\lambda=10^{-2}$ without inverting $K_{\mathrm{C}}+\epsilon_{\mathrm{num}}I$ (Fig.~\ref{fig:hardware_shot_scaling}b).

Combining Eq.~\eqref{eq:weyl_g_bound} with zero-noise finite-shot simulations quantifies statistical shot noise separately from additional hardware perturbations (Fig.~\ref{fig:hardware_shot_scaling}a; full shot-scaling table and residual decomposition in Supplementary Note~5 and Supplementary Table~22).
At 1,024 shots, noiseless sampling alone inflates PQK-RU19 roughly threefold (mean $7.44\pm 0.39$, confirmed by exact 16-qubit joint-basis sampling at $7.36\pm 0.36$), while the other three circuits sit near or below simulation because either $g_\epsilon^2$ is already large (PQK-RU12 and PQK-RU26) or 30-window subsampling keeps $\lambda_{\min}(K_{\mathrm{C}})$ well-conditioned (QK-RU30; an additional raw-count-verified unsubsampled 107-window \texttt{ibm\_chicago} diagnostic run without pre-fit PSD projection yields an indefinite Gram matrix that inflates $g_\epsilon$ to $49.7$ and collapses KRR, Supplementary Note~5).
Inspecting the saved single-qubit Bloch vectors of PQK-RU19 reveals why Nighthawk R2 ($19.40$) exceeds Heron R2 ($10.69$) despite achieving higher KRR accuracy ($0.838$ vs.\ $0.821$): measured Pauli features carry localized, input-dependent $Y$-component residuals concentrated on one to three qubits (on \texttt{ibm\_chicago}, qubit \texttt{q5} exhibits $r=0.971$ training and $r=0.964$ test residual correlation across runs 11 days apart), accompanied by empirical single-qubit Bloch-norm excursions $|\mathbf{r}_q|^2>1$ reaching $1.29$ on \texttt{ibm\_chicago} (\texttt{q5}) and $1.31$ on \texttt{ibm\_phoenix} (\texttt{q7}; Supplementary Note~5).
Per-circuit transpilation diagnostics across all 2,130 PQK-RU19 circuits confirm that paired $X$- and $Y$-basis circuits mapped to identical physical qubits on all 710 input windows (zero SWAP routing and no final qubit permutation), while aggregate gate counts and depths differed across bases and inputs (for example, $77\text{--}78$ vs.\ $76$ $\sqrt{X}$ gates on \texttt{ibm\_chicago}); because the archived logs omit full transpiled gate sequences, they do not separate compilation, basis-rotation, and coherent device-error contributions, motivating shared parametric state-preparation compilation in future PQK workflows.
Finally, raising $\epsilon_{\mathrm{num}}$ from $10^{-7}$ to $10^{-2}$ suppresses 1,024-shot PQK-RU19 inflation from $3.01\times$ to $1.06\times$ (Fig.~\ref{fig:hardware_shot_scaling}c), revealing a direct tradeoff between measurement stability and the spectral ranking inversion established in Fig.~\ref{fig:epf_reg_sensitivity} and Table~\ref{tab:reg_sensitivity}.

\section*{Discussion}

Our theoretical and empirical results clarify the spectral and practical limits of quantum-kernel pre-screening.
Reference~\cite{Huang2021} introduced the unregularized geometric difference $g_{\mathrm{CQ}}$ as a worst-case complexity bound establishing a necessary condition for large classical-to-quantum separation, whereas applied workflows often repurpose its regularized form $g_\epsilon$ to rank circuits before training.
On classical electricity-price forecasting, three coupled effects break that ranking use.
First, worst-case separation ignores the forecasting target, allowing ill-conditioned classical directions to produce extreme $g_\epsilon$ values on weak predictors.
Second, unit-diagonal trace conservation couples measurement stability directly to exponential concentration~\cite{Thanasilp2024}: small $\epsilon_{\mathrm{num}}$ leaves $g_\epsilon$ vulnerable to finite-shot and hardware perturbations (Eq.~\eqref{eq:weyl_g_bound}), whereas raising $\epsilon_{\mathrm{num}}$ or expanding the classical reference into rougher kernels ($g_{\epsilon,\mathrm{MKL}}$) stabilizes the classical tail inverse yet rewards concentrated ($K_{\mathrm{Q}}\approx I_N$) and off-signal-spike circuits over smooth classical-subspace forecasters.
Our controlled synthetic benchmarks confirm that this inversion reflects target-subspace geometry: when targets lie in a quantum tail subspace, geometric diagnostics flip positive within the matched flat library.
Third, retrospective selection over hundreds of circuits against one fixed classical kernel introduces optimism that largely disappears once persistence baselines, linear ridge, paired uncertainty, and prospective seasonal validation are applied.
As both our simulation (BE and FR KRR) and hardware (PQK-RU12 and PQK-RU26 KRR) results demonstrate, a quantum kernel can outperform a competitive classical kernel while still trailing simple temporal persistence.

Taken together, these results distinguish geometric separation, training-set alignment, out-of-sample generalization, and hardware stability as distinct empirical axes.
Effective quantum-kernel pre-screening requires more than identifying geometrically distinctive or target-aligned representations; a practical criterion must indicate whether those properties translate into held-out accuracy so computational savings do not come at the expense of forecasting skill.
The retrospective-to-prospective gap likewise separates demonstrating that a competitive quantum configuration exists inside a large architecture and hyperparameter library from demonstrating that it can be identified reliably without access to test outcomes.
On superconducting hardware, regularized geometric difference on 16-qubit PQK-RU19 rose by $7.84\times$ on average across four Nighthawk R2 runs (up to $8.12\times$) under finite-shot and device perturbations while downstream forecasting accuracy closely matched noiseless simulation (whereas PQK-RU12, PQK-RU26, and QK-RU30 stayed close to simulation), showing that diagnostic sensitivity need not mirror predictive sensitivity and that practical screening criteria must be evaluated for robustness to finite-shot and hardware perturbations alongside ranking reliability.

These findings motivate a four-stage protocol for evaluating quantum kernels on time series.
First, quantify temporal autocorrelation and seasonality before quantum encoding, and benchmark against persistence, calendar, linear ridge, and validation-tuned classical kernels on identical held-out origins.
Second, remove structurally constant circuits and exact fidelity duplicates before counting candidate budgets or reporting rankings.
Third, pair target-aware training diagnostics ($A_{\mathrm{reg}}$ and realized model complexities) with chronological validation, using $g_\epsilon$ as a geometric sanity check whose sensitivity to $\epsilon_{\mathrm{num}}$ and $\lambda_{\min}(K_{\mathrm{C}})$ is reported explicitly.
Fourth, before interpreting elevated hardware $g_\epsilon$ as enhanced quantum expressivity, test it against Eq.~\eqref{eq:weyl_g_bound} at the experimental shot budget, guard overlap matrices against indefiniteness, and compile PQK circuits from a single shared parametric state-preparation template on a fixed physical layout across windows and Pauli bases so per-circuit gate synthesis cannot vary across bases or inputs ~\cite{Wang2021NISQ,Hubregtsen2022,Miroszewski2024Shots,Sipakov2026HardwareQK}.

These conclusions are conditional on the evaluated kernel families, classical references, preprocessing choices, and forecasting tasks (500-hour electricity-market slices, 1,500-row multivariate benchmarks, up to 16 qubits, shallow one- and two-layer re-uploading circuits, fixed classical and quantum regressor grids, and a hindsight-restricted flat-encoding prospective library with 27-origin validation blocks).
Our controlled quantum tail-subspace benchmarks show that the diagnostic sign reverses when targets reside in quantum-favored spectral directions, so these findings do not establish that geometric-difference screening fails in every learning setting or rule out quantum-kernel gains under different representations or target distributions.
They delineate the conditions under which standard pre-screening criteria break down on smooth sequential data.
Key future directions include extending projected quantum representations beyond single-qubit expectations to capture richer multi-qubit local correlations via local quantum overlapping tomography~\cite{araujo2022lqot}, evaluating larger qubit counts, deeper adaptive circuits, non-convex classical baselines, and physically quantum-generated datasets beyond synthetic tail-subspace controls, and performing cost-normalized studies that weigh screening or accuracy gains against the combined budget of quantum measurements, Gram-matrix construction, and classical fitting.

\section*{Methods}

\subsection*{Forecasting formulations and chronological windowing}
Given a multivariate time series $\{\mathbf{s}_t\}_{t=1}^T$ with $\mathbf{s}_t\in\mathbb{R}^{m+p}$ containing $m$ endogenous target variables and $p$ exogenous covariates, we construct supervised window pairs $(\mathbf{X}_t,\mathbf{Y}_t)$ from historical inputs $\mathbf{X}_t=[\mathbf{s}_{t-w+1},\ldots,\mathbf{s}_t]$ and future targets $\mathbf{Y}_t=[\mathbf{y}_{t+a+1},\ldots,\mathbf{y}_{t+a+h}]$ with look-back window $w$, forecast horizon $h$, gap $a=0$, and unit stride (Fig.~\ref{fig:forecasting_formulations}).
For the five hourly EPF markets (PJM, NP, BE, FR, and DE; 500 consecutive rows each), $m=1$ day-ahead electricity price and $p=2$ market-specific load or generation forecasts yield $d_y=h=24$ outputs.
Each 500-hour series is split chronologically 70\%/10\%/20\% (350 training, 50 validation, and 100 test hours), and each supervised window is assigned to the partition containing its entire $h$-step target interval so that no target trajectory crosses a partition boundary, while historical look-back inputs may draw on observations from earlier partitions available at the forecast origin (303 training windows at $w=24$ and 231 at $w=96$, plus 27 validation and 77 held-out test origins at each look-back).
Per-series standardization is fit exclusively on the chronological training hours, followed by coordinate-wise input-window standardization fit strictly on the training windows, with both fitted transforms applied unchanged to validation and test data.
For the out-of-domain benchmarks (Traffic, ETTh1, ETTh2, ETTm1, ETTm2, and Electricity; 1,500 rows each, $w=96$), Traffic and ETT forecast all channels jointly ($m=862$, $d_y=20{,}688$ and $m=7$, $d_y=168$) using deterministic subsampling of 256 training and 128 test windows, while Electricity forecasts column \texttt{OT} using 320 covariates across all admissible windows (Supplementary Note~4).

\subsection*{Dimension matching, classical references, and temporal baselines}
To map an input window of $d_{\mathrm{raw}}$ coordinates onto $n$ qubits without principal-component leakage, flat encoding partitions the flattened $w(m+p)$-dimensional vector into $n$ contiguous blocks $B_0,\ldots,B_{n-1}$ and averages each block, $x_q = |B_q|^{-1}\sum_{k\in B_q} z_k$ ($q=0,\ldots,n-1$), whereas time-aware encoding applies boundaries $b_q=\lfloor q(m+p)/n\rfloor$ ($q=0,\ldots,n$) independently at each time step $\tau\in\{0,\ldots,w-1\}$ to average coordinates $b_q,\ldots,b_{q+1}-1$ when nonempty and repeat coordinate $b_q$ in contiguous blocks when $m+p<n$, forming $X=(\mathbf{x}_0,\ldots,\mathbf{x}_{w-1})\in\mathbb{R}^{w\times n}$ (Supplementary Note~1).
The fixed classical reference is the matched RBF kernel $k_{\mathrm{RBF}}(\mathbf{x}_i,\mathbf{x}_j)=\exp(-\gamma\|\mathbf{x}_i-\mathbf{x}_j\|_2^2)$ evaluated on the same encoded representation with $\gamma=1/n$ (flat) and $\gamma=1/(wn)$ (time-aware), adapting the PennyLane geometric-difference workflow to chronological multistep regression~\cite{pennylane_demo,Huang2021} (comparison of RBF bandwidth protocols in Supplementary Table~2).
In the classical reference checks (Supplementary Note~3), we additionally evaluate uncompressed full-window RBF, validation-tuned RBF over bandwidth multipliers $\{1/8,1/4,1/2,1,2,4,8\}$, SVR $(C,\epsilon_{\mathrm{SVR}})\in\{0.1,1,10\}\times\{0.025,0.1,0.4\}$, and KRR $\lambda\in\{10^{-4},\ldots,1\}$, plus uncompressed multi-output linear ridge over $\lambda_{\mathrm{ridge}}\in\{10^{-2},\ldots,10^8,\infty\}$ with an unpenalized intercept.
Target-only temporal baselines evaluated on identical test origins include last-value persistence, input-window mean, 24-hour daily persistence ($\hat{y}_{t+j}=y_{t+j-24}$ for lead $j=1,\ldots,h$), 168-hour weekly persistence, and a weekday/weekend calendar rule using the 168-hour lag on Saturday through Monday and the 24-hour lag otherwise.

\subsection*{Quantum feature maps and kernel families}
Each feature map prepares $\ket{\psi_\nu(\mathbf{x})}=U_\nu(\mathbf{x})\ket{0}^{\otimes n}$ through $L\in\{1,2\}$ data re-uploading layers~\cite{PerezSalinas2020}, written schematically as $U_\nu(\mathbf{x})=\prod_{\ell=0}^{L-1} W_\nu^{(\ell)}E_\nu^{(\ell)}(\mathbf{x})$, where $E_\nu^{(\ell)}$ is the input-dependent data-uploading block (with layer-dependent angle scalings tabulated in Supplementary Table~4) and $W_\nu^{(\ell)}$ is the layer-$\ell$ entangling block.
Time-aware counterparts apply sequential blocks $B_{\nu,\tau}^{(\ell)}=W_\nu^{(\ell)}T_\nu(\tau)E_\nu^{(\ell)}(\mathbf{x}_\tau)$ across $\tau=0,\ldots,w-1$, where $T_\nu(\tau)$ is a temporal phase-marker layer encoding relative step angles $\varphi_\tau=\pi\tau/\max(w-1,1)$.
The library spans 34 base circuits (RU1--RU34) and their time-aware counterparts (RU1-T--RU34-T) varying rotation axes, nonlinear uploads ($x^2$, $\sin x$, $\tanh x$, pairwise products, global statistics), and connectivity (CNOT/CZ rings, alternating/brick-wall, open-chain, dilated, and all-to-all; complete gate tables and circuit diagrams appear in Supplementary Note~1).
Fidelity quantum kernels compute $k_{\mathrm{QK}}^{(\nu)}(\mathbf{x}_i,\mathbf{x}_j)=|\langle\psi_\nu(\mathbf{x}_i)\mid\psi_\nu(\mathbf{x}_j)\rangle|^2$.
One-local projected quantum kernels~\cite{Huang2021,Suzuki2024PQK} extract single-qubit Bloch vectors $\mathbf{r}_q(\mathbf{x})=(\langle X_q\rangle_{\mathbf{x}},\langle Y_q\rangle_{\mathbf{x}},\langle Z_q\rangle_{\mathbf{x}})\in\mathbb{R}^3$ ($q=0,\ldots,n-1$), concatenate $\mathbf{v}_\nu(\mathbf{x})=(\mathbf{r}_0(\mathbf{x}),\ldots,\mathbf{r}_{n-1}(\mathbf{x}))\in\mathbb{R}^{3n}$, and apply $k_{\mathrm{PQK}}^{(\nu)}(\mathbf{x}_i,\mathbf{x}_j)=\exp(-\eta\|\mathbf{v}_\nu(\mathbf{x}_i)-\mathbf{v}_\nu(\mathbf{x}_j)\|_2^2)$ with training-data variance-normalized bandwidth $\eta=1/(3n(\operatorname{Var}(\mathbf{v}_\nu)+10^{-8}))$.
All three kernel families (RBF, QK, PQK) have unit diagonal.
Under initial state $\ket{0}^{\otimes n}$, flat RU5, RU14, RU20, and RU22 and time-aware RU14-T, RU20-T, and RU22-T preserve $\ket{0}^{\otimes n}$ up to global phase, yielding constant all-ones Gram matrices (56 configurations per market and look-back), and 30 fidelity kernels duplicate another kernel entrywise within $10^{-11}$ under a fixed terminal entangling unitary $W$ applied after the last data upload ($W^\dagger W=I$, which cancels inside fidelity overlaps while transforming single-qubit Bloch vectors in PQK), leaving 458 distinct active kernels.

\subsection*{Diagnostics, regression models, and evaluation metrics}
The numerically regularized geometric difference $g_\epsilon$ (Eq.~\eqref{eq:g_numerical}, default $\epsilon_{\mathrm{num}}=10^{-7}$) is evaluated after symmetric positive-semidefinite clipping of $K_{\mathrm{Q}}$ before taking its square root, and we denote its unregularized limit ($\epsilon_{\mathrm{num}}\to 0$) for positive-definite $K_{\mathrm{C}},K_{\mathrm{Q}}\succ 0$ by $g_{\mathrm{CQ}}$ (Supplementary Table~1).
For positive-definite training Gram matrices $K_{\mathrm{C}},K_{\mathrm{Q}}\succ 0$ and multistep targets $Y\in\mathbb{R}^{N\times d_y}$ with $s_{\mathrm{Q},0}(Y)>0$, the unregularized model complexity $s_{K,0}(Y)=\operatorname{Tr}[Y^{\mathrm{T}}K^{-1}Y]$ satisfies $\sqrt{s_{\mathrm{C},0}(Y)/s_{\mathrm{Q},0}(Y)}\le g_{\mathrm{CQ}}$, and numerically we evaluate $s_{K,\epsilon}(Y)=\operatorname{Tr}[Y^{\mathrm{T}}(K+\epsilon_{\mathrm{num}}I)^{-1}Y]$ and $s_{K,\lambda}(Y)=\operatorname{Tr}[Y^{\mathrm{T}}(K+\lambda I)^{-1}Y]$ at the KRR regularization scale $\lambda=10^{-2}$ (Supplementary Table~6).
Centered regression kernel--target alignment $A_{\mathrm{reg}}(K,Y)$ (Eq.~\eqref{eq:regression_alignment})~\cite{cristianini2001alignment,Cortes2012,Hubregtsen2022} is formally undefined whenever $K$ is constant ($K_c=0$); the full-grid PJM scatter plot (Fig.~\ref{fig:pjm_diagnostics}b) uses the archived finite values for the 56 constant configurations, whereas all 458-kernel summary statistics exclude constant maps entirely.
Downstream predictors fit multi-output KRR ($A=(K+\lambda I)^{-1}Y$, $\lambda=10^{-2}$) and independent per-step SVR ($C=1.0$, $\epsilon_{\mathrm{SVR}}=0.1$) in \texttt{scikit-learn}~\cite{Pedregosa2011} on training data alone.
EPF forecasting accuracy uses the uniform average of per-step $R^2$ across $d_y=24$ steps; multivariate benchmarks with constant test coordinates use pooled $R^2_{\mathrm{pooled}}=1-\sum_{i,j}(y_{ij}-\hat{y}_{ij})^2/\sum_{i,j}(y_{ij}-\bar{y}_j)^2$.

\subsection*{Uncertainty, regularization sensitivity, and prospective multi-season protocol}
Paired 95\% percentile confidence intervals for 24-hour EPF gains over fixed RBF and persistence use 2,000 moving-block bootstrap resamples~\cite{Kunsch1989} of 24 consecutive hourly test origins drawn jointly across compared models on the 77 held-out origins, preserving overlapping-horizon serial dependence~\cite{Diebold1995}.
For the regularization sensitivity study, we re-simulated all 458 distinct active kernels across all five markets at $w=24$ and PJM at $w=96$ (12 comparisons) over $\epsilon_{\mathrm{num}}\in\{10^{-9},10^{-7},10^{-5},10^{-4},10^{-3},10^{-2}\}$.
In the prospective PJM study, 12 non-overlapping 500-hour blocks from 2013, 2015, and 2017 (January, April, July, and October) each score all 212 flat kernels; top-25\% (53/212) training shortlists pass to chronological validation selection on 27 validation origins before a single test evaluation on 77 origins, compared via exploratory two-sided Wilcoxon signed-rank tests with Holm--Bonferroni adjustment across the 12 paired tests.

\subsection*{Spectral decomposition, multi-kernel SDP minimization, and controlled synthetic benchmarks}
To evaluate the deterministic spectral bounds in Supplementary Note~6 (Supplementary Proposition~2), we eigendecompose each matched classical training Gram matrix $K_{\mathrm{C}}=\sum_{j=1}^N\mu_j\mathbf{v}_j\mathbf{v}_j^{\mathrm T}$ into a leading subspace $P_{\mathrm{sig}}$ ($\mu_j\ge\mu_{\mathrm{sig}}:=\mu_{r_{\mathrm{sig}}}>0$) and an orthogonal tail subspace $P_\perp=I_N-P_{\mathrm{sig}}$ ($\mu_j\le\delta:=\mu_{r_{\mathrm{sig}}+1}\le\mu_{\mathrm{sig}}$), evaluated at spectral cutoffs $\tau_{\mathrm{spec}}=0.1$ and the flat-tail split $\tau_{\mathrm{spec}}=10^{-2}$, with $r_{\mathrm{sig}}=\#\{j:\mu_j\ge\tau_{\mathrm{spec}}\}$ (so $\delta<10^{-2}=\epsilon_{\mathrm{num}}$ holds strictly at the flat-tail split).
Across all six EPF tasks, writing the centered target matrix as $\tilde{Y}=HY$ (so $K_{Y,c}=\tilde{Y}\tilde{Y}^{\mathrm T}$), we compute centered target subspace energy $\tilde{\eta}_Y=\|P_{\mathrm{sig}}\tilde{Y}\|_F^2/\|\tilde{Y}\|_F^2$, target effective rank $r_Y=\|\tilde{Y}\|_F^4/\|K_{Y,c}\|_F^2$, tail spectral norm $\lambda_\perp(K_{\mathrm{Q}})=\lambda_{\max}(P_\perp K_{\mathrm{Q}}P_\perp)$, off-signal mass $m_\perp(K_{\mathrm{Q}})=N^{-1}\operatorname{Tr}(P_\perp K_{\mathrm{Q}})$, and effective rank $r_{\mathrm{eff}}(K_{\mathrm{Q}})=N^2/\|K_{\mathrm{Q}}\|_F^2$.

To extend the classical reference search motivated by Ref.~\cite{Huang2021}, we build a 20-kernel unit-diagonal positive-semidefinite classical dictionary per representation combining seven matched RBF scales, one matched $\ell_1$ Laplacian kernel, two matched Mat\'ern-$1/2$ kernels, three matched Mat\'ern-$3/2$ kernels, three matched unit-diagonal-normalized polynomial kernels of degrees 1--3, three uncompressed full-window RBF scales, and one uncompressed linear kernel.
At $\epsilon_{\mathrm{num}}\in\{10^{-7},10^{-2}\}$, we solve $g_{\epsilon,\mathrm{MKL}}^2(K_{\mathrm{Q}})=\min_{\boldsymbol{\omega}\in\Delta_{20},t\ge 0}t$ over the probability simplex on 20 kernels $\Delta_{20}=\{\boldsymbol{\omega}\in\mathbb{R}_+^{20}:\sum_{b=1}^{20}\omega_b=1\}$ subject to $K_{\mathrm{Q}}\preceq t(\sum_{b=1}^{20} \omega_b K_b+\epsilon_{\mathrm{num}}I_N)$ to relative primal-dual optimality gap $(t_{\mathrm{UB}}-t_{\mathrm{LB}})/t_{\mathrm{UB}}\le 10^{-5}$ via a cutting-plane semidefinite programming solver using HiGHS linear programming and symmetric generalized eigensolves in SciPy (explicit dual PSD certificates and iteration statistics appear in Supplementary Note~6).
We also solve the training-error-constrained variant $g_{\epsilon,\mathrm{MKL}}^{\mathrm{tr}}$ imposing the convex KRR training-loss bound $J_\lambda(\boldsymbol{\omega})=(\lambda/(Nd_y))\operatorname{Tr}[Y^{\mathrm T}(K_{\mathrm{C}}(\boldsymbol{\omega})+\lambda I_N)^{-1}Y]\le 1.10\min_b J_\lambda(K_b)$ at $\lambda=10^{-2}$ (Supplementary Note~6).

For the controlled synthetic benchmarks on the exact PJM $w=24$ windows (303 training, 27 validation, and 77 test origins across all 458 distinct active kernels), all targets are generated inductively from training Gram matrices without access to validation or test windows.
The classical-subspace control $Y_{\mathrm{sig}}$ draws 24 smooth outputs from the 25 leading eigenfunctions of the uncompressed training RBF kernel plus Gaussian noise ($\sigma=0.25$).
The two quantum tail-subspace positive controls ($Y_{\mathrm{Q}}^{\mathrm{IQP}}$ from flat QK-RU6, $n=8$, $L=2$; and $Y_{\mathrm{Q}}^{\mathrm{PQK}}$ from flat PQK-RU11, $n=8$, $L=1$) follow the separation construction of Ref.~\cite{Huang2021} using the top six generalized eigenvectors of $(K_{\mathrm{Q}^\star,\mathrm{tr}},K_{\mathrm{C},\mathrm{tr}}+10^{-3}I)$ against matched flat-$n=8$ RBF, evaluated in noiseless, $\mathrm{SNR}=10$, and $\mathrm{SNR}=3$ regimes.

\subsection*{Hardware execution, finite-shot simulation, and Weyl perturbation bound}
Hardware experiments on the first 200 hourly PJM rows (January 1--9, 2013) used IBM Nighthawk R2 (\texttt{ibm\_chicago}, \texttt{ibm\_phoenix}; 3, 5, 4, and 3 Table~\ref{tab:hardware} runs for PQK-RU12, PQK-RU26, PQK-RU19, and QK-RU30, plus the unsubsampled QK-RU30 diagnostic on \texttt{ibm\_chicago}) and Heron R2 (\texttt{ibm\_fez}; single run per PQK) processors~\cite{ibm_hardware} via \texttt{qiskit-1.4.6} and \texttt{qiskit-ibm-runtime-0.43.1} (jobs submitted November 4--23, 2026 and executed November 5--23, 2026 UTC).
Circuits were compiled per input window and measurement basis with Qiskit's AI-assisted pass manager at optimization level 3 and AI optimization level 3~\cite{ibm_transpilation} (with Qiskit's preset pass manager tested on both \texttt{ibm\_chicago} QK-RU30 runs, i.e., the 30-window Table~\ref{tab:hardware} run and the 107-window unsubsampled diagnostic run, where overlap circuits compile to single-qubit gates only and therefore do not test two-qubit gate compilation) and executed via Qiskit Runtime \texttt{SamplerV2} at 1,024 unmitigated shots per Pauli basis or overlap circuit (Table~\ref{tab:hardware} QK-RU30 runs use 30 uniformly spaced training windows across the 107 training indices with symmetric $[0,1]$ overlap clipping; reported Nighthawk R2 standard deviations reflect complete-execution variation across compilation, backend/calibration conditions, and finite sampling; full run, calibration, and depth details appear in Supplementary Note~5).
The two-sided perturbation bound in Eq.~\eqref{eq:weyl_g_bound} follows because $K_{\mathrm{Q}}^{1/2}M^{-1}K_{\mathrm{Q}}^{1/2}$ shares its nonzero spectrum with $M^{-1/2}K_{\mathrm{Q}}M^{-1/2}$, so applying Weyl's inequality to the PSD-clipped estimate $\hat{K}_{\mathrm{Q},+}=K_{\mathrm{Q}}+\Delta$ bounds $|\hat{g}_\epsilon^2-g_\epsilon^2|$ by $\|M^{-1/2}\Delta M^{-1/2}\|_\infty$, and $\|M^{-1/2}\|_\infty^2=(\lambda_{\min}(K_{\mathrm{C}})+\epsilon_{\mathrm{num}})^{-1}$ yields the second inequality (proof in Supplementary Note~5).
Zero-noise finite-shot scaling uses 50 independent-marginal binomial draws per shot budget $N_{\mathrm{shots}}\in\{2^7,\ldots,2^{14},2^{16}\}$ from exact statevector values (re-estimating the PQK bandwidth $\eta$ per draw, cross-checked against 50 exact 16-qubit joint-basis draws at 1,024 shots on PQK-RU19).

\subsection*{AI use disclosure}
During the preparation of this work, the authors used AI-assisted coding, analysis, and writing tools, including OpenAI ChatGPT (GPT-5.6 Luna, GPT-6 Luna, GPT-6 Sol, and GPT-6.2 Sol), Grammarly, Google Gemini/Antigravity, Anthropic Claude, and OpenAI Codex.
These tools assisted with code debugging, SLURM cluster scripts, converting experimental reports into LaTeX tables, implementing the spectral, multi-kernel SDP, regularization-sensitivity, prospective, and synthetic-control analyses, generating programmatic vector figures (with no AI-generated images), checking mathematical derivations and numerical consistency, and editing, restructuring, and reviewing the manuscripts.
All scientific concepts, research questions, methodological choices, numerical verifications, and interpretations were developed and validated by the authors, who retain full responsibility for the accuracy and final content of the manuscript.

\section*{Data availability}
The electricity-price benchmarks follow the public \nolinkurl{epftoolbox} datasets~\cite{Lago2021EPF} and the out-of-domain benchmarks follow TimeXer and Informer~\cite{wangTimeXerEmpoweringTransformers2024,Zhou2021Informer}.
Archived simulation outputs, verified diagnostic summary tables, and data-provenance notes (excluding raw benchmark CSV files) are stored in the project repository~\cite{araujo2026prescreen}, which currently has restricted access and is available to editors and reviewers upon request from the corresponding authors.
Per-run IBM Quantum hardware Pauli features, Gram matrices, raw bitstring counts, transpilation diagnostics, and calibration records for all 19 hardware runs (the 18 Table~\ref{tab:hardware} runs plus the unsubsampled QK-RU30 diagnostic) have been verified directly from the internal hardware output archives, and their public archival disposition will be finalized in the Zenodo release upon publication.

\section*{Code availability}
All simulation, spectral-analysis, multi-kernel SDP, synthetic-control, plotting, and reproduction code is maintained in the project repository~\cite{araujo2026prescreen}, which is currently restricted and available to editors and reviewers upon request from the corresponding authors.
Public repository access and a history-free Zenodo software archive (reserved DOI \nolinkurl{10.5281/zenodo.24754661}) will be made publicly available upon publication. 

\section*{Acknowledgements}
This research was supported by funding from Allstate. Computational resources at Purdue University were provided by Anvil through ACCESS allocation CIS260975. The Advanced Cyberinfrastructure Coordination Ecosystem: Services \& Support (ACCESS) program is supported by U.S.\ National Science Foundation grants 2138259, 2138286, 2138307, 2137603, and 2138296, and Anvil is supported by NSF award 2005632~\cite{Song2022Anvil, Boerner2023ACCESS}.

\section*{Author contributions}

\noindent\textbf{Conceptualization:} B.G.M.A., D.E.B.N.\\
\textbf{Data curation:} B.G.M.A., J.H., D.E.B.N.\\
\textbf{Formal analysis:} B.G.M.A.\\
\textbf{Funding acquisition:} J.U., D.E.B.N.\\
\textbf{Investigation:} B.G.M.A.\ (statevector simulations and stress tests), J.H.\ (IBM Quantum hardware execution and transpilation).\\
\textbf{Methodology:} B.G.M.A., M.B., D.E.B.N.\\
\textbf{Project administration:} J.U., D.E.B.N.\\
\textbf{Resources:} J.U., D.E.B.N.\\
\textbf{Software:} B.G.M.A., J.H., D.E.B.N.\\
\textbf{Supervision:} J.U., D.E.B.N.\\
\textbf{Validation:} M.B., D.E.B.N.\\
\textbf{Visualization:} B.G.M.A., D.E.B.N.\\
\textbf{Writing -- original draft:} B.G.M.A., J.H.\ (hardware section).\\
\textbf{Writing -- review \& editing:} B.G.M.A., J.H., M.B., J.U., D.E.B.N.

\section*{Competing interests}
J.H., M.B., and J.U.\ are employees of Allstate Insurance Company, which provided project funding.
B.G.M.A.\ and D.E.B.N.\ declare no competing financial or non-financial interests beyond the acknowledged project funding.

\clearpage


\newgeometry{margin=1in}
\setstretch{1.15}
\setcounter{section}{0}
\setcounter{subsection}{0}
\setcounter{figure}{0}
\setcounter{table}{0}
\setcounter{equation}{0}
\setcounter{proposition}{0}

\renewcommand{\figurename}{Supplementary Fig.}
\renewcommand{\tablename}{Supplementary Table}

\renewcommand{\thesection}{\arabic{section}}
\renewcommand{\thesubsection}
{\arabic{section}.\arabic{subsection}}

\renewcommand{\theequation}{S\arabic{equation}}

\renewcommand{\theHsection}{supp.\arabic{section}}
\renewcommand{\theHsubsection}
{supp.\arabic{section}.\arabic{subsection}}
\renewcommand{\theHfigure}{supp.\arabic{figure}}
\renewcommand{\theHtable}{supp.\arabic{table}}
\renewcommand{\theHequation}{supp.\arabic{equation}}

\begin{center}

{\LARGE\bfseries Supplementary Information for:\par}

\vspace{0.6em}

{\LARGE\bfseries Quantum-kernel diagnostics for
multivariate time-series forecasting\par}

\vspace{1em}

{\large
Bruna G.\ M.\ Ara\'ujo\affil{1,*},
Jenny Holzbauer\affil{2},
Mitchell Bordelon\affil{2},
Jean Utke\affil{2},
and David E.\ Bernal Neira\affil{1,*}\par
}

\vspace{0.6em}

{\small
\affil{1}Davidson School of Chemical Engineering,
Purdue University, West Lafayette, Indiana 47907, USA\\

\affil{2}Allstate Insurance Company, USA\\

\affil{*}Correspondence:
\href{mailto:bruna.gabriellyma@gmail.com}
{bruna.gabriellyma@gmail.com};
\href{mailto:dbernaln@purdue.edu}
{dbernaln@purdue.edu}\\

ORCID:
B.G.M.A.~\href{https://orcid.org/0000-0001-9729-6001}
{0000-0001-9729-6001};
J.H.~\href{https://orcid.org/0009-0004-4445-0377}
{0009-0004-4445-0377};
M.B.~\href{https://orcid.org/0000-0001-5611-5315}
{0000-0001-5611-5315};\\

J.U.~\href{https://orcid.org/0000-0002-3377-1990}
{0000-0002-3377-1990};
D.E.B.N.~\href{https://orcid.org/0000-0002-8308-5016}
{0000-0002-8308-5016}
}

\end{center}

\vspace{0.8em}

\tableofcontents

\clearpage
\section*{\raggedright Supplementary Note 1: Notation, classical bandwidth protocols, quantum feature-map library, and structural analysis}
\addcontentsline{toc}{section}{Supplementary Note 1: Notation, classical bandwidth protocols, quantum feature-map library, and structural analysis}
\refstepcounter{section}
\label{sn:notation_library}

\subsection{Principal notation, dimension matching, and classical RBF bandwidth protocols}
\label{app:dimension_matching}

This note collects the complete mathematical notation, dimension-matching definitions, classical RBF bandwidth protocols, quantum feature-map specifications, and structural analysis details supporting the Main Text.
All supervised forecasting datasets follow the strict chronological target-partitioning protocol described in the Methods section of the Main Text (each window is assigned to the partition containing its complete $h$-step target interval with no target overlap across boundaries, while historical look-back inputs may draw from earlier partitions available at the forecast origin), with two-stage train-only standardization (per-series scaling fit on training hours, followed by coordinate-wise input-window scaling fit strictly on training windows).
For flat encoding, a flattened historical window $\mathbf{z}\in\mathbb{R}^{d_{\mathrm{raw}}}$ with $d_{\mathrm{raw}}=w(m+p)$ is partitioned into $n$ contiguous blocks $B_0,\ldots,B_{n-1}$ of equal or near-equal length, and each qubit receives the block average $x_q = |B_q|^{-1}\sum_{k\in B_q} z_k$ ($q=0,\ldots,n-1$).
For time-aware encoding, each historical slice $\tau\in\{0,\ldots,w-1\}$ uses boundaries $b_q=\lfloor q(m+p)/n\rfloor$ ($q=0,\ldots,n$), taking the mean of coordinates $b_q,\ldots,b_{q+1}-1$ when the block is nonempty and repeating coordinate $b_q$ in contiguous blocks when $m+p<n$, to form the sequence matrix $X=(\mathbf{x}_0,\ldots,\mathbf{x}_{w-1})\in\mathbb{R}^{w\times n}$.
In the three-channel EPF markets ($m+p=3$), this rule produces contiguous replication counts $(3,3,2)$ at $n=8$ and $(4,4,4)$ at $n=12$; at $n=12$, equal fourfold replication scales squared Euclidean distances by four, so the fixed 12-qubit time-aware RBF with $\gamma=1/(12w)$ produces the exact same Gram matrix as the uncompressed standardized-window RBF with $\gamma=1/(3w)$.
Supplementary Table~\ref{tab:main_notation} summarizes the principal notation used across the Main Text and Supplementary Information, and Supplementary Table~\ref{tab:rbf_bandwidth_protocols} compares the fixed matched-representation RBF bandwidth convention against alternative literature prescriptions~\cite{SI-Huang2021,SI-pennylane_demo}.

\begin{table}[htbp]
\caption{Principal notation used throughout the manuscript.}
\label{tab:main_notation}

\begin{adjustbox}{max width=\linewidth}
\begin{tabular}{ll}
\toprule

\textbf{Symbol} & \textbf{Definition} \\
\midrule

$T$ & Number of time-series observations \\
$t$ & Time index \\
$w$ & Historical window length (look-back) \\
$h$ & Forecast horizon \\
$a$ & Forecast gap \\
$m$ & Number of endogenous target variables \\
$p$ & Number of exogenous covariates \\
$d_s=m+p$ & Total number of input channels \\
$d_{\mathrm{raw}}=d=wd_s$ & Raw flattened window dimension \\
$d_{\mathrm C}$ & Dimension of the classical kernel input \\
$d_{\mathrm P}=3n$ & Dimension of the one-local projected quantum features \\
$d_y$ & Forecast output dimension ($h$ or $mh$) \\
$n$ & Number of qubits \\
$L$ & Total number of data-reuploading layers \\
$\ell$ & Layer index or temporal lag, depending on context \\
$\nu$ & Quantum feature-map index \\
$\tau$ & Relative temporal position within a window \\
$N$ & Number of training samples \\
$\mathbf{X}_t$ & Historical multivariate input window \\
$\mathbf{Y}_t$ & Future target trajectory \\
$U_\nu$ & Flat quantum feature map \\
$U_\nu^{\mathrm{TA}}$ & Time-aware quantum feature map \\
$K_{\mathrm C}$ & Classical reference Gram matrix \\
$K_{\mathrm Q}$ & Quantum Gram matrix \\
$K_Y$ & Target Gram matrix \\
$g_{\mathrm{CQ}}$ & Unregularized geometric difference \\
$g_\epsilon$ & Numerical geometric difference with shift $\epsilon_{\mathrm{num}}$ \\
$g_{\epsilon,\mathrm{MKL}}$, $g_{\epsilon,\mathrm{MKL}}^{\mathrm{tr}}$ & Unconstrained and loss-constrained multi-kernel reference $g_\epsilon$ \\
$s_{K,\epsilon}(Y)$, $s_{K,\lambda}(Y)$ & Regularized training model complexity $\operatorname{Tr}[Y^{\mathrm T}(K+\epsilon_{\mathrm{num}}I_N)^{-1}Y]$ and KRR-scale complexity at shift $\lambda$ \\
$A_{\mathrm{reg}}$ & Centered regression kernel--target alignment \\
$m_\perp$, $\lambda_\perp$, $r_{\mathrm{eff}}$ & Off-signal mass, tail spectral norm, and effective rank of $K_{\mathrm Q}$ \\
$r_{\mathrm{sig}}$ & Classical leading signal-subspace dimension \\
$\tau_{\mathrm{spec}}$ & Spectral eigenvalue cutoff defining $r_{\mathrm{sig}}=\#\{j:\mu_j\ge\tau_{\mathrm{spec}}\}$ \\
$\tilde{\eta}_Y$, $r_Y$ & Centered target subspace energy and target effective rank \\
$\gamma$ & Classical RBF bandwidth parameter \\
$\eta$ & Projected quantum-kernel bandwidth parameter \\
$C$ & SVR regularization parameter \\
$\epsilon_{\mathrm{SVR}}$ & SVR insensitive-loss parameter \\
$\epsilon_{\mathrm{num}}$ & Numerical shift used in geometric difference \\
$\lambda$ & KRR regularization parameter (\texttt{alpha} in code) \\
$\lambda_{\mathrm{ridge}}$ & Uncompressed linear-ridge regularization parameter \\
$N_{\mathrm{shots}}$ & Shot budget per Pauli basis or overlap circuit \\
$\rho$, $r$ & Spearman rank correlation and Pearson linear correlation \\
$R^2$ & Coefficient of determination \\

\bottomrule
\end{tabular}
\end{adjustbox}
\end{table}

\begin{table}[htbp]
\caption{Comparison of classical RBF bandwidth prescriptions in the reference literature and in the present study.
Here, $d_{\mathrm C}$ denotes the classical input dimension, $\sigma_{\mathrm C}^{2}$ is the population variance of the classical features, and $\kappa$ is a bandwidth multiplier.
The sensitivity analysis in Supplementary Note~3 sweeps $\Gamma_D=\{\kappa/d_{\mathrm C}\}$, whereas the extended classical controls also evaluate the variance-normalized grid $\Gamma_H$ from Ref.~\cite{SI-Huang2021}, $\gamma=1$, and their union $\Gamma_{\mathrm{ext}}=\Gamma_D\cup\Gamma_H\cup\{1\}$.}
\label{tab:rbf_bandwidth_protocols}

\begin{adjustbox}{max width=\linewidth}
\begin{tabular}{lcc}
\toprule

\textbf{Protocol} &
\textbf{Bandwidth $\gamma$} &
\textbf{Status} \\
\midrule

\rule{0pt}{3.2ex}Variance-normalized~\cite{SI-Huang2021}
& $\dfrac{\kappa}{d_{\mathrm C}\sigma_{\mathrm C}^{2}}$
& Literature \\[6pt]

PennyLane~\cite{SI-pennylane_demo}
& $1$ (training)
& Literature \\[6pt]

Original implementation
& $\dfrac{1}{d_{\mathrm C}}$
& Evaluated \\[6pt]

RBF sensitivity analysis
& $\dfrac{\kappa}{d_{\mathrm C}}$
& Supplementary Note~3 \\[6pt]

Extended classical controls
& $\Gamma_D \cup \Gamma_H \cup \{1\}$
& Supplementary Note~3 \\[6pt]

\bottomrule
\end{tabular}
\end{adjustbox}
\end{table}

\clearpage
\subsection{Quantum feature-map library (RU1--RU34) and exact structural analysis}
\label{app:ru_definitions}

\begin{figure}[htbp]
\centering
\begin{subfigure}[b]{0.320\textwidth}\centering\includegraphics[width=\linewidth]{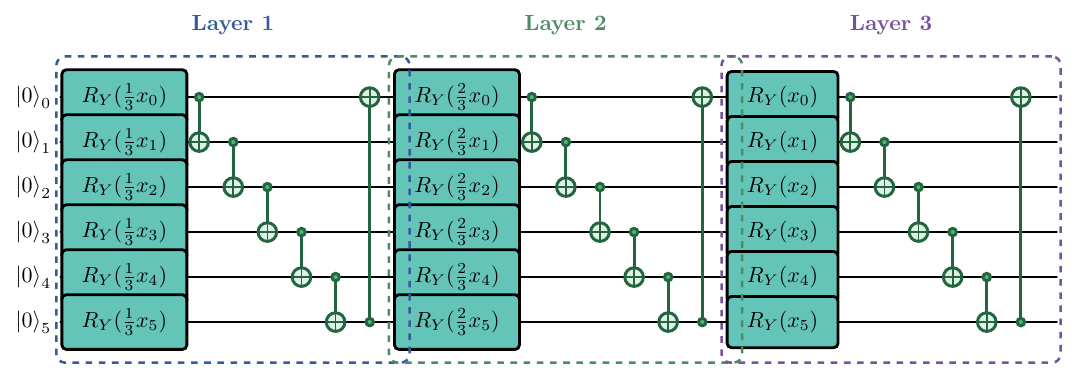}\caption*{RU1}\end{subfigure}
\hfill
\begin{subfigure}[b]{0.320\textwidth}\centering\includegraphics[width=\linewidth]{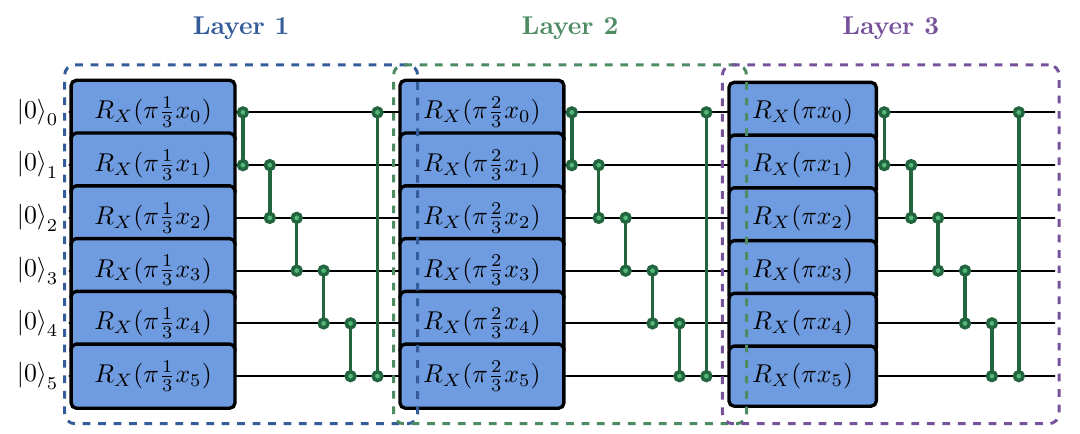}\caption*{RU2}\end{subfigure}
\hfill
\begin{subfigure}[b]{0.320\textwidth}\centering\includegraphics[width=\linewidth]{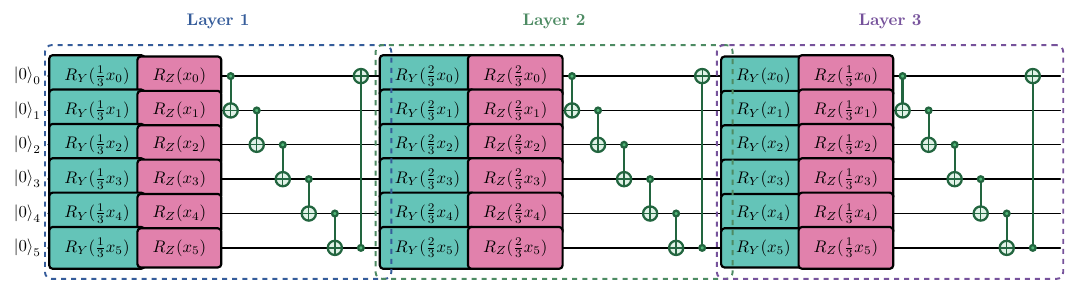}\caption*{RU3}\end{subfigure}
\par\medskip
\begin{subfigure}[b]{0.320\textwidth}\centering\includegraphics[width=\linewidth]{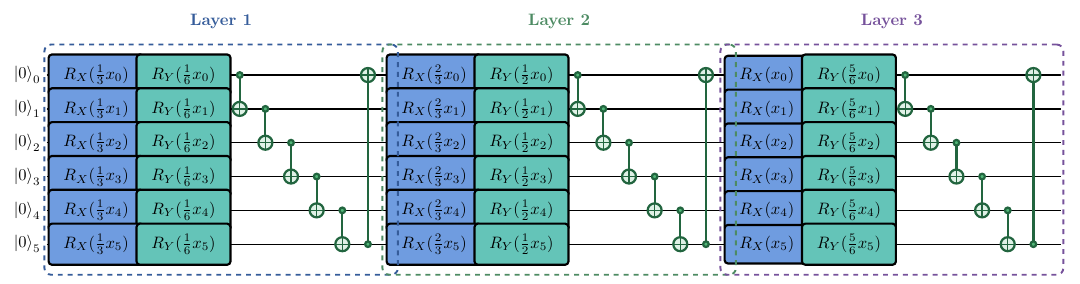}\caption*{RU4}\end{subfigure}
\hfill
\begin{subfigure}[b]{0.320\textwidth}\centering\includegraphics[width=\linewidth]{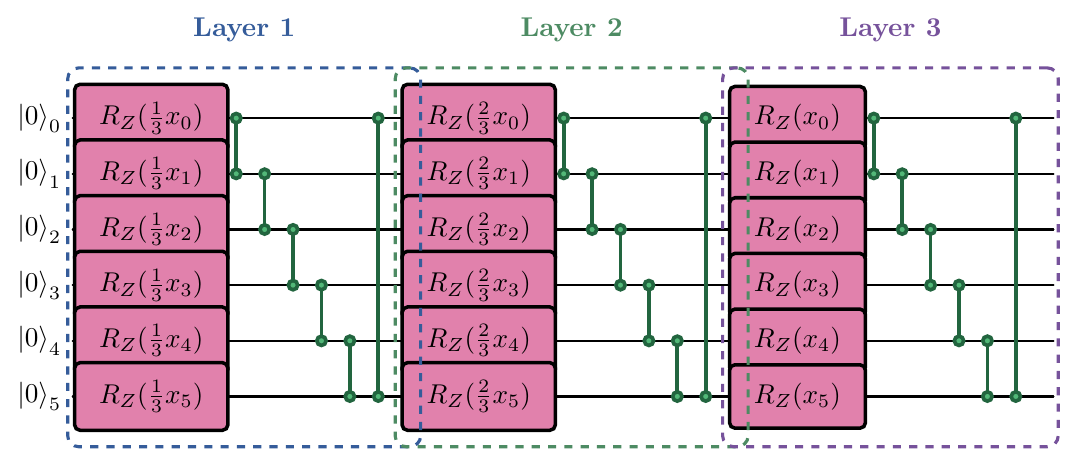}\caption*{RU5}\end{subfigure}
\hfill
\begin{subfigure}[b]{0.320\textwidth}\centering\includegraphics[width=\linewidth]{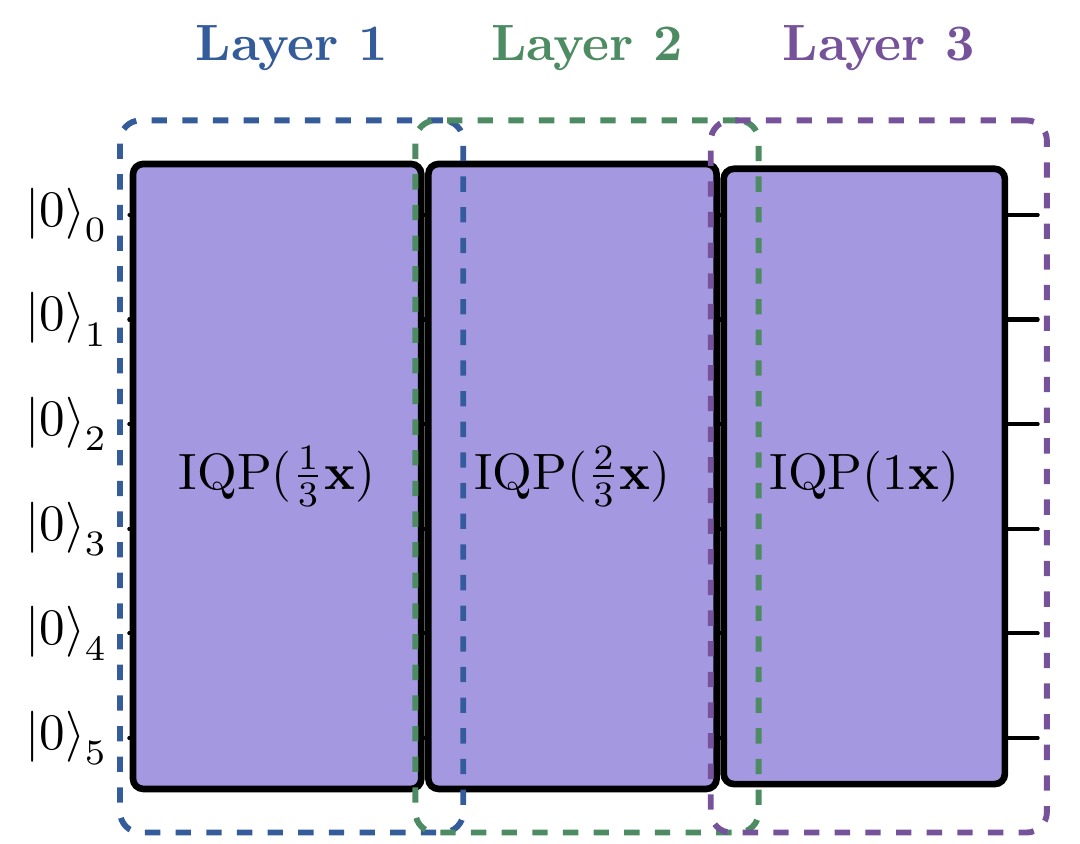}\caption*{RU6}\end{subfigure}
\par\medskip
\begin{subfigure}[b]{0.320\textwidth}\centering\includegraphics[width=\linewidth]{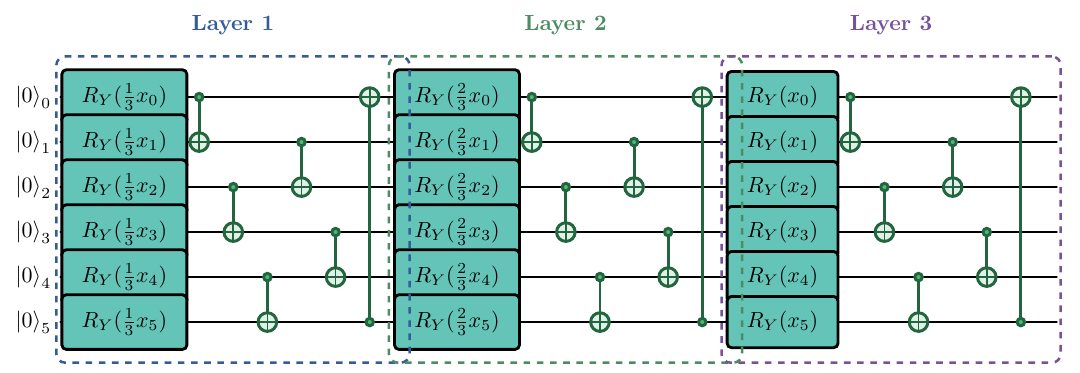}\caption*{RU7}\end{subfigure}
\hfill
\begin{subfigure}[b]{0.320\textwidth}\centering\includegraphics[width=\linewidth]{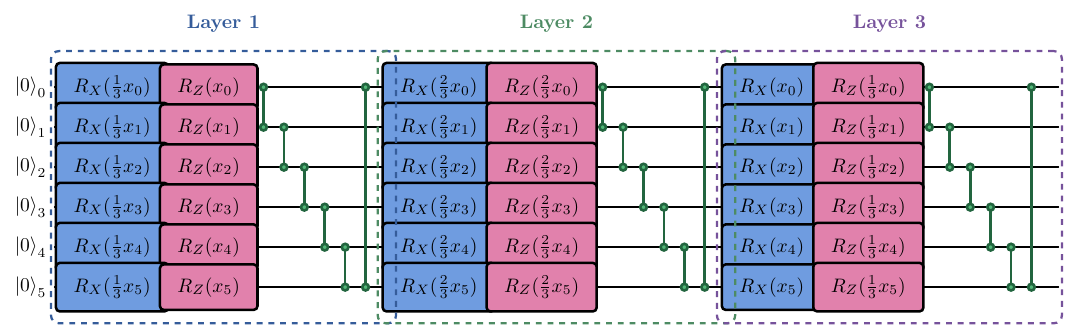}\caption*{RU8}\end{subfigure}
\hfill
\begin{subfigure}[b]{0.320\textwidth}\centering\includegraphics[width=\linewidth]{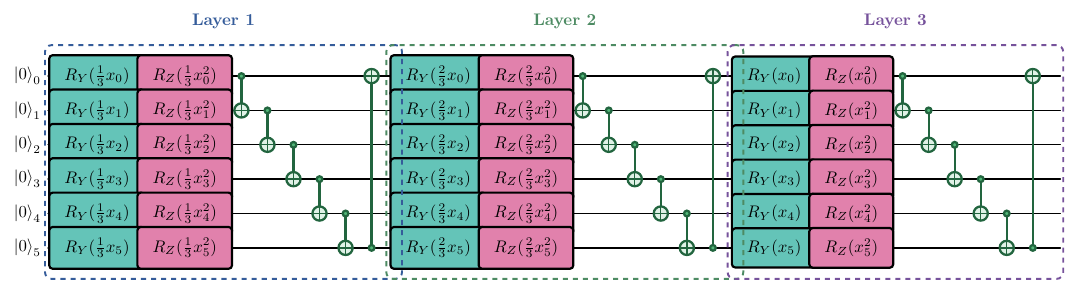}\caption*{RU9}\end{subfigure}
\par\medskip
\begin{subfigure}[b]{0.320\textwidth}\centering\includegraphics[width=\linewidth]{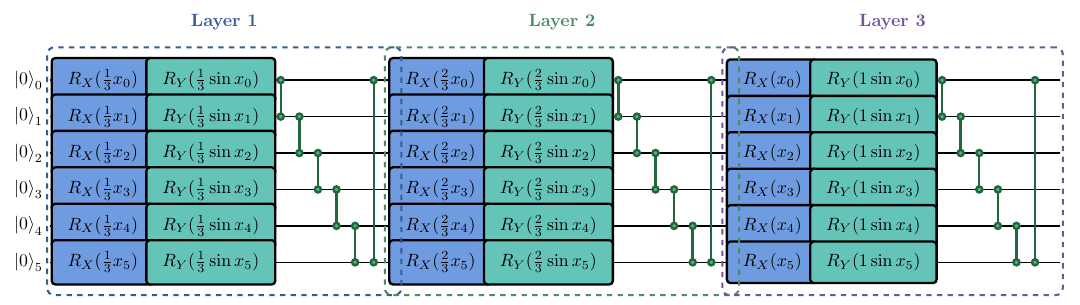}\caption*{RU10}\end{subfigure}
\hfill
\begin{subfigure}[b]{0.320\textwidth}\centering\includegraphics[width=\linewidth]{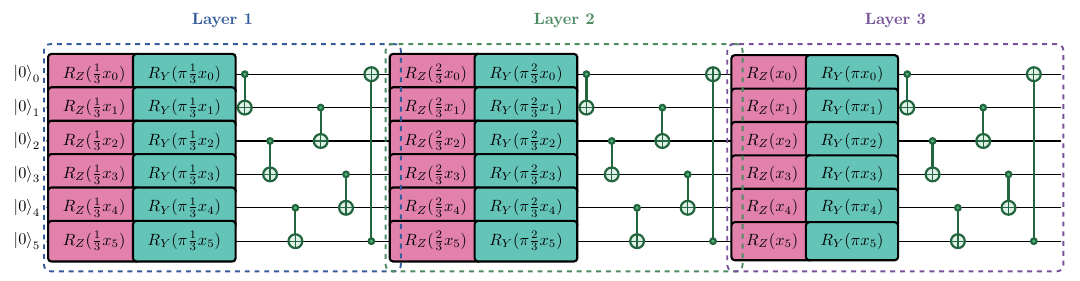}\caption*{RU11}\end{subfigure}
\hfill
\begin{subfigure}[b]{0.320\textwidth}\centering\includegraphics[width=\linewidth]{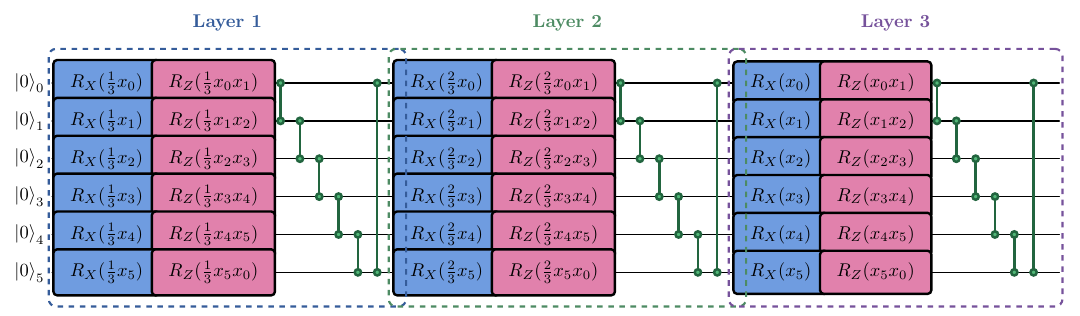}\caption*{RU12}\end{subfigure}
\caption{\textbf{Quantum feature-map circuit templates RU1--RU12.}
Representative six-qubit, three-layer ($n=6$, $L=3$) flat-encoding gate layouts corresponding to Supplementary Table~4.
Time-aware counterparts RU1-T--RU12-T apply the same per-step gate structure sequentially across look-back steps $\tau\in\{0,\ldots,w-1\}$.}
\label{sfig:circuits_1_12}
\end{figure}

\begin{figure}[htbp]
\centering
\begin{subfigure}[b]{0.320\textwidth}\centering\includegraphics[width=\linewidth]{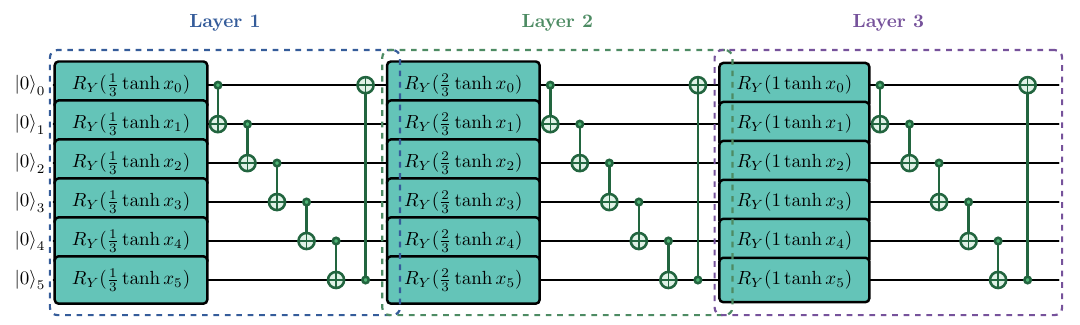}\caption*{RU13}\end{subfigure}
\hfill
\begin{subfigure}[b]{0.320\textwidth}\centering\includegraphics[width=\linewidth]{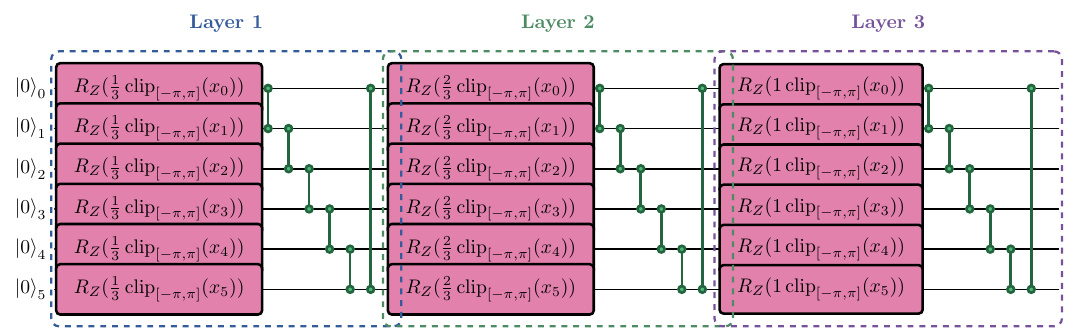}\caption*{RU14}\end{subfigure}
\hfill
\begin{subfigure}[b]{0.320\textwidth}\centering\includegraphics[width=\linewidth]{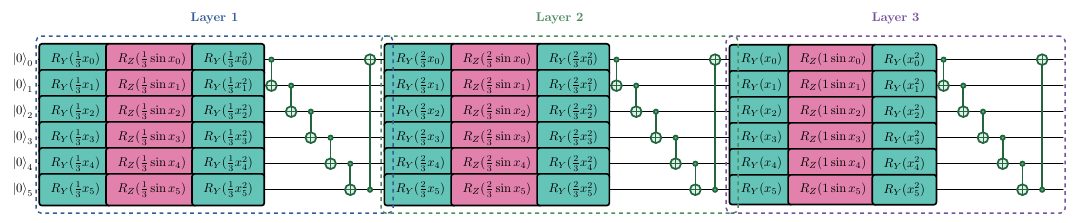}\caption*{RU15}\end{subfigure}
\par\medskip
\begin{subfigure}[b]{0.320\textwidth}\centering\includegraphics[width=\linewidth]{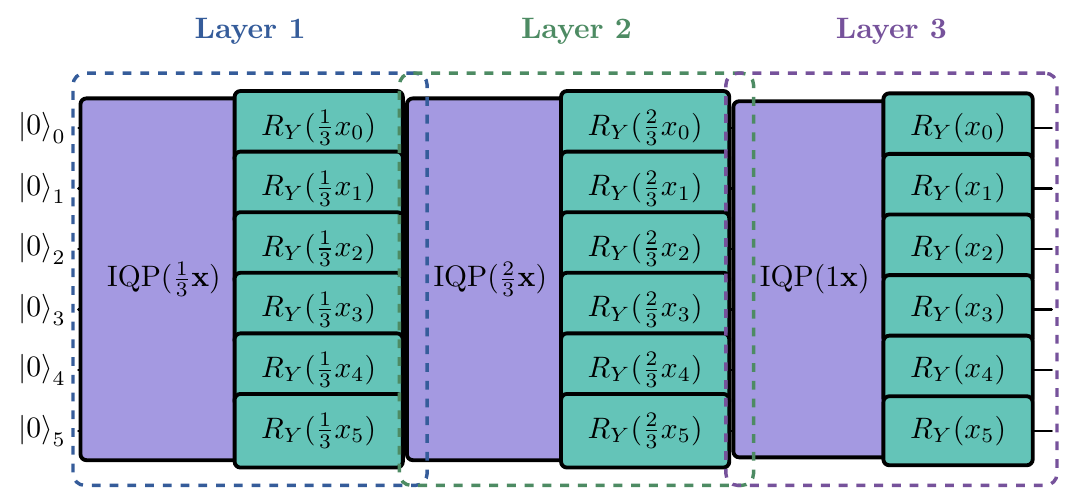}\caption*{RU16}\end{subfigure}
\hfill
\begin{subfigure}[b]{0.320\textwidth}\centering\includegraphics[width=\linewidth]{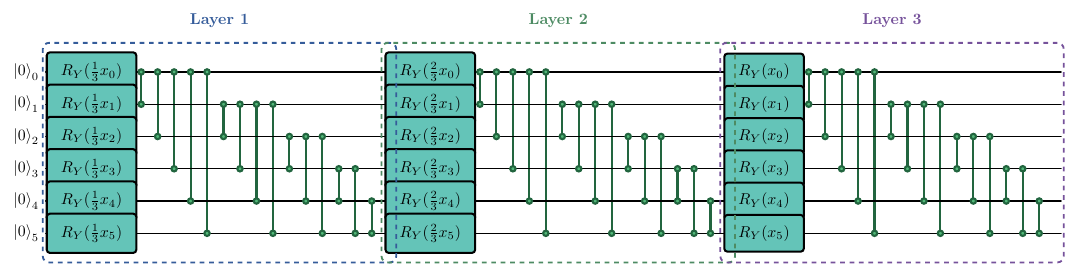}\caption*{RU17}\end{subfigure}
\hfill
\begin{subfigure}[b]{0.320\textwidth}\centering\includegraphics[width=\linewidth]{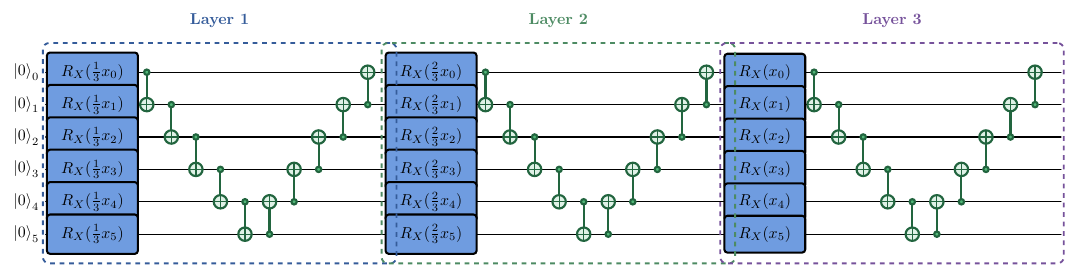}\caption*{RU18}\end{subfigure}
\par\medskip
\begin{subfigure}[b]{0.320\textwidth}\centering\includegraphics[width=\linewidth]{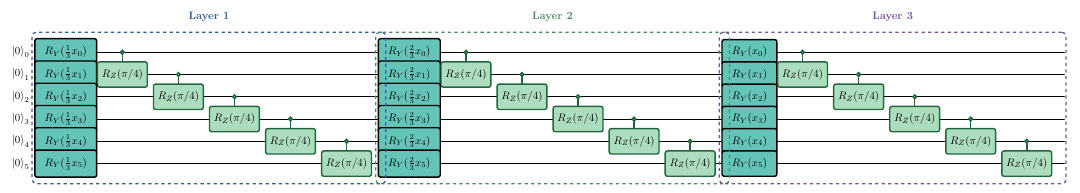}\caption*{RU19}\end{subfigure}
\hfill
\begin{subfigure}[b]{0.320\textwidth}\centering\includegraphics[width=\linewidth]{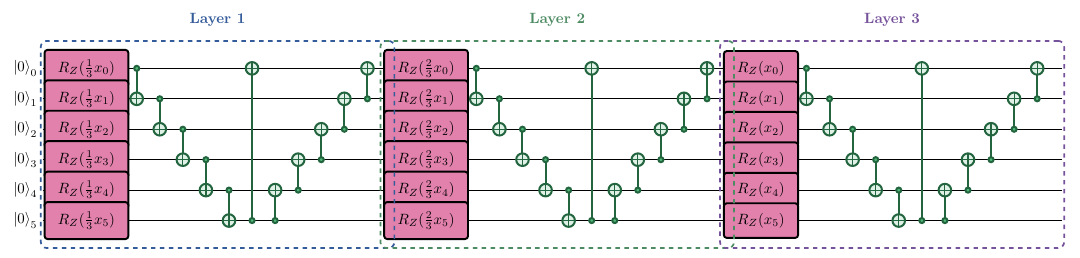}\caption*{RU20}\end{subfigure}
\hfill
\begin{subfigure}[b]{0.320\textwidth}\centering\includegraphics[width=\linewidth]{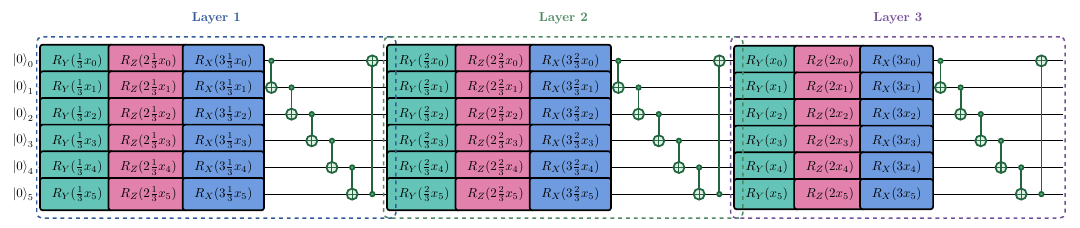}\caption*{RU21}\end{subfigure}
\par\medskip
\begin{subfigure}[b]{0.320\textwidth}\centering\includegraphics[width=\linewidth]{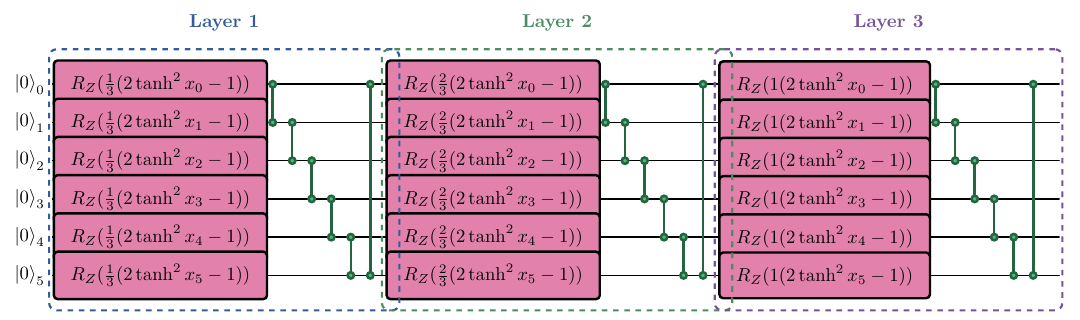}\caption*{RU22}\end{subfigure}
\hfill
\begin{subfigure}[b]{0.320\textwidth}\centering\includegraphics[width=\linewidth]{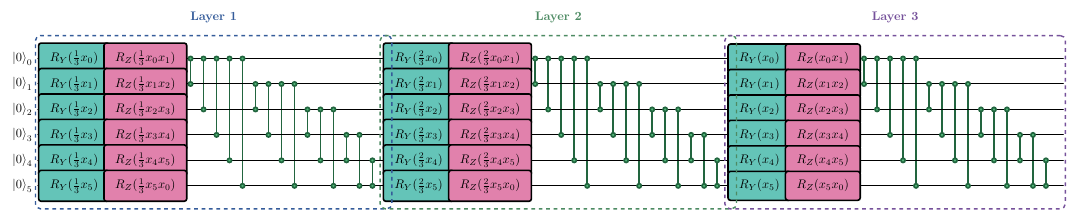}\caption*{RU23}\end{subfigure}
\hfill
\begin{subfigure}[b]{0.320\textwidth}\centering\includegraphics[width=\linewidth]{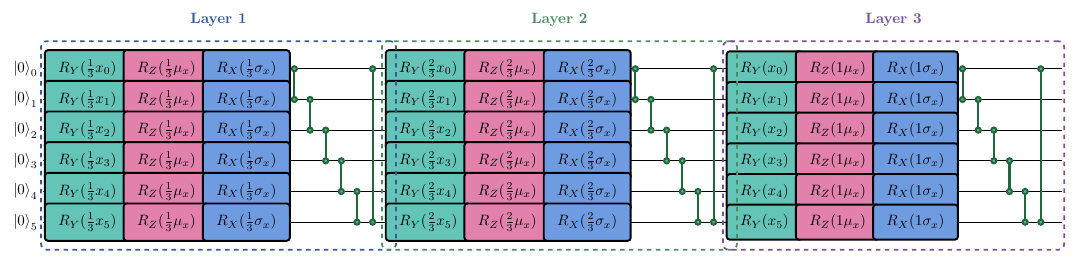}\caption*{RU24}\end{subfigure}
\caption{\textbf{Quantum feature-map circuit templates RU13--RU24.}
Representative six-qubit, three-layer ($n=6$, $L=3$) flat-encoding gate layouts corresponding to Supplementary Table~4.
Time-aware counterparts RU13-T--RU24-T apply the same per-step gate structure sequentially across look-back steps $\tau\in\{0,\ldots,w-1\}$.}
\label{sfig:circuits_13_24}
\end{figure}

\begin{figure}[htbp]
\centering
\begin{subfigure}[b]{0.480\textwidth}\centering\includegraphics[width=\linewidth]{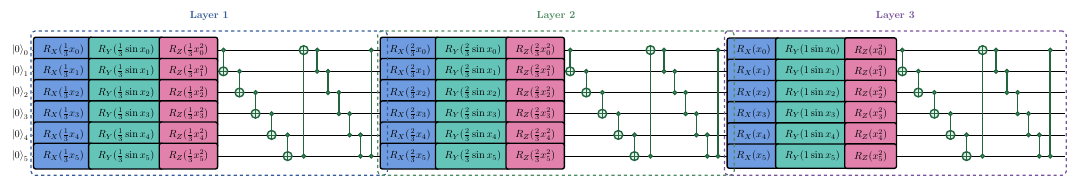}\caption*{RU25}\end{subfigure}
\hfill
\begin{subfigure}[b]{0.480\textwidth}\centering\includegraphics[width=\linewidth]{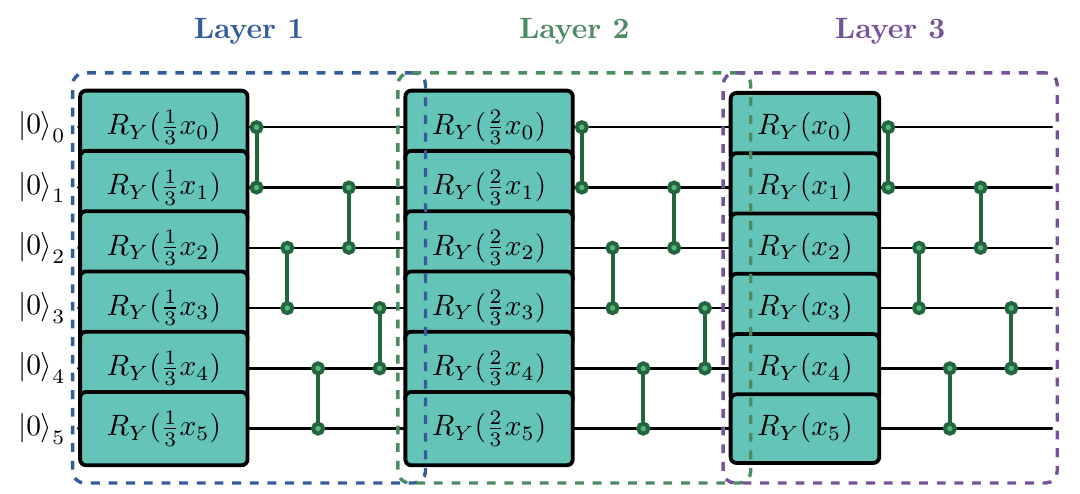}\caption*{RU26}\end{subfigure}
\par\medskip
\begin{subfigure}[b]{0.480\textwidth}\centering\includegraphics[width=\linewidth]{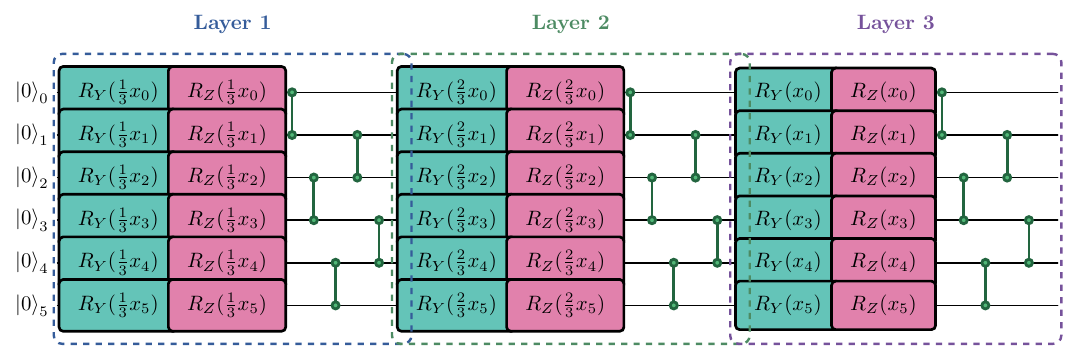}\caption*{RU27}\end{subfigure}
\hfill
\begin{subfigure}[b]{0.480\textwidth}\centering\includegraphics[width=\linewidth]{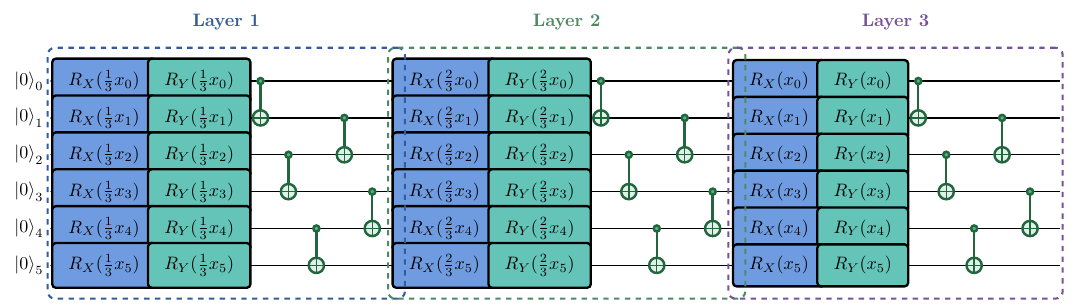}\caption*{RU28}\end{subfigure}
\par\medskip
\begin{subfigure}[b]{0.480\textwidth}\centering\includegraphics[width=\linewidth]{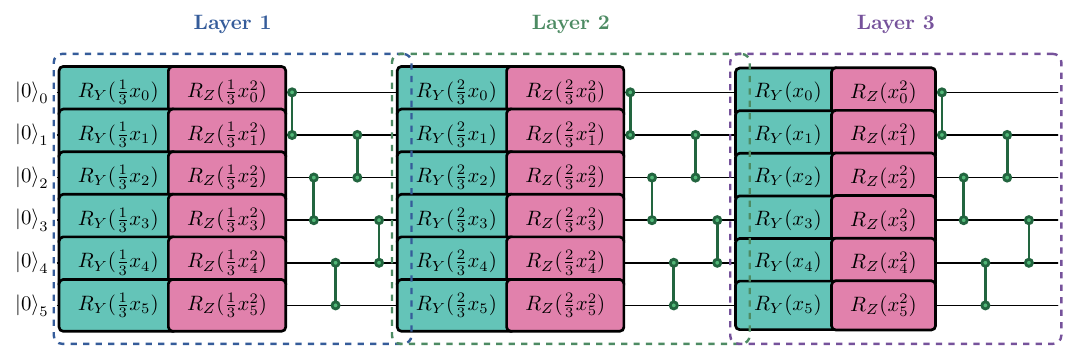}\caption*{RU29}\end{subfigure}
\hfill
\begin{subfigure}[b]{0.480\textwidth}\centering\includegraphics[width=\linewidth]{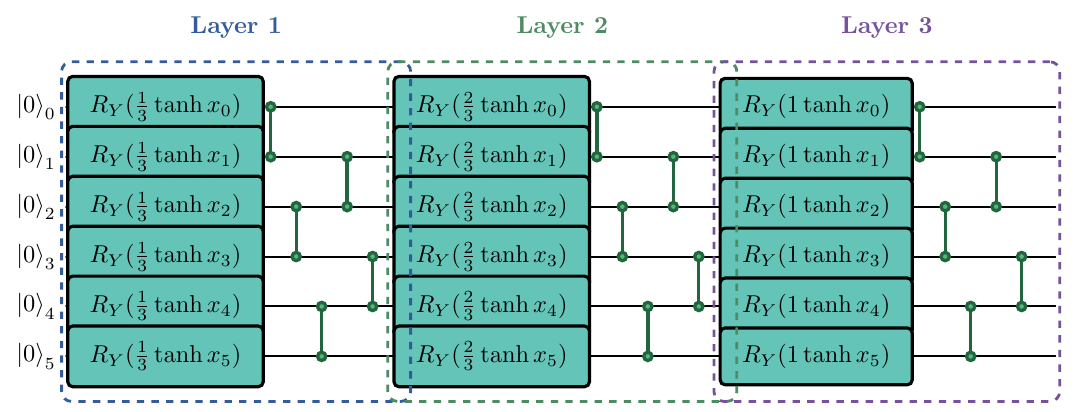}\caption*{RU30}\end{subfigure}
\par\medskip
\begin{subfigure}[b]{0.480\textwidth}\centering\includegraphics[width=\linewidth]{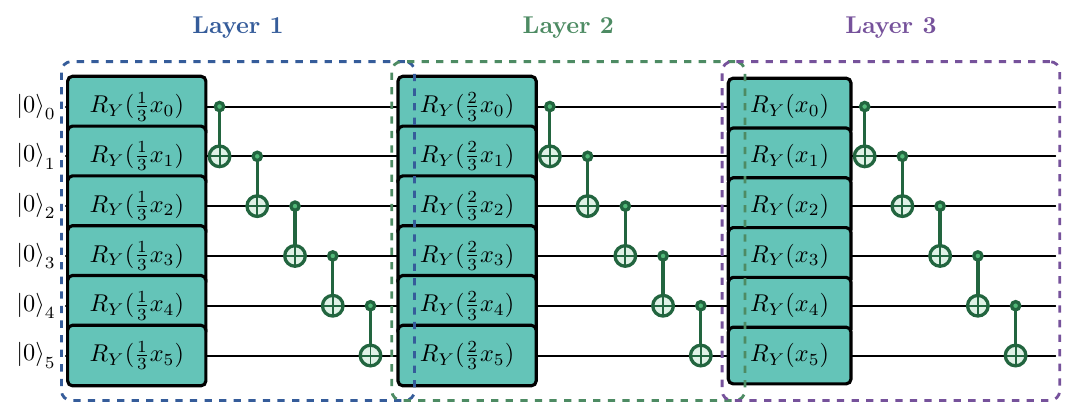}\caption*{RU31}\end{subfigure}
\hfill
\begin{subfigure}[b]{0.480\textwidth}\centering\includegraphics[width=\linewidth]{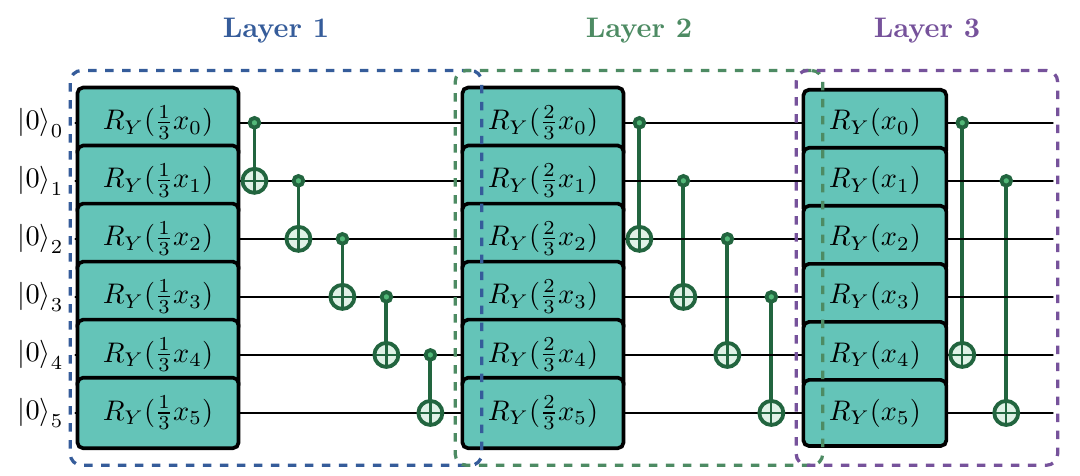}\caption*{RU32}\end{subfigure}
\par\medskip
\begin{subfigure}[b]{0.480\textwidth}\centering\includegraphics[width=\linewidth]{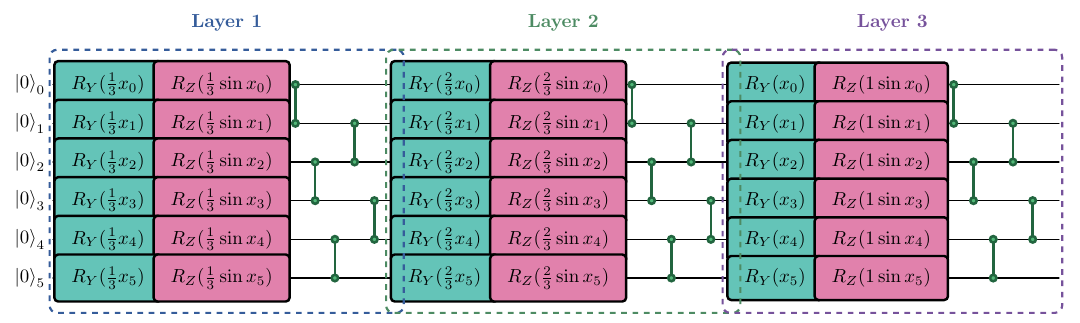}\caption*{RU33}\end{subfigure}
\hfill
\begin{subfigure}[b]{0.480\textwidth}\centering\includegraphics[width=\linewidth]{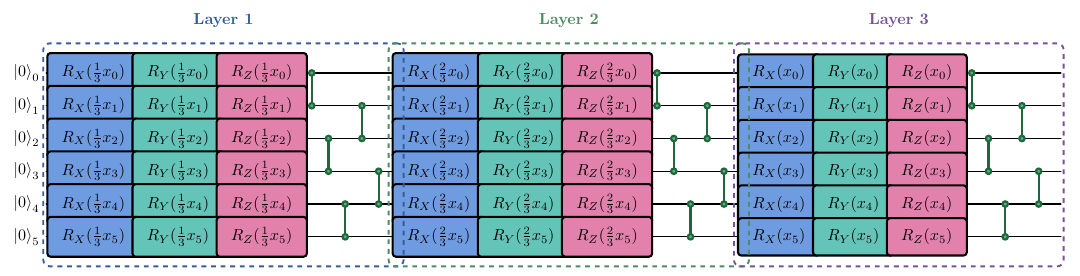}\caption*{RU34}\end{subfigure}
\caption{\textbf{Quantum feature-map circuit templates RU25--RU34.}
Representative six-qubit, three-layer ($n=6$, $L=3$) flat-encoding gate layouts corresponding to Supplementary Table~4.
Time-aware counterparts RU25-T--RU34-T apply the same per-step gate structure sequentially across look-back steps $\tau\in\{0,\ldots,w-1\}$.}
\label{sfig:circuits_25_34}
\end{figure}

The screened circuit library comprises 34 base data re-uploading templates (RU1--RU34) grouped by encoding structure and entangling topology (Supplementary Table~\ref{tab:ru_groups}) together with their time-aware counterparts (RU1-T--RU34-T), where most time-aware maps apply the diagonal temporal marker $T_Z(\tau)=\bigotimes_{q=0}^{n-1} R_Z^{(q)}(\varphi_\tau)$ whereas RU3-T and RU5-T apply $T_X(\tau)=\bigotimes_{q=0}^{n-1} R_X^{(q)}(\varphi_\tau)$ (consequently, the $R_X$ markers in RU5-T rotate out of $\ket{0}^{\otimes n}$ so RU5-T is nonconstant, whereas flat RU5 and $T_Z$-marked RU14-T, RU20-T, and RU22-T remain constant).
Supplementary Table~\ref{tab:flat_ru_full} lists the exact single-qubit uploads, nonlinear feature transforms, layer scalings, and two-qubit entangling patterns for all 34 base circuits, and Supplementary Figs.~\ref{sfig:circuits_1_12}--\ref{sfig:circuits_25_34} display all 34 circuit templates.

Two exact structural redundancies govern the 544-configuration grid evaluated per electricity market and look-back horizon.
First, 56 configurations per grid yield identically constant training Gram matrices ($K_{\mathrm{Q}}=\mathbf{1}\mathbf{1}^{\mathrm T}$ for both fidelity and projected kernels because these circuits preserve $\ket{0}^{\otimes n}$ up to a global phase, rendering both state overlaps and single-qubit reduced density matrices input-independent): flat RU5, RU14, RU20, and RU22 across all 8 $(n,L,\text{kernel})$ combinations ($4\times 8=32$), plus time-aware RU14-T, RU20-T, and RU22-T across all 8 combinations ($3\times 8=24$).
Second, 30 additional nonconstant fidelity QK configurations duplicate another circuit's Gram matrix entrywise within $10^{-11}$ because fixed terminal entangling unitaries $W$ cancel inside state overlaps, $|\langle\psi(x)|W^\dagger W|\psi(x')\rangle|^2=|\langle\psi(x)|\psi(x')\rangle|^2$.
Within the 272 flat configurations per market at $w=24$, removing the 32 constant entries and 28 fidelity duplicates leaves 212 distinct active flat kernels used in the prospective multi-season PJM study of the Main Text.
Across the full 544-configuration EPF grid, removing all 56 constant entries and 30 fidelity duplicates leaves 458 distinct active kernels per market and look-back used in the regularization and alignment evaluations of the Main Text.

\begin{table}[htbp]
\centering
\caption{Structural groups of quantum feature maps used in the screening.
The complete RU1--RU34 definitions are given in Supplementary Table~4 (Supplementary Note~1).}
\label{tab:ru_groups}
\begin{adjustbox}{max width=\linewidth}
\begin{tabular}{lll}
\toprule
Group & Data encoding & Connectivity \\
\midrule
RU1--RU8
& linear/IQP rotations
& ring, alternating
\\
RU9--RU16
& nonlinear local maps
& ring/IQP
\\
RU17--RU25
& global/pairwise maps
& dense, chain, ring
\\
RU26--RU34
& local/dilated maps
& brick-wall, open, dilated \\
\bottomrule
\end{tabular}
\end{adjustbox}
\end{table}

\begin{table}[htbp]
\centering
\caption{Flat RU1--RU34 quantum feature maps.
Here $\ell\in\{0,\ldots,L-1\}$ indexes the re-uploading layer, $s_\ell=(\ell+1)/L$, $\bar{s}_\ell=(L-\ell)/L$, and $h_\ell=(2\ell+1)/(2L)$.
Multiple operations in the data-uploading column are applied from left to right in the order shown.}
\label{tab:flat_ru_full}

\begin{adjustbox}{max width=\linewidth}
\begin{tabular}{lll}
\toprule

Embedding
&
Data-uploading block
&
Entangling block
\\

\midrule

RU1
&
$R_Y(s_\ell x_q)$
&
CNOT ring
\\

RU2
&
$R_X(\pi s_\ell x_q)$
&
CZ ring
\\

RU3
&
$R_Y(s_\ell x_q),\;
 R_Z(\bar{s}_\ell x_q)$
&
CNOT ring
\\

RU4
&
$R_X(s_\ell x_q),\;
 R_Y(h_\ell x_q)$
&
CNOT ring
\\

RU5
&
$R_Z(s_\ell x_q)$
&
CZ ring
\\

RU6
&
$\mathrm{IQPEmbedding}(s_\ell\mathbf{x})$
&
IQP structure
\\

RU7
&
$R_Y(s_\ell x_q)$
&
alternating CNOT
\\

RU8
&
$R_X(s_\ell x_q),\;
 R_Z(\bar{s}_\ell x_q)$
&
CZ ring
\\

\midrule

RU9
&
$R_Y(s_\ell x_q),\;
 R_Z(s_\ell x_q^2)$
&
CNOT ring
\\

RU10
&
$R_X(s_\ell x_q),\;
 R_Y(s_\ell\sin x_q)$
&
CZ ring
\\

RU11
&
$R_Z(s_\ell x_q),\;
 R_Y(\pi s_\ell x_q)$
&
alternating CNOT
\\

RU12
&
$R_X(s_\ell x_q),\;
 R_Z(s_\ell x_qx_{q^{+}})$
&
CZ ring
\\

RU13
&
$R_Y(s_\ell\tanh x_q)$
&
CNOT ring
\\

RU14
&
$R_Z\!\left[
s_\ell\,\mathrm{clip}(x_q,-\pi,\pi)
\right]$
&
CZ ring
\\

RU15
&
$R_Y(s_\ell x_q),\;
 R_Z(s_\ell\sin x_q),\;
 R_Y(s_\ell x_q^2)$
&
CNOT ring
\\

RU16
&
$\mathrm{IQPEmbedding}(s_\ell\mathbf{x}),\;
 R_Y(s_\ell x_q)$
&
IQP / local rotations
\\

\midrule

RU17
&
$R_Y(s_\ell x_q)$
&
all-to-all CZ
\\

RU18
&
$R_X(s_\ell x_q)$
&
forward CNOT + reverse CNOT
\\

RU19
&
$R_Y(s_\ell x_q)$
&
fixed CRZ chain
\\

RU20
&
$R_Z(s_\ell x_q)$
&
CNOT ring + reverse CNOT
\\

RU21
&
$R_Y(s_\ell x_q),\;
 R_Z(2s_\ell x_q),\;
 R_X(3s_\ell x_q)$
&
CNOT ring
\\

RU22
&
$R_Z\!\left[
s_\ell(2\tanh^2x_q-1)
\right]$
&
CZ ring
\\

RU23
&
$R_Y(s_\ell x_q),\;
 R_Z(s_\ell x_qx_{q^{+}})$
&
all-to-all CZ
\\

RU24
&
$R_Y(s_\ell x_q),\;
 R_Z(s_\ell\mu_x),\;
 R_X(s_\ell\sigma_x)$
&
CZ ring
\\

RU25
&
$R_X(s_\ell x_q),\;
 R_Y(s_\ell\sin x_q),\;
 R_Z(s_\ell x_q^2)$
&
CNOT ring + CZ ring
\\

\midrule

RU26
&
$R_Y(s_\ell x_q)$
&
brickwall CZ
\\

RU27
&
$R_Y(s_\ell x_q),\;
 R_Z(s_\ell x_q)$
&
brickwall CZ
\\

RU28
&
$R_X(s_\ell x_q),\;
 R_Y(s_\ell x_q)$
&
brickwall CNOT
\\

RU29
&
$R_Y(s_\ell x_q),\;
 R_Z(s_\ell x_q^2)$
&
brickwall CZ
\\

RU30
&
$R_Y(s_\ell\tanh x_q)$
&
brickwall CZ
\\

RU31
&
$R_Y(s_\ell x_q)$
&
forward CNOT chain
\\

RU32
&
$R_Y(s_\ell x_q)$
&
dilated causal CNOT
\\

RU33
&
$R_Y(s_\ell x_q),\;
 R_Z(s_\ell\sin x_q)$
&
brickwall CZ
\\

RU34
&
$R_X(s_\ell x_q),\;
 R_Y(s_\ell x_q),\;
 R_Z(s_\ell x_q)$
&
brickwall CZ
\\

\bottomrule
\end{tabular}
\end{adjustbox}
\end{table}

\clearpage
\section*{\raggedright Supplementary Note 2: Complete EPF screening grid, model complexity, and high-\texorpdfstring{$g$}{g} leaderboards}
\addcontentsline{toc}{section}{Supplementary Note 2: Complete EPF screening grid, model complexity, and high-\texorpdfstring{$g$}{g} leaderboards}
\refstepcounter{section}
\label{sn:epf_leaderboards}

\subsection{Reduced EPF screening grid and target-dependent model complexity}
\label{subsec:epf_grid_complexity}

Supplementary Table~\ref{tab:epf_results_grid} specifies the exact 544-configuration screening grid evaluated on each of the five hourly electricity-market datasets (PJM, NP, BE, FR, and DE) following the benchmark protocol of Ref.~\cite{SI-wangTimeXerEmpoweringTransformers2024}.
Supplementary Table~\ref{tab:model_complexity} evaluates the exact multistep training model complexity $s_{K,\epsilon}(Y)=\operatorname{Tr}[Y^{\mathrm T}(K+\epsilon_{\mathrm{num}}I)^{-1}Y]$ for seven representative flat configurations across all five EPF markets (PJM, NP, DE, BE, and FR), demonstrating quantitatively why worst-case $g_\epsilon$ substantially exceeds realized classical-to-quantum complexity reduction at $\epsilon_{\mathrm{num}}=10^{-7}$ (from $3\times$--$16\times$ on market winners to nearly $500\times$ for PQK-RU21) and drops further at the regression regularization scale $\lambda=10^{-2}$ (where realized ratios range from $0.71$ to $2.15$).

\begin{table}[htbp]
\caption{Reduced TimeXer Table-2-style quantum-kernel screening grid underlying the electricity-market results.
The task structure follows the short-term exogenous-variable forecasting setting considered in TimeXer \cite{SI-wangTimeXerEmpoweringTransformers2024}, while the historical-window and quantum-circuit grid is reduced to make exhaustive kernel evaluation computationally feasible.}
\label{tab:epf_results_grid}
\centering
\begin{adjustbox}{max width=\linewidth}
\begin{tabular}{ll}
\toprule
Quantity & Values used in the reduced screening \\
\midrule
Datasets & NP, PJM, BE, FR, DE \\
Sampling frequency & hourly \\
Endogenous target & Day-ahead electricity price \\
Exogenous variables & Two market-specific generation or load forecasts \\
Input channels & historical target + two exogenous variables \\
Maximum observations & 500 \\
Chronological split & 70\% / 10\% / 20\% train/validation/test \\
Input windows & $w\in\{24,96\}$ \\
Forecast horizon & $h=24$ (24 hours) \\
Gap / stride & $0/1$ \\
Encoding modes & flat, time-aware \\
Qubits & $n\in\{8,12\}$ \\
Re-uploading depth & $L\in\{1,2\}$ \\
Feature maps & RU1--RU34 and RU1-T--RU34-T (nominal) \\
Classical reference & Matched RBF kernel \\
RBF bandwidth & $\gamma=1/n$ (flat), $\gamma=1/(wn)$ (time-aware) \\
PQK bandwidth & Deterministic rule based on the training Pauli features \\
Numerical shift for $g_\epsilon$ & $10^{-7}$ on the classical training Gram \\
Quantum kernels & fidelity QK and one-local PQK \\
Regressors & SVR and KRR \\
SVR parameters & $C=1.0$, $\epsilon_{\mathrm{SVR}}=0.1$ \\
KRR parameter & $\lambda=10^{-2}$ (\texttt{alpha} in code) \\
Diagnostics & $g_\epsilon$, $A_{\mathrm{reg}}$ \\
Forecast metrics & $R^2$, MSE, RMSE, MAE \\
\bottomrule
\end{tabular}
\end{adjustbox}
\end{table}

\begin{table}[htbp]
\caption{\textbf{Target-dependent multistep model complexity for selected flat EPF configurations.}
Each row evaluates $s_{K,\epsilon}(Y)=\operatorname{Tr}[Y^{\mathrm T}(K+\epsilon_{\mathrm{num}}I)^{-1}Y]$ at the geometric-difference shift $\epsilon_{\mathrm{num}}=10^{-7}$ and the realized complexity ratio at both $\epsilon_{\mathrm{num}}=10^{-7}$ and the KRR regularization scale $\lambda=10^{-2}$, using the matched flat RBF training Gram $K_{\mathrm C}$ ($\gamma=1/n$) and exact statevector quantum training Gram $K_{\mathrm Q}$.}
\label{tab:model_complexity}
\centering
\footnotesize
\begin{adjustbox}{max width=\linewidth}
\begin{tabular}{lllrrrrrr}
\toprule
Market ($w$) & Config. & Role & $g_\epsilon$ & $s_{\mathrm C,\epsilon}$ & $s_{\mathrm Q,\epsilon}$ & $\sqrt{s_{\mathrm C,\epsilon}/s_{\mathrm Q,\epsilon}}$ & $\sqrt{s_{\mathrm C,\lambda}/s_{\mathrm Q,\lambda}}$ & Test $R^2$ (SVR/KRR) \\
\midrule
PJM ($24$) & QK-RU4 ($n=8,L=2$) & SVR winner & $22.40$ & $9.10\times 10^{5}$ & $1.46\times 10^{4}$ & $7.89$ & $2.15$ & $+0.763$ / $+0.763$ \\
PJM ($24$) & QK-RU13 ($n=12,L=2$) & KRR winner & $11.74$ & $2.53\times 10^{5}$ & $7.66\times 10^{4}$ & $1.82$ & $1.14$ & $+0.604$ / $+0.784$ \\
NP ($24$) & PQK-RU13 ($n=12,L=1$) & SVR winner & $30.74$ & $2.86\times 10^{6}$ & $7.23\times 10^{5}$ & $1.99$ & $1.06$ & $+0.382$ / $+0.048$ \\
DE ($24$) & PQK-RU12 ($n=12,L=2$) & SVR winner & $33.77$ & $9.45\times 10^{6}$ & $2.10\times 10^{5}$ & $6.71$ & $1.64$ & $+0.615$ / $-0.460$ \\
BE ($24$) & PQK-RU30 ($n=8,L=1$) & KRR winner & $9.93$ & $1.02\times 10^{6}$ & $2.58\times 10^{6}$ & $0.63$ & $0.71$ & $+0.711$ / $+0.598$ \\
FR ($24$) & PQK-RU30 ($n=8,L=1$) & KRR winner & $9.92$ & $1.01\times 10^{6}$ & $2.51\times 10^{6}$ & $0.64$ & $0.71$ & $+0.712$ / $+0.599$ \\
PJM ($96$) & PQK-RU21 ($n=8,L=1$) & Max-$g_\epsilon$ & $3888.26$ & $2.91\times 10^{8}$ & $4.68\times 10^{6}$ & $7.89$ & $1.11$ & $-0.266$ / $-1.040$ \\
\bottomrule
\end{tabular}
\end{adjustbox}
\end{table}

\clearpage
\subsection{PJM high-\texorpdfstring{$g$}{g} leaderboards and cross-market winners}
\label{subsec:cross_dataset_high_g_winners}

\begin{figure}[htbp]
  \centering
  \begin{minipage}[t]{0.48\textwidth}
    \centering
    \textbf{a}\\[1mm]
    \includegraphics[width=\linewidth]{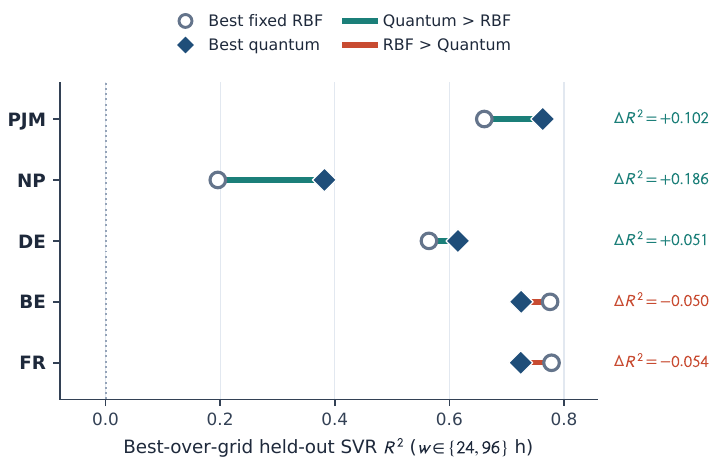}
  \end{minipage}
  \hfill
  \begin{minipage}[t]{0.48\textwidth}
    \centering
    \textbf{b}\\[1mm]
    \includegraphics[width=\linewidth]{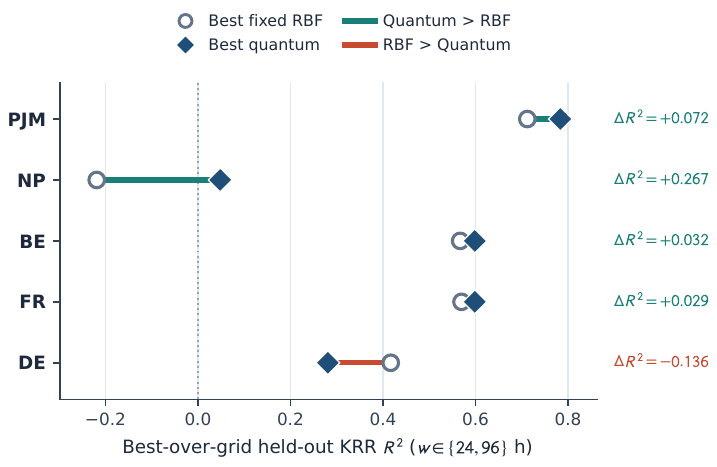}
  \end{minipage}
  \caption{\textbf{Cross-market comparison of highest-scoring RBF and quantum-kernel test scores.}
  Retrospective maximum test $R^2$ across both look-backs ($w\in\{24,96\}$ hours, $h=24$ hours) in the reduced five-market EPF grid, with score differences computed before rounding.
  \textbf{a}, SVR comparison showing positive quantum--RBF margins in PJM ($+0.102$), NP ($+0.186$), and DE ($+0.051$), and negative margins in BE ($-0.050$) and FR ($-0.054$).
  \textbf{b}, KRR comparison showing positive margins in PJM ($+0.072$), NP ($+0.267$), BE ($+0.032$), and FR ($+0.029$), and an RBF advantage in DE ($-0.136$).
  Because this grid comparison selects the strongest RBF across both $w\in\{24,96\}$ hours (yielding stronger $w=96$ RBF scores of $-0.219$ for NP KRR, $0.564$ for DE SVR, and $0.417$ for DE KRR), its margins differ from the matched $w=24$ screening in Table~1 of the Main Text.}
  \label{sfig:cross_market_regressors}
\end{figure}

To preserve the complete per-circuit record behind the Main Text summary, Supplementary Fig.~\ref{sfig:cross_market_regressors} visualizes the retrospective highest-scoring SVR and KRR comparisons across both look-backs ($w\in\{24,96\}$ hours), Supplementary Table~\ref{tab:pjm_rbf_reference_appendix} lists the matched fixed-setting RBF references for PJM at $w=h=24$, Supplementary Tables~\ref{tab:pjm_high_g_svr} and~\ref{tab:pjm_high_g_krr} rank the top-20 high-$g$ PJM quantum configurations by held-out $R^2_{\mathrm{SVR}}$ and $R^2_{\mathrm{KRR}}$, and Supplementary Table~\ref{tab:pjm_balanced_high_g} reports their intersection (the 16 balanced configurations appearing in both top-20 lists).
Supplementary Table~\ref{tab:cross_dataset_high_g_winners} summarizes the best retrospective quantum configurations within the dataset-specific high-$g$ subsets across all five electricity markets.

\begin{table}[htbp]
\caption{Highest test scores among the fixed-setting matched RBF references for PJM at $w=h=24$, listed by regressor.}
\label{tab:pjm_rbf_reference_appendix}
\centering
\small
\begin{adjustbox}{max width=\linewidth}
\begin{tabular}{llcc}
\toprule
Regressor &
Encoding &
$n$ &
$R^2$
\\
\midrule
SVR & time-aware & 12 & 0.660859 \\
KRR & flat       & 12 & 0.712045 \\
\bottomrule
\end{tabular}
\end{adjustbox}
\end{table}

\begin{table}[htbp]
\caption{PJM high-$g$ quantum kernels ranked by test $R^2_{\mathrm{SVR}}$.
All configurations use flat encoding and satisfy $g_\epsilon\geq68.8234$; exact $L=1$ fidelity-equivalent pairs from the nominal top-20 list are merged into combined rows (17 distinct rows).
Supplementary Note~1 summarizes exact fidelity equivalence classes and constant-kernel removal.}
\label{tab:pjm_high_g_svr}
\centering
\scriptsize\renewcommand{\arraystretch}{1.04}
\begin{adjustbox}{max width=\linewidth}
\begin{tabular}{llcccccc}
\toprule
Kernel &
Encoding &
$n$ &
$L$ &
$g_\epsilon$ &
$A_{\mathrm{reg}}$ &
$R^2_{\mathrm{SVR}}$ &
$R^2_{\mathrm{KRR}}$
\\
\midrule
QK-RU15 & flat & 12 & 1 &  80.34 & 0.268 & 0.750 & 0.721 \\
QK-RU25 & flat &  8 & 2 &  70.73 & 0.394 & 0.716 & 0.711 \\
QK-RU12 & flat &  8 & 2 & 117.86 & 0.347 & 0.704 & 0.693 \\
QK-RU9  & flat &  8 & 2 &  97.05 & 0.374 & 0.698 & 0.675 \\
QK-RU23 & flat &  8 & 2 &  96.16 & 0.364 & 0.694 & 0.694 \\
QK-RU28 & flat & 12 & 2 &  75.15 & 0.337 & 0.691 & 0.695 \\
QK-RU34 & flat & 12 & 1 &  71.71 & 0.328 & 0.687 & 0.685 \\
QK-RU25 & flat & 12 & 2 &  79.60 & 0.325 & 0.684 & 0.679 \\
QK-RU12 / QK-RU23 & flat & 12 & 1 &  69.01 & 0.365 & 0.683 & 0.657 \\
QK-RU9 / QK-RU29  & flat & 12 & 1 &  78.31 & 0.353 & 0.683 & 0.663 \\
QK-RU27 & flat & 12 & 2 &  84.07 & 0.279 & 0.681 & 0.683 \\
QK-RU16 & flat &  8 & 1 & 251.38 & 0.330 & 0.679 & 0.684 \\
QK-RU15 & flat &  8 & 1 &  72.76 & 0.245 & 0.675 & 0.584 \\
QK-RU9  & flat & 12 & 2 & 102.46 & 0.321 & 0.674 & 0.684 \\
QK-RU29 & flat &  8 & 2 & 154.46 & 0.307 & 0.668 & 0.660 \\
QK-RU9 / QK-RU29  & flat &  8 & 1 &  71.80 & 0.378 & 0.660 & 0.613 \\
QK-RU15 & flat &  8 & 2 & 161.33 & 0.257 & 0.656 & 0.625 \\
\bottomrule
\end{tabular}
\end{adjustbox}
\end{table}

\begin{table}[htbp]
\caption{PJM high-$g$ quantum kernels ranked by test $R^2_{\mathrm{KRR}}$.
All configurations use flat encoding and satisfy $g_\epsilon\geq68.8234$; exact $L=1$ fidelity-equivalent pairs from the nominal top-20 list are merged into combined rows (18 distinct rows).}
\label{tab:pjm_high_g_krr}
\centering
\scriptsize\renewcommand{\arraystretch}{1.04}
\begin{adjustbox}{max width=\linewidth}
\begin{tabular}{llcccccc}
\toprule
Kernel &
Encoding &
$n$ &
$L$ &
$g_\epsilon$ &
$A_{\mathrm{reg}}$ &
$R^2_{\mathrm{SVR}}$ &
$R^2_{\mathrm{KRR}}$
\\
\midrule
QK-RU15 & flat & 12 & 1 &  80.34 & 0.268 & 0.750 & 0.721 \\
QK-RU25 & flat &  8 & 2 &  70.73 & 0.394 & 0.716 & 0.711 \\
QK-RU28 & flat & 12 & 2 &  75.15 & 0.337 & 0.691 & 0.695 \\
QK-RU23 & flat &  8 & 2 &  96.16 & 0.364 & 0.694 & 0.694 \\
QK-RU12 & flat &  8 & 2 & 117.86 & 0.347 & 0.704 & 0.693 \\
QK-RU34 & flat & 12 & 1 &  71.71 & 0.328 & 0.687 & 0.685 \\
QK-RU9  & flat & 12 & 2 & 102.46 & 0.321 & 0.674 & 0.684 \\
QK-RU16 & flat &  8 & 1 & 251.38 & 0.330 & 0.679 & 0.684 \\
QK-RU27 & flat & 12 & 2 &  84.07 & 0.279 & 0.681 & 0.683 \\
QK-RU25 & flat & 12 & 2 &  79.60 & 0.325 & 0.684 & 0.679 \\
QK-RU9  & flat &  8 & 2 &  97.05 & 0.374 & 0.698 & 0.675 \\
QK-RU29 & flat & 12 & 2 & 148.99 & 0.246 & 0.632 & 0.665 \\
QK-RU9 / QK-RU29  & flat & 12 & 1 &  78.31 & 0.353 & 0.683 & 0.663 \\
QK-RU6  & flat &  8 & 1 & 213.49 & 0.378 & 0.652 & 0.661 \\
QK-RU29 & flat &  8 & 2 & 154.46 & 0.307 & 0.668 & 0.660 \\
QK-RU12 / QK-RU23 & flat & 12 & 1 &  69.01 & 0.365 & 0.683 & 0.657 \\
QK-RU12 & flat & 12 & 2 & 136.96 & 0.266 & 0.640 & 0.656 \\
QK-RU23 & flat & 12 & 2 & 108.41 & 0.304 & 0.653 & 0.654 \\
\bottomrule
\end{tabular}
\end{adjustbox}
\end{table}

\begin{table}[htbp]
\caption{Intersection of the PJM configurations appearing in both the nominal top-20 high-$g$ SVR and KRR rankings, with exact $L=1$ fidelity-equivalent pairs merged into combined rows (14 distinct rows).
Configurations are ordered by $R^2_{\mathrm{bal}}=\min(R^2_{\mathrm{SVR}},R^2_{\mathrm{KRR}})$.
The last two columns report differences from the fixed-setting matched RBF scores for each regressor.}
\label{tab:pjm_balanced_high_g}
\centering
\scriptsize\renewcommand{\arraystretch}{1.04}
\begin{adjustbox}{max width=\linewidth}
\begin{tabular}{cllcccccccccc}
\toprule
Rank &
Kernel &
Encoding &
$n$ &
$L$ &
$g_\epsilon$ &
$A_{\mathrm{reg}}$ &
$R^2_{\mathrm{SVR}}$ &
$R^2_{\mathrm{KRR}}$ &
$R^2_{\mathrm{bal}}$ &
$\overline{R^2}$ &
$\Delta R^2_{\mathrm{SVR}}$ &
$\Delta R^2_{\mathrm{KRR}}$
\\
\midrule
1  & QK-RU15 & flat & 12 & 1 &  80.34 & 0.268 & 0.750 & 0.721 & 0.721 & 0.736 & +0.089 & +0.009 \\
2  & QK-RU25 & flat &  8 & 2 &  70.73 & 0.394 & 0.716 & 0.711 & 0.711 & 0.714 & +0.055 & -0.001 \\
3  & QK-RU23 & flat &  8 & 2 &  96.16 & 0.364 & 0.694 & 0.694 & 0.694 & 0.694 & +0.033 & -0.018 \\
4  & QK-RU12 & flat &  8 & 2 & 117.86 & 0.347 & 0.704 & 0.693 & 0.693 & 0.699 & +0.043 & -0.019 \\
5  & QK-RU28 & flat & 12 & 2 &  75.15 & 0.337 & 0.691 & 0.695 & 0.691 & 0.693 & +0.030 & -0.017 \\
6  & QK-RU34 & flat & 12 & 1 &  71.71 & 0.328 & 0.687 & 0.685 & 0.685 & 0.686 & +0.026 & -0.027 \\
7  & QK-RU27 & flat & 12 & 2 &  84.07 & 0.279 & 0.681 & 0.683 & 0.681 & 0.682 & +0.020 & -0.029 \\
8  & QK-RU25 & flat & 12 & 2 &  79.60 & 0.325 & 0.684 & 0.679 & 0.679 & 0.682 & +0.023 & -0.033 \\
9  & QK-RU16 & flat &  8 & 1 & 251.38 & 0.330 & 0.679 & 0.684 & 0.679 & 0.682 & +0.018 & -0.028 \\
10 & QK-RU9  & flat &  8 & 2 &  97.05 & 0.374 & 0.698 & 0.675 & 0.675 & 0.687 & +0.037 & -0.037 \\
11 & QK-RU9  & flat & 12 & 2 & 102.46 & 0.321 & 0.674 & 0.684 & 0.674 & 0.679 & +0.013 & -0.028 \\
12 & QK-RU9 / QK-RU29 & flat & 12 & 1 &  78.31 & 0.353 & 0.683 & 0.663 & 0.663 & 0.673 & +0.022 & -0.049 \\
13 & QK-RU29 & flat &  8 & 2 & 154.46 & 0.307 & 0.668 & 0.660 & 0.660 & 0.664 & +0.007 & -0.052 \\
14 & QK-RU12 / QK-RU23 & flat & 12 & 1 &  69.01 & 0.365 & 0.683 & 0.657 & 0.657 & 0.670 & +0.022 & -0.055 \\
\bottomrule
\end{tabular}
\end{adjustbox}
\end{table}

\begin{table}[htbp]
\caption{Best predictive quantum configurations within the dataset-specific high-$g$ subsets for the five electricity-market datasets.
For each dataset, $g_{\mathrm{high}}$ denotes the empirical upper-quartile threshold used in its screening report.
Rows in the upper and lower blocks are selected independently according to test $R^2_{\mathrm{SVR}}$ and test $R^2_{\mathrm{KRR}}$, respectively.
All selected configurations use flat encoding and forecast horizon $h=24$.
The two BE-SVR rows are retained because they are tied at the reported three-decimal precision.}
\label{tab:cross_dataset_high_g_winners}
\centering
\scriptsize\renewcommand{\arraystretch}{1.04}
\setlength{\tabcolsep}{3.0pt}
\begin{adjustbox}{max width=\linewidth}
\begin{tabular}{llcccccccc}
\toprule
Dataset &
Kernel &
$g_{\mathrm{high}}$ &
$w$ &
$n$ &
$L$ &
$g_\epsilon$ &
$A_{\mathrm{reg}}$ &
$R^2_{\mathrm{SVR}}$ &
$R^2_{\mathrm{KRR}}$
\\
\midrule
\multicolumn{10}{c}{\textit{Selected by highest $R^2_{\mathrm{SVR}}$
within the high-$g$ subset}} \\
\midrule
PJM &
QK-RU15 &
68.8234 &
24 & 12 & 1 &
80.34 &
0.268 &
\textbf{0.750} &
0.721
\\
FR &
PQK-RU7 &
43.7066 &
24 & 8 & 2 &
54.42 &
0.302 &
\textbf{0.617} &
0.493
\\
BE &
PQK-RU7 &
44.5053 &
24 & 8 & 2 &
54.26 &
0.302 &
\textbf{0.616} &
0.492
\\
BE &
PQK-RU13 &
44.5053 &
24 & 8 & 2 &
56.37 &
0.239 &
\textbf{0.616} &
0.439
\\
DE &
PQK-RU6 &
44.4140 &
24 & 12 & 1 &
64.34 &
0.209 &
\textbf{0.603} &
-0.807
\\
NP &
PQK-RU23 &
47.5292 &
24 & 8 & 2 &
50.30 &
0.084 &
\textbf{0.323} &
-0.549
\\
\midrule
\multicolumn{10}{c}{\textit{Selected by highest $R^2_{\mathrm{KRR}}$
within the high-$g$ subset}} \\
\midrule
PJM &
QK-RU15 &
68.8234 &
24 & 12 & 1 &
80.34 &
0.268 &
0.750 &
\textbf{0.721}
\\
BE &
PQK-RU34 &
44.5053 &
24 & 12 & 2 &
55.38 &
0.222 &
0.600 &
\textbf{0.563}
\\
FR &
PQK-RU34 &
43.7066 &
24 & 12 & 2 &
55.25 &
0.224 &
0.599 &
\textbf{0.558}
\\
DE &
QK-RU2 &
44.4140 &
24 & 12 & 2 &
345.58 &
0.176 &
0.358 &
\textbf{0.281}
\\
NP &
PQK-RU8 &
47.5292 &
24 & 8 & 2 &
69.34 &
0.147 &
0.224 &
\textbf{0.041}
\\
\bottomrule
\end{tabular}
\end{adjustbox}
\end{table}

\clearpage
\section*{\raggedright Supplementary Note 3: EPF temporal diagnostics, naive baselines, look-back sensitivity, and classical reference checks}
\addcontentsline{toc}{section}{Supplementary Note 3: EPF temporal diagnostics, naive baselines, look-back sensitivity, and classical reference checks}
\refstepcounter{section}
\label{sn:temporal_classical_audit}

\subsection{Intrinsic temporal characteristics, naive baselines, and look-back sensitivity}
\label{app:epf_temporal_diagnostics}

Supplementary Table~\ref{tab:epf_temporal_summary} reports the intrinsic lag-24 and lag-96 target autocorrelation, seasonal-strength, maximum lagged exogenous-correlation, and descriptive all-valid-window naive-baseline diagnostics of the five 500-hour electricity-market datasets, including the near-identity coupling between BE and FR prices ($r=0.9989$ with identical exogenous series across the 500 timestamps).
Here seasonal strength is defined from the mean hourly profile $\mu_{h(t)}$ as $S_{\mathrm{seasonal}}=1-\operatorname{Var}(y_t-\mu_{h(t)})/\operatorname{Var}(y_t)$, and maximum exogenous association is $C_{\mathrm{exog}}^{\max}=\max_{j,\ell}|\operatorname{Corr}(c_{t-\ell}^{(j)},y_t)|$ maximized over exogenous covariates $j$ and non-negative historical lags $\ell$ in the dataset-level temporal summary (the exact upper lag cutoff used in the upstream diagnostic table is not separately tabulated in the archived summary).
Supplementary Table~\ref{tab:epf_complete_naive_baselines} reports the three descriptive target-only baselines (24-hour seasonal persistence, window mean, and last value) computed over all valid windows across all five markets at both $w=24$ and $w=96$ hours.
Because the set of valid windows changes with $w$ and these descriptive scores normalize against a single global target mean over all valid origins, they differ from the held-out matched-origin temporal baselines in Table~1 of the Main Text; specifically, evaluating 24-hour daily persistence on the 77 common PJM held-out origins (January 17, 2013 at 16:00 through January 20, 2013 at 20:00, with uniform lead-averaged per-step $R^2$) gives $R^2=0.087$ at both $w=24$ and $w=96$ (versus $0.507$ descriptively over all valid windows), while Table~1 of the Main Text reports the strongest of the five held-out temporal rules per market (including 168-hour weekly persistence reaching $R^2=0.943$ in BE and FR).
Supplementary Table~\ref{tab:epf_window_quantum} details how extending the historical look-back from $w=24$ to $w=96$ hours uniformly degrades retrospective quantum forecasting accuracy across all five markets while sharply inflating maximum $g_\epsilon$.

\begin{table}[htbp]
\caption{\textbf{Intrinsic temporal and exogenous characteristics of the five electricity-market datasets.}
The naive scores $R^2_{\mathrm{naive}}(24)$ at $w=h=24$ are descriptive scores over all valid windows (corresponding to the strongest entry in Supplementary Table~\ref{tab:epf_complete_naive_baselines}); matched 77-origin held-out temporal baselines appear in Table~1 of the Main Text.}
\label{tab:epf_temporal_summary}
\centering
\small
\begin{adjustbox}{max width=\linewidth}
\begin{tabular}{lccccc}
\toprule
Dataset &
$\rho_y(24)$ &
$\rho_y(96)$ &
$S_{\mathrm{seasonal}}$ &
$C_{\mathrm{exog}}^{\max}$ &
$R^2_{\mathrm{naive}}(24)$
\\
\midrule
PJM & 0.687 & 0.431 & 0.605 & 0.869 & 0.507 \\
NP  & 0.752 & 0.289 & 0.252 & 0.806 & 0.566 \\
BE  & 0.713 & 0.471 & 0.544 & 0.896 & 0.542 \\
FR  & 0.715 & 0.467 & 0.542 & 0.900 & 0.547 \\
DE  & 0.422 & 0.175 & 0.357 & 0.701 & -0.143 \\
\bottomrule
\end{tabular}
\end{adjustbox}
\end{table}

\begin{table}[htbp]
\caption{Target-only temporal baselines for the five EPF datasets.
All experiments use forecast horizon $h=24$.
These descriptive scores use all valid windows and a target variance computed around a single mean across origins and forecast steps.
Bold entries indicate the strongest target-only reference for each dataset and historical-window length.}
\label{tab:epf_complete_naive_baselines}
\centering
\small
\begin{adjustbox}{max width=\linewidth}
\begin{tabular}{lcrrr}
\toprule
Dataset &
$w$ &
Seasonal 24h &
Mean window &
Last value
\\
\midrule
PJM & 24 & \textbf{0.507} & -0.014 & -0.594 \\
PJM & 96 & \textbf{0.574} & -0.143 & -0.584 \\
\midrule
NP  & 24 & \textbf{0.566} &  0.306 & -0.119 \\
NP  & 96 & \textbf{0.522} &  0.000 & -0.246 \\
\midrule
BE  & 24 & \textbf{0.542} &  0.067 & -0.621 \\
BE  & 96 & \textbf{0.571} &  0.021 & -0.545 \\
\midrule
FR  & 24 & \textbf{0.547} &  0.070 & -0.609 \\
FR  & 96 & \textbf{0.577} &  0.020 & -0.530 \\
\midrule
DE  & 24 & -0.171 & \textbf{-0.143} & -0.523 \\
DE  & 96 & -0.272 & \textbf{-0.167} & -0.496 \\
\bottomrule
\end{tabular}
\end{adjustbox}
\end{table}

\begin{table}[htbp]
\caption{Historical-window dependence of the reduced EPF quantum-kernel screening.
All results use forecast horizon $h=24$.
Across the five markets, the highest test scores for both quantum regressors decrease at $w=96$, while maximum geometric difference increases.}
\label{tab:epf_window_quantum}
\centering
\scriptsize\renewcommand{\arraystretch}{1.04}
\begin{adjustbox}{max width=\linewidth}
\begin{tabular}{lcccccccc}
\toprule
Dataset &
$\rho_y(24)$ &
$\rho_y(96)$ &
$R^2_{Q,\mathrm{SVR}}(24)$ &
$R^2_{Q,\mathrm{SVR}}(96)$ &
$R^2_{Q,\mathrm{KRR}}(24)$ &
$R^2_{Q,\mathrm{KRR}}(96)$ &
$g_{\max}(24)$ &
$g_{\max}(96)$
\\
\midrule
PJM & 0.687 & 0.431 & 0.763 & 0.207 & 0.784 & 0.146 & 589.11 & 3888.26 \\
NP &
0.752 & 0.289 &
0.382 & 0.100 &
0.048 & -0.012 &
1641.89 & 3286.83
\\
FR &
0.715 & 0.467 &
0.724 & 0.158 &
0.599 & -0.285 &
408.54 & 1866.45
\\
BE &
0.713 & 0.471 &
0.725 & 0.159 &
0.598 & -0.281 &
407.77 & 1859.64
\\
DE &
0.422 & 0.175 &
0.615 & 0.394 &
0.281 & 0.125 &
1388.82 & 4566.14 \\
\bottomrule
\end{tabular}
\end{adjustbox}
\end{table}

\clearpage
\subsection{Classical RBF sensitivity check and uncompressed full-window linear ridge}
\label{app:rbf_sensitivity}

To ensure that quantum-versus-classical comparisons are not artifacts of fixed RBF hyperparameters or qubit-matched feature compression, Supplementary Table~\ref{tab:rbf_sensitivity} compares fixed-setting matched RBF against both validation-tuned matched RBF and uncompressed full-window RBF across all 20 market--look-back--regressor combinations.
Further expanding the classical search to 1,325 SVR and 795 KRR candidates per market and look-back (21,200 configurations across 53 merged representation--bandwidth pairs, exceeding the 458 retained quantum configurations) improves chronological validation $R^2$ in all 20 comparisons relative to validation-selected fixed-setting RBF while improving test $R^2$ in only 6 of 20 (median test-score difference $-0.104$), indicating sensitivity of model selection to the short validation block and motivating the 12-season prospective study in the Main Text.
Supplementary Table~\ref{tab:full_window_ridge} reports the uncompressed multi-output linear ridge benchmark tuned strictly on the chronological validation partition over $\lambda_{\mathrm{ridge}}\in\{10^{-2},10^{-1},\ldots,10^8,\infty\}$ with an unpenalized intercept.

\begin{table}[htbp]
\caption{Test $R^2$ in the classical RBF sensitivity check.
Fixed max is the highest test score with fixed bandwidth and regressor settings over the four matched representations.
Full window uses the uncompressed standardized window and equals the fixed 12-qubit time-aware RBF under the bandwidth convention in Supplementary Note~1.
Tuned is selected on validation over all four matched representations and the stated parameter grid.}
\label{tab:rbf_sensitivity}
\centering
\scriptsize\renewcommand{\arraystretch}{1.04}
\begin{adjustbox}{max width=\linewidth}
\begin{tabular}{llrrrrrr}
\toprule
& & \multicolumn{3}{c}{$w=24$} & \multicolumn{3}{c}{$w=96$} \\
Market & Regressor & Fixed max & Full window & Tuned & Fixed max & Full window & Tuned \\
\midrule
PJM & SVR & $0.661$ & $0.661$ & $0.554$ & $0.215$ & $0.215$ & $-0.185$ \\
PJM & KRR & $0.712$ & $0.608$ & $0.594$ & $0.211$ & $0.211$ & $-0.019$ \\
NP & SVR & $0.196$ & $-0.335$ & $-0.698$ & $-0.064$ & $-0.099$ & $0.002$ \\
NP & KRR & $-0.354$ & $-0.354$ & $-10.680$ & $-0.219$ & $-0.219$ & $0.022$ \\
BE & SVR & $0.776$ & $0.736$ & $0.610$ & $0.222$ & $0.101$ & $-0.197$ \\
BE & KRR & $0.567$ & $0.552$ & $0.638$ & $-0.062$ & $-0.129$ & $-0.365$ \\
FR & SVR & $0.778$ & $0.738$ & $0.614$ & $0.222$ & $0.104$ & $-0.197$ \\
FR & KRR & $0.570$ & $0.555$ & $0.593$ & $-0.051$ & $-0.117$ & $-0.364$ \\
DE & SVR & $0.549$ & $0.501$ & $0.562$ & $0.564$ & $0.559$ & $0.072$ \\
DE & KRR & $0.286$ & $0.257$ & $0.612$ & $0.417$ & $0.361$ & $-0.477$ \\
\bottomrule
\end{tabular}
\end{adjustbox}
\end{table}

\begin{table}[htbp]
\caption{Uncompressed linear ridge on the original electricity-market splits.
Each entry uses 27 validation and 77 test origins with horizon $h=24$ hours and the same train-fitted transformations as the other full-window controls.
$\lambda_{\mathrm{ridge}}=\infty$ denotes the intercept-only fit.}
\label{tab:full_window_ridge}
\centering
\small
\begin{adjustbox}{max width=\linewidth}
\begin{tabular}{lrrrr}
\toprule
& \multicolumn{2}{c}{$w=24$} & \multicolumn{2}{c}{$w=96$} \\
Market & Penalty & Test $R^2$ & Penalty & Test $R^2$ \\
\midrule
PJM & $1000$ & $0.424$ & $1000$ & $0.225$ \\
NP & $100$ & $0.013$ & $1000$ & $-1.782$ \\
BE & $100$ & $0.732$ & $10^{6}$ & $-0.936$ \\
FR & $100$ & $0.737$ & $\infty$ & $-0.968$ \\
DE & $10$ & $0.467$ & $1000$ & $-0.135$ \\
\bottomrule
\end{tabular}
\end{adjustbox}
\end{table}

\clearpage
\section*{\raggedright Supplementary Note 4: Out-of-domain multivariate forecasting stress tests}
\addcontentsline{toc}{section}{Supplementary Note 4: Out-of-domain multivariate forecasting stress tests}
\refstepcounter{section}
\label{sn:stress_tests}

To evaluate geometric pre-screening under severe input-dimension compression beyond the three-channel electricity-market regime, we test six standard multivariate forecasting benchmarks (Traffic, ETTh1, ETTh2, ETTm1, ETTm2, and Electricity) over 1,500 consecutive observations at look-back $w=96$.
Supplementary Table~\ref{tab:table3_screening_grid} defines the reduced screening grid (excluding structurally constant feature maps, spanning horizons $h\in\{24,96,192\}$ and up to $n=16$ qubits for Electricity), while Supplementary Table~\ref{tab:stress_weighted_results} and the Main Text report the primary $h=24$ comparisons.
Supplementary Table~\ref{tab:stress_window_counts} lists the exact training and test window counts (including the deterministic 256/128 subsampling applied to Traffic and ETT), Supplementary Table~\ref{tab:stress_compression} quantifies the flat and time-aware compression ratios (reaching $10{,}344:1$ on Traffic and $3{,}852:1$ on Electricity), and Supplementary Table~\ref{tab:stress_weighted_results} summarizes the resulting retrospective pooled $R^2$ values across classical and quantum models on the joint multivariate benchmarks.
For the single-target Electricity experiment at $h=24$, using the original uniform lead-averaged $R^2$ metric and excluding structurally constant quantum kernels, fixed RBF outperforms quantum kernels under both SVR ($0.695$ versus $0.566$) and KRR ($0.771$ versus $0.527$).
These stress-test comparisons are descriptive and based on retrospective test-set rankings; they do not establish statistical superiority or prospective quantum advantage.

\begin{table}[htbp]
\caption{Reduced screening grid for the out-of-domain forecasting stress test.
Traffic and the ETT datasets use joint multivariate forecasting, whereas Electricity uses single-target forecasting with historical exogenous variables.
Look-back and forecast horizon are expressed in dataset-specific sampling steps.
The corresponding physical durations are also reported.}
\label{tab:table3_screening_grid}

\centering
\small
\begin{adjustbox}{max width=\linewidth}
\begin{tabular}{lccc}
\toprule

Quantity &
Traffic &
ETTh1/ETTh2/ETTm1/ETTm2 &
Electricity
\\
\midrule

Forecasting task &
multivariate &
multivariate &
single target + exogenous
\\

Input channels $d_s$ &
862 &
7 &
321
\\

Target variables $m$ &
862 &
7 &
1
\\

Exogenous variables $p$ &
0 &
0 &
320
\\

Sampling interval &
1 h &
1 h (ETTh), 15 min (ETTm) &
1 h
\\

Look-back $w$ (steps) &
96 &
96 &
96
\\

Forecast horizon $h$ (steps) &
24 &
24 &
$\{24,96,192\}$
\\

Physical look-back &
96 h &
96 h (ETTh), 24 h (ETTm) &
96 h
\\

Physical forecast horizon &
24 h &
24 h (ETTh), 6 h (ETTm) &
$\{24,96,192\}$ h
\\

Output dimension &
20688 &
168 &
$h$
\\

Forecast gap (steps) &
0 &
0 &
0
\\

Stride (steps) &
1 &
1 &
1
\\

Retained observations &
1500 &
1500 &
1500
\\

Approx. temporal coverage &
62.5 days &
62.5 days (ETTh), 15.6 days (ETTm) &
62.5 days
\\

Split &
70/10/20 &
70/10/20 &
70/10/20
\\

Encoding &
flat, time-aware &
flat, time-aware &
flat, time-aware
\\

Qubits $n$ &
$\{8,12\}$ &
$\{8,12\}$ &
$\{8,12,16\}$
\\

Re-uploading layers $L$ &
$\{1,2\}$ &
$\{1,2\}$ &
$\{1,2\}$
\\

Feature maps &
RU1--RU34 &
RU1--RU34 &
RU1--RU34
\\

Quantum kernels &
QK, PQK &
QK, PQK &
QK, PQK
\\

Classical kernel &
RBF &
RBF &
RBF
\\

SVR &
not evaluated &
$C=1,\ \epsilon_{\mathrm{SVR}}=0.1$ &
$C=1,\ \epsilon_{\mathrm{SVR}}=0.1$
\\

KRR &
$\lambda=10^{-2}$ &
$\lambda=10^{-2}$ &
$\lambda=10^{-2}$
\\

\bottomrule
\end{tabular}
\end{adjustbox}
\end{table}

\begin{table}[htbp]
\caption{Supervised window counts in the out-of-domain forecasting experiments.
All datasets use $w=96$ and 1500 observations.
Traffic and ETT use deterministic random subsampling within the chronological training and test partitions.}
\label{tab:stress_window_counts}
\centering
\small

\begin{adjustbox}{max width=\linewidth}
\begin{tabular}{lrrrr}
\toprule
Dataset & $h$ & Train & Val. & Test \\
\midrule
Traffic     & 24  & 256 & 127 & 128 \\
ETTh1       & 24  & 256 & 127 & 128 \\
ETTh2       & 24  & 256 & 127 & 128 \\
ETTm1       & 24  & 256 & 127 & 128 \\
ETTm2       & 24  & 256 & 127 & 128 \\
Electricity & 24  & 931 & 127 & 277 \\
Electricity & 96  & 859 & 55  & 205 \\
Electricity & 192 & 763 & 0   & 109 \\
\bottomrule
\end{tabular}
\end{adjustbox}
\end{table}

\begin{table}[htbp]
\caption{Dimension-matching ratios for the out-of-domain forecasting tasks.
For flat encoding, the ratio is $wd_s/n$.
For time-aware encoding, the ratio is $d_s/n$ at each temporal step.
Ratios below unity correspond to coordinate replication.}
\label{tab:stress_compression}
\centering
\small

\begin{adjustbox}{max width=\linewidth}
\begin{tabular}{lrrrr}
\toprule
Dataset & $d_s$ & $n$ & Flat & Time-aware \\
\midrule
Traffic     & 862 & 8  & 10344 & 107.750 \\
Traffic     & 862 & 12 & 6896  & 71.833 \\
ETT         & 7   & 8  & 84    & 0.875 \\
ETT         & 7   & 12 & 56    & 0.583 \\
Electricity & 321 & 8  & 3852  & 40.125 \\
Electricity & 321 & 12 & 2568  & 26.750 \\
Electricity & 321 & 16 & 1926  & 20.063 \\
\bottomrule
\end{tabular}
\end{adjustbox}
\end{table}

\begin{table}[htbp]
\caption{Retrospective highest-scoring pooled $R^2$ for the multivariate stress tests.
Structurally constant quantum kernels are excluded from the rankings.
The highest score among RBF, quantum, and temporal references is highlighted in bold.
Scores are reconstructed from archived MSE values and the original test targets.}
\label{tab:stress_weighted_results}

\centering
\small
\begin{adjustbox}{max width=\linewidth}
\begin{tabular}{llrrr}
\toprule
Dataset & Model & RBF & Quantum & Temporal \\
\midrule

Traffic & KRR
& $\mathbf{0.502}$ & $0.479$ & $-0.110$ \\

ETTh1 & SVR
& $\mathbf{-0.179}$ & $-0.857$ & $-0.292$ \\

ETTh1 & KRR
& $\mathbf{-0.204}$ & $-0.920$ & $-0.292$ \\

ETTh2 & SVR
& $\mathbf{0.349}$ & $0.285$ & $0.007$ \\

ETTh2 & KRR
& $\mathbf{0.304}$ & $0.082$ & $0.007$ \\

ETTm1 & SVR
& $-0.723$ & $-0.678$ & $\mathbf{0.085}$ \\

ETTm1 & KRR
& $-1.139$ & $-1.123$ & $\mathbf{0.085}$ \\

ETTm2 & SVR
& $0.040$ & $\mathbf{0.129}$ & $0.024$ \\

ETTm2 & KRR
& $-0.034$ & $-0.039$ & $\mathbf{0.024}$ \\

\bottomrule
\end{tabular}
\end{adjustbox}
\end{table}

\clearpage
\section*{\raggedright Supplementary Note 5: Hardware protocol, Weyl spectral-perturbation proof, and finite-shot noise scaling}
\addcontentsline{toc}{section}{Supplementary Note 5: Hardware protocol, Weyl spectral-perturbation proof, and finite-shot noise scaling}
\refstepcounter{section}
\label{sn:hardware_weyl}

\subsection{Weyl spectral-perturbation bound for regularized geometric difference}
\label{subsec:weyl_proof}

Let $K_{\mathrm{C}},K_{\mathrm{Q}}\in\mathbb{R}^{N\times N}$ be symmetric positive-semidefinite training Gram matrices, let $\epsilon_{\mathrm{num}}>0$, denote the spectral norm (largest singular value) by $\|\cdot\|_\infty$, and define the regularized classical matrix $M = K_{\mathrm{C}}+\epsilon_{\mathrm{num}}I \succ 0$.
Let $\hat{K}_{\mathrm{Q},+}=K_{\mathrm{Q}}+\Delta$ denote any symmetric positive-semidefinite finite-shot or hardware estimate of $K_{\mathrm{Q}}$, where $\Delta=\hat{K}_{\mathrm{Q},+}-K_{\mathrm{Q}}$ is symmetric.
Recall that the regularized geometric difference satisfies
\begin{equation}
    g_\epsilon(K_{\mathrm{C}}\parallel K_{\mathrm{Q}})
    = \sqrt{\left\|\sqrt{K_{\mathrm{Q}}}\,M^{-1}\sqrt{K_{\mathrm{Q}}}\right\|_\infty}
    = \sqrt{\lambda_{\max}\!\left(M^{-1/2}K_{\mathrm{Q}}M^{-1/2}\right)},
    \label{eq:supp_g_sym}
\end{equation}
because $PQ$ and $QP$ share the same nonzero eigenvalues for $P=\sqrt{K_{\mathrm{Q}}}M^{-1/2}$ and $Q=M^{-1/2}\sqrt{K_{\mathrm{Q}}}$.

\begin{proposition}[Weyl perturbation bound for $\hat{g}_\epsilon^2$]
Let $A=M^{-1/2}K_{\mathrm{Q}}M^{-1/2}$ and $E=M^{-1/2}\Delta M^{-1/2}$.
Then $\hat{g}_\epsilon^2 = \lambda_{\max}(A+E)$ satisfies
\begin{equation}
    \left|\hat{g}_\epsilon^2 - g_\epsilon^2\right|
    \le \left\|M^{-1/2}\Delta M^{-1/2}\right\|_\infty
    \le \frac{\|\Delta\|_\infty}{\lambda_{\min}(K_{\mathrm{C}})+\epsilon_{\mathrm{num}}},
    \label{eq:supp_weyl_bound}
\end{equation}
and consequently $\hat{g}_\epsilon \le \sqrt{g_\epsilon^2 + \|M^{-1/2}\Delta M^{-1/2}\|_\infty} \le \sqrt{g_\epsilon^2 + \|\Delta\|_\infty/(\lambda_{\min}(K_{\mathrm{C}})+\epsilon_{\mathrm{num}})}$.
\end{proposition}

\begin{proof}
Both $A$ and $E$ are real symmetric matrices, so Weyl's eigenvalue perturbation theorem directly implies
\begin{equation}
    \left|\lambda_{\max}(A+E)-\lambda_{\max}(A)\right|
    \le \|E\|_\infty
    = \left\|M^{-1/2}\Delta M^{-1/2}\right\|_\infty.
\end{equation}
Applying submultiplicativity of the spectral norm yields
\begin{equation}
    \left\|M^{-1/2}\Delta M^{-1/2}\right\|_\infty
    \le \left\|M^{-1/2}\right\|_\infty^2 \|\Delta\|_\infty
    = \frac{\|\Delta\|_\infty}{\lambda_{\min}(M)}
    = \frac{\|\Delta\|_\infty}{\lambda_{\min}(K_{\mathrm{C}})+\epsilon_{\mathrm{num}}},
\end{equation}
since $M=K_{\mathrm{C}}+\epsilon_{\mathrm{num}}I$ has minimum eigenvalue $\lambda_{\min}(K_{\mathrm{C}})+\epsilon_{\mathrm{num}}>0$.
Because $\hat{g}_\epsilon^2 = \lambda_{\max}(A+E)$ and $g_\epsilon^2 = \lambda_{\max}(A)$, substituting both inequalities establishes Eq.~\eqref{eq:supp_weyl_bound}.
Taking square roots of $\hat{g}_\epsilon^2 \le g_\epsilon^2 + \|E\|_\infty$ gives the $g$-level upper bound.
Because $E$ need not be positive semidefinite, $\lambda_{\max}(A+E)$ can also fall below $\lambda_{\max}(A)$, accommodating slight downward shifts such as QK-RU30 on IBM Nighthawk R2 ($1.602$ versus $1.709$).
\end{proof}

Equation~\eqref{eq:supp_weyl_bound} is consistent with the stark discrepancy between PQK-RU19 and the other three hardware circuits: when $\lambda_{\min}(K_{\mathrm{C}})\approx 10^{-4}$ and $\epsilon_{\mathrm{num}}=10^{-7}$, the coarse amplification prefactor $(\lambda_{\min}(K_{\mathrm{C}})+\epsilon_{\mathrm{num}})^{-1}\approx 8.6\times 10^{3}$ permits $\mathcal{O}(10^3)$ perturbations in $\hat{g}_\epsilon^2$ (for PQK-RU19 at 1,024 shots, mean $\|\Delta\|_\infty=0.312$ gives a coarse $\lambda_{\min}$-form upper bound of $51.8^2\approx 2{,}680$), whereas the realized 1,024-shot perturbation ($\hat{g}_\epsilon^2-g_\epsilon^2\approx 49$) and exact Weyl bound ($\approx 52$) are $\mathcal{O}(10^1)$.
Because $g_\epsilon^2=6.13$ is small for PQK-RU19, an $\mathcal{O}(10^1)$ perturbation already produces $3.01\times$ relative inflation under 1,024-shot independent-marginal binomial sampling alone (95th percentile $8.11$, or $3.28\times$; mean per-draw exact Weyl upper bound $7.62$, or $3.08\times$), and a 50-draw exact 16-qubit joint-basis 1,024-shot check (retaining all multi-qubit measurement covariances $\operatorname{Cov}(\widehat{P}_i,\widehat{P}_j)$) yields $7.36\pm 0.36$ ($2.98\times$; 95th percentile $7.90$, maximum $8.00$).
Direct evaluation on all 18 Table~4 hardware runs (all 15 PQK runs and all three subsampled QK-RU30 runs, reproducing every full-precision archived $g_\epsilon$ within $2.3\times 10^{-11}$, KRR $R^2$ within $1.2\times 10^{-15}$, and SVR $R^2$ within $1.4\times 10^{-5}$, and reconstructing all saved Pauli features and overlap matrices exactly from raw bitstring counts) confirms numerical consistency with Eq.~\eqref{eq:supp_weyl_bound} on every run: on PQK-RU19, exact hardware Weyl upper bounds are $18.52$--$20.18$ versus observed $18.46$--$20.11$ across the four Nighthawk R2 runs (tight within $0.32\%$--$0.37\%$; $\|\Delta\|_\infty=0.74$--$0.87$, $\|M^{-1/2}\Delta M^{-1/2}\|_\infty=336.9$--$401.1$) and $10.79$ versus $10.69$ on \texttt{ibm\_fez} (within $0.98\%$; $\|\Delta\|_\infty=0.545$, $\|M^{-1/2}\Delta M^{-1/2}\|_\infty=110.3$); the other circuits yield exact upper bounds of $22.00$--$22.72$ (PQK-RU12, including \texttt{ibm\_fez} at $22.00$, observed $20.32$--$21.97$), $18.57$--$19.71$ (PQK-RU26, observed $17.89$--$19.38$), and $1.89$--$2.11$ (QK-RU30, observed $1.513$--$1.657$, including \texttt{ibm\_phoenix} run~1 at $g_\epsilon=1.657$ and exact bound $1.89$).
Direct evaluation on the 19th archived run (unsubsampled 107-window QK-RU30 on \texttt{ibm\_chicago}, 5,671 training and 3,745 test overlap circuits) likewise reconstructs both the $107\times 107$ training and $35\times 107$ test overlap matrices exactly (zero maximum absolute reconstruction error) from raw bitstring counts, reproduces full-precision archived $g_\epsilon=49.708$ within $10^{-10}$, KRR $R^2=-9.370$ within $2.0\times 10^{-12}$, target alignment $0.345$ within $10^{-16}$, and SVR $R^2=0.801$ within $3.0\times 10^{-4}$ on the indefinite precomputed matrix, and satisfies Eq.~\eqref{eq:supp_weyl_bound} on the PSD-clipped estimate $\hat{K}_{\mathrm{Q},+}$ ($\|\Delta\|_\infty=5.445$, $\|M^{-1/2}\Delta M^{-1/2}\|_\infty=2{,}461.4$, exact Weyl upper bound $49.83$ versus observed $49.71$, tight within $0.25\%$; coarse bound $439.7$, compared with noiseless 107-window $g_\epsilon=4.650$ at $\lambda_{\min}(K_{\mathrm{C}})=2.81\times 10^{-5}$).
Residual decomposition of the saved PQK-RU19 Pauli features ($107\times 48$ train and $35\times 48$ test) traces Nighthawk R2's excess over Heron R2 ($7.84\times$ mean versus $4.32\times$) to localized, input-dependent $Y$-component residuals concentrated on one to three qubits: \texttt{ibm\_chicago} runs~1 and~2 (same day, identical compiled gate counts and depths on all 321 training circuits) have raw training-feature RMS difference $0.0386$ (per-execution noise-scale estimate $0.0386/\sqrt{2}=0.0273$, inside $1/\sqrt{1024}=0.0313$), whereas runs~1 and~4 (11 days apart, after partial remapping of \texttt{q8}--\texttt{q15}) have raw RMS $0.0544$; averaging all three \texttt{ibm\_chicago} runs still yields $g_\epsilon=18.62$, static per-qubit $3\times 3$ Bloch affine distortions give $2.46$--$2.49$, replacing \texttt{q5} lowers \texttt{ibm\_chicago} run~1 from $19.43$ to $13.12$, and replacing the top three qubits lowers all four Nighthawk R2 runs to $11.03$--$11.83$.
Unfiltered $Y$-component residuals on \texttt{ibm\_chicago} \texttt{q5} correlate at $r=0.971$ across all 107 training windows and $r=0.964$ across all 35 test windows between runs~1 and~4 (on shared physical qubits \texttt{q0}--\texttt{q6}, where correlations span $r=0.51$--$0.97$), whereas \texttt{q8}--\texttt{q15} drop from $r=0.16$--$0.81$ (runs~1 versus~2) to $|r|\le 0.23$ (runs~1 versus~4) after path remapping; between \texttt{ibm\_chicago} run~1 and the single \texttt{ibm\_phoenix} run, unfiltered $Y$-component residuals over all 142 windows correlate at $r=-0.684$ on \texttt{q5} and $r=+0.718$ on \texttt{q7} (with azimuthal phase residuals on $|X_{\mathrm{exact}}|>0.4$ clustering near $\pm 0.3\,\mathrm{rad}$ on \texttt{ibm\_chicago} \texttt{q5} and correlating at $r=-0.692$, $n=97$, on \texttt{q5} and $r=+0.729$, $n=92$, on \texttt{q7}).
Empirical Bloch-norm excursions reach $|\mathbf{r}_q|^2=1.21$--$1.29$ on \texttt{ibm\_chicago} (\texttt{q5}, sample~3) and $1.31$ on \texttt{ibm\_phoenix} (\texttt{q7}, sample~36, versus at most $1.10$ on \texttt{ibm\_fez}; on PQK-RU12 \texttt{ibm\_chicago} run~1, one test sample also reaches $1.19$ on \texttt{q6}).
Inspecting all 2,130 transpiled PQK-RU19 circuit diagnostics confirms that all 710 paired $X$- and $Y$-basis circuits shared identical initial physical layouts (zero SWAP routing and no final qubit permutation), while aggregate gate counts differed across bases ($77$--$78$ versus $76$ $\sqrt{X}$ gates on \texttt{ibm\_chicago}, $78$--$79$ versus $78$ on \texttt{ibm\_phoenix}, and $79$ versus $79$ on \texttt{ibm\_fez}); because the archived diagnostics omit full transpiled gate sequences, they do not separate compilation, basis-rotation, and coherent device-error contributions, motivating shared parametric state-preparation compilation in future PQK hardware workflows.
By contrast, when $g_\epsilon^2$ is already large (PQK-RU12 and PQK-RU26, $g_\epsilon^2\approx 300\text{--}415$) or when subsampling to 30 training windows raises $\lambda_{\min}(K_{\mathrm{C}})$ by $2{,}624\times$ to $7.36\times 10^{-2}$ (QK-RU30), the relative inflation of $\hat{g}_\epsilon$ remains modest ($1.03\times$--$1.11\times$).
Empirically, held-out KRR $R^2$ remains near its noiseless value across these finite-shot draws; unlike $g_\epsilon$, quantum KRR solves $(K_{\mathrm{Q}}+\lambda I)^{-1}Y$ at $\lambda=10^{-2}$ and never inverts the ill-conditioned classical reference matrix $K_{\mathrm{C}}+\epsilon_{\mathrm{num}}I$ responsible for this diagnostic amplification (full predictive stability depends on the spectrum of $K_{\mathrm{Q}}+\lambda I$ and perturbations in both training and test quantum Gram matrices).

\subsection{Hardware demonstration parameters and finite-shot simulation verification}
\label{subsec:hardware_tables}

Supplementary Table~\ref{tab:table_hardwareparam} records the exact dataset splits, window counts, qubit counts, layer depths, and subsampling choices for the four circuits executed on IBM Nighthawk R2 (\texttt{ibm\_chicago}, \texttt{ibm\_phoenix}; 3, 5, 4, and 3 Table~4 runs for PQK-RU12, PQK-RU26, PQK-RU19, and QK-RU30, plus the unsubsampled QK-RU30 diagnostic on \texttt{ibm\_chicago}) and IBM Heron R2 (\texttt{ibm\_fez}; single run per PQK) using \texttt{qiskit-1.4.6} and \texttt{qiskit-ibm-runtime-0.43.1} (jobs submitted November 4--23, 2026 and executed November 5--23, 2026 UTC).
Circuits were compiled per input window and measurement basis with Qiskit's AI-assisted pass manager at optimization level 3 and AI optimization level 3~\cite{SI-ibm_transpilation} (with Qiskit's preset pass manager tested on both \texttt{ibm\_chicago} QK-RU30 runs, i.e., the 30-window Table~4 run and the 107-window unsubsampled diagnostic run, where the overlap circuits compile to single-qubit gates only and therefore do not test two-qubit gate compilation) and executed via Qiskit Runtime \texttt{SamplerV2} in batch mode (batches of 10 circuits for PQK and 100 for QK-RU30) at 1,024 shots per Pauli basis ($X$ via $H$, $Y$ via $S^\dagger$ followed by $H$, i.e., operator $HS^\dagger$, and $Z$ native) or overlap circuit across both training and test splits with dynamical decoupling, twirling, and readout error mitigation disabled.
Per-run median readout and active-CZ calibration errors spanned $0.29\%$--$0.67\%$ and $0.121\%$--$0.132\%$ on \texttt{ibm\_chicago} (11 runs, comprising the 10 Table~4 runs plus the unsubsampled QK-RU30 run at $0.29\%$ median readout error, excluding zero-CZ QK-RU30 runs from active-CZ medians), $0.23\%$--$0.49\%$ and $0.130\%$--$0.148\%$ on \texttt{ibm\_phoenix} (5 runs, excluding zero-CZ QK-RU30 runs from active-CZ medians), and $0.63\%$--$0.90\%$ and $0.201\%$--$0.232\%$ on \texttt{ibm\_fez} (3 runs).
Transpiled depths and two-qubit depths spanned $19$--$21$ / $8$--$9$ on Nighthawk R2 ($22$--$24$ / $12$ on Heron R2) for PQK-RU12 (24 CZ), $19$--$28$ / $10$--$13$ ($16$--$23$ / $7$--$12$) for PQK-RU26 (22 CZ), $62$--$84$ / $16$--$20$ ($53$--$61$ / $14$) for PQK-RU19 (30 CZ), and $5$ / $0$ (zero CZ gates) across all 13,871 QK-RU30 overlap circuits (4,455 across the three subsampled Table~4 runs plus 9,416 in the unsubsampled \texttt{ibm\_chicago} run); reported Nighthawk R2 standard deviations reflect variation across complete executions (combining compilation, backend/calibration conditions, and finite sampling).
Supplementary Table~\ref{tab:shot_scaling_summary} summarizes the zero-noise independent-marginal finite-shot scaling (re-estimating the PQK bandwidth $\eta$ from each noisy training draw), exact Weyl upper-bound verification, KRR predictive stability, and $\epsilon_{\mathrm{num}}$ regularization taming across all four circuits from our deterministic local replay (50 binomial draws per shot budget, seed 2026).

\begin{table}[htbp]
\caption{Parameters for the kernels used in the hardware demonstration on the first 200 hourly PJM rows (January 1 at 00:00 through January 9 at 07:00, 2013).
Common parameters not listed in the table are flat encoding, SVR ($C=1$, $\epsilon_{\mathrm{SVR}}=0.1$), and KRR ($\lambda=10^{-2}$).
The test horizons run through January 9 at 07:00 for all configurations, starting on January 7 at 16:00 (29 origins through January 8 at 20:00 for $h=12$; 35 origins through January 9 at 02:00 for $h=6$).
For QK-RU30, the hardware notebook uniformly thins the 107 training windows to 30 via uniformly spaced index selection while retaining all 35 test windows (435 training and 1,050 test overlap circuits), limiting the quadratic $O(N^2)$ circuit count; independent statevector replay reproduces the reported simulation scores and $g_\epsilon$ under this exact rule, and all 4,455 transpiled Table~4 overlap circuits plus all 9,416 overlap circuits in the unsubsampled diagnostic run compile to depth~5 and zero two-qubit depth after cancelling the data-independent single-layer brick-wall CZ block $W^\dagger W=I$.
In the raw-bitstring- and matrix-verified unsubsampled \texttt{ibm\_chicago} diagnostic run (using all 107 training windows, 9,416 overlap circuits without pre-fit PSD projection), measurement and hardware perturbations} yield $\lambda_{\min}(\hat{K}_{\mathrm{Q}})=-0.181$ (37 of 107 negative eigenvalues, $\operatorname{cond}(\hat{K}_{\mathrm{Q}}+\lambda I)=1.49\times 10^4$), raising $g_\epsilon$ to $49.71$ (exact PSD-clipped Weyl upper bound $49.83$, within $0.25\%$) and collapsing KRR to $R^2=-9.370$ while SVR reaches $R^2=0.801$.
\label{tab:table_hardwareparam}
\centering
\small
\begin{adjustbox}{max width=\linewidth}
\begin{tabular}{lcccc}
\toprule
Quantity & PQK-RU12 & PQK-RU26 & PQK-RU19 & QK-RU30
\\
\midrule
Look-back $w$ &
24 &
24 &
48 &
48
\\

Forecast horizon $h$ &
12 &
12 &
6 &
6
\\

Split &
70/10/20 &
70/10/20 &
80/0/20 &
80/0/20
\\

Windows (train / val / test) &
105 / 9 / 29 &
105 / 9 / 29 &
107 / 0 / 35 &
30 / 0 / 35
\\

Qubits $n$ &
12 &
12 &
16 &
12
\\

Re-uploading layers $L$ &
2 &
2 &
1 &
1
\\

Training sub-sample &
None &
None &
None &
30
\\

\bottomrule
\end{tabular}
\end{adjustbox}
\end{table}

\begin{table}[htbp]
\caption{\textbf{Finite-shot perturbation, exact Weyl upper-bound verification, and regularization taming across the four PJM hardware circuits.}
All entries average 50 independent-marginal zero-noise binomial measurement draws (random seed 2026, re-estimating the variance-normalized PQK bandwidth $\eta$ per draw and omitting joint-basis multi-qubit measurement covariances) from exact statevector expectations at $\epsilon_{\mathrm{num}}=10^{-7}$ unless stated otherwise, reproducing the numbers plotted in Fig.~6 of the Main Text.
Columns report the training window count $N_{\mathrm{train}}$, the minimum eigenvalue $\lambda_{\min}(K_{\mathrm{C}})$ of the matched flat RBF Gram matrix, the exact statevector value $g_{\epsilon,\mathrm{exact}}$, the mean $\pm$ standard deviation of $\hat{g}_\epsilon$ at $N_{\mathrm{shots}}\in\{256,1024,4096,16384\}$ shots per Pauli basis (or per pairwise overlap for QK-RU30), the mean per-draw exact Weyl upper bound $\sqrt{g_\epsilon^2+\|M^{-1/2}\Delta M^{-1/2}\|_\infty}$ at $N_{\mathrm{shots}}=1024$, the mean KRR held-out $R^2$ ($\lambda=10^{-2}$) at $N_{\mathrm{shots}}=1024$ with the exact statevector value in parentheses, and the 1,024-shot relative inflation $\hat{g}_\epsilon/g_{\epsilon,\mathrm{exact}}$ after raising $\epsilon_{\mathrm{num}}$ to $10^{-2}$.
Both exact and $\lambda_{\min}$-form Weyl bounds hold on 100\% of all 1,800 simulated draws across the nine-point shot grid $N_{\mathrm{shots}}\in\{2^7,2^8,2^9,2^{10},2^{11},2^{12},2^{13},2^{14},2^{16}\}$; for PQK-RU19, exact statevector replay yields $R^2_{\mathrm{KRR}}=0.83750$ (rounded to $0.838$} in Table~4 of the Main Text).
\label{tab:shot_scaling_summary}
\centering
\scriptsize
\begin{adjustbox}{max width=\linewidth}
\begin{tabular}{lrccccccccl}
\toprule
Circuit & $N_{\mathrm{train}}$ & $\lambda_{\min}(K_{\mathrm{C}})$ & $g_{\epsilon,\mathrm{exact}}$ & $\hat{g}_\epsilon$ ($256$) & $\hat{g}_\epsilon$ ($1024$) & Weyl UB ($1024$) & $\hat{g}_\epsilon$ ($4096$) & $\hat{g}_\epsilon$ ($16384$) & KRR $R^2_{1024}$ (exact) & Infl. ($\epsilon_{\mathrm{num}}=10^{-2}$) \\
\midrule
PQK-RU12 & 105 & $1.39\times 10^{-4}$ & 20.38 & $27.18 \pm 1.05$ & $22.33 \pm 0.53$ & 22.91 & $20.86 \pm 0.28$ & $20.53 \pm 0.12$ & 0.715 (0.7205) & 1.02$\times$ \\
PQK-RU26 & 105 & $1.39\times 10^{-4}$ & 17.25 & $24.02 \pm 0.82$ & $19.22 \pm 0.40$ & 19.62 & $17.74 \pm 0.18$ & $17.38 \pm 0.11$ & 0.721 (0.7231) & 1.01$\times$ \\
PQK-RU19 & 107 & $1.16\times 10^{-4}$ & 2.475 & $14.24 \pm 0.69$ & $7.44 \pm 0.39$ & 7.62 & $4.07 \pm 0.18$ & $2.81 \pm 0.04$ & 0.830 (0.8375) & 1.06$\times$ \\
QK-RU30 & 30 & $7.36\times 10^{-2}$ & 1.709 & $1.85 \pm 0.05$ & $1.76 \pm 0.03$ & 1.87 & $1.72 \pm 0.02$ & $1.71 \pm 0.01$ & 0.756 (0.7669) & 1.03$\times$ \\
\bottomrule
\end{tabular}
\end{adjustbox}
\end{table}

\clearpage
\section*{\raggedright Supplementary Note 6: Spectral regularization-inversion proof, multi-kernel convex minimization, and controlled synthetic benchmarks}
\addcontentsline{toc}{section}{Supplementary Note 6: Spectral regularization-inversion proof, multi-kernel convex minimization, and controlled synthetic benchmarks}
\refstepcounter{section}
\label{sn:spectral_mkl_synthetic}

\subsection{Spectral bounds for regularized geometric difference and centered alignment}
\label{subsec:spectral_inversion_proof}

Raising the numerical shift $\epsilon_{\mathrm{num}}$ toward the kernel ridge regression (KRR) penalty scale $\lambda=10^{-2}$ systematically drives the regularized geometric difference $g_\epsilon$ into strictly negative rank correlation with both centered regression alignment $A_{\mathrm{reg}}$ ($\rho\in[-0.777,-0.548]$) and held-out test $R^2$ ($\rho\in[-0.769,-0.122]$) across all six electricity-price forecasting (EPF) tasks.
Supplementary Proposition~\ref{prop:spectral_inversion} derives exact finite-$N$ deterministic inequalities linking $g_\epsilon$, $A_{\mathrm{reg}}$, unit-diagonal trace conservation, and the Weyl perturbation bound, and the accompanying Remark mechanistically characterizes the resulting flat-tail regularization-inversion regime.

\begin{proposition}[Spectral sandwich, alignment ceilings, and Weyl monotonicity]
\label{prop:spectral_inversion}
Let $K_{\mathrm{C}},K_{\mathrm{Q}}\in\mathbb{R}^{N\times N}$ ($N\ge 2$) be real symmetric positive-semidefinite (PSD) training Gram matrices, let $\|\cdot\|_\infty$ denote the spectral (operator $2$-) norm, and for any $\epsilon>0$ let $M_\epsilon:=K_{\mathrm{C}}+\epsilon I_N\succ 0$ and $g_\epsilon(K_{\mathrm{C}}\parallel K_{\mathrm{Q}}):=\sqrt{\lambda_{\max}(K_{\mathrm{Q}}^{1/2}M_\epsilon^{-1}K_{\mathrm{Q}}^{1/2})}$.
Write the spectral decomposition $K_{\mathrm{C}}=\sum_{j=1}^N \mu_j \mathbf{v}_j \mathbf{v}_j^{\mathrm T}$ with $\mu_1\ge\mu_2\ge\cdots\ge\mu_N\ge 0$, and fix any split rank $1\le r_{\mathrm{sig}} < N$ partitioning $\mathbb{R}^N$ into the leading subspace $P_{\mathrm{sig}}=\sum_{j=1}^{r_{\mathrm{sig}}} \mathbf{v}_j\mathbf{v}_j^{\mathrm T}$ ($\mu_j\ge\mu_{\mathrm{sig}}:=\mu_{r_{\mathrm{sig}}}>0$) and orthogonal tail subspace $P_\perp=I_N-P_{\mathrm{sig}}=\sum_{j=r_{\mathrm{sig}}+1}^N \mathbf{v}_j\mathbf{v}_j^{\mathrm T}$ ($0\le\mu_j\le\delta:=\mu_{r_{\mathrm{sig}}+1}\le\mu_{\mathrm{sig}}$; if $\mu_{r_{\mathrm{sig}}}=\mu_{r_{\mathrm{sig}}+1}$, any orthogonal eigenbasis choice yields valid bounds).
Define the tail spectral norm $\lambda_\perp(K_{\mathrm{Q}}):=\lambda_{\max}(P_\perp K_{\mathrm{Q}} P_\perp)$, off-signal spectral mass $m_\perp(K_{\mathrm{Q}}):=\operatorname{Tr}(P_\perp K_{\mathrm{Q}})/\operatorname{Tr}(K_{\mathrm{Q}})\in[0,1]$ (for nonzero $K_{\mathrm{Q}}$), and effective rank $r_{\mathrm{eff}}(K_{\mathrm{Q}}):=(\operatorname{Tr}K_{\mathrm{Q}})^2/\|K_{\mathrm{Q}}\|_F^2\in[1,N]$.
For any nonzero centered target matrix $\tilde{Y}=HY\in\mathbb{R}^{N\times d_y}$ ($H=I_N-N^{-1}\mathbf{1}\mathbf{1}^{\mathrm T}$, $K_{Y,c}=\tilde{Y}\tilde{Y}^{\mathrm T}\neq 0$), define the centered target subspace energy $\tilde{\eta}_Y:=\|P_{\mathrm{sig}}\tilde{Y}\|_F^2/\|\tilde{Y}\|_F^2\in[0,1]$, target effective rank $r_Y:=\|\tilde{Y}\|_F^4/\|K_{Y,c}\|_F^2\in[1,\min(N-1,d_y)]$, and centered target block fractions $\alpha_Y:=\|P_{\mathrm{sig}}K_{Y,c}P_{\mathrm{sig}}\|_F/\|K_{Y,c}\|_F\le 1$ and $\beta_Y:=\|P_\perp K_{Y,c}P_\perp\|_F/\|K_{Y,c}\|_F\le\min(1,\sqrt{r_Y}(1-\tilde{\eta}_Y))$.
Then for every numerical shift $\epsilon>0$:
\begin{enumerate}
\item \textbf{Two-sided spectral sandwich and unit-diagonal trace floor.}
For any PSD $K_{\mathrm{C}},K_{\mathrm{Q}}$,
\begin{equation}
  \frac{\operatorname{Tr}(K_{\mathrm{Q}})}{N-r_{\mathrm{sig}}}\,\frac{m_\perp(K_{\mathrm{Q}})}{\delta+\epsilon}
  \;\le\;
  \frac{\lambda_\perp(K_{\mathrm{Q}})}{\delta+\epsilon}
  \;\le\;
  g_\epsilon^2(K_{\mathrm{C}}\parallel K_{\mathrm{Q}})
  \;\le\;
  \frac{\lambda_{\max}(P_{\mathrm{sig}}K_{\mathrm{Q}}P_{\mathrm{sig}})}{\mu_{\mathrm{sig}}+\epsilon}
  +
  \frac{\lambda_\perp(K_{\mathrm{Q}})}{\mu_N+\epsilon},
  \label{eq:supp_spectral_sandwich}
\end{equation}
with $\operatorname{Tr}(K_{\mathrm{Q}})=N$ whenever $\operatorname{diag}(K_{\mathrm{Q}})=\mathbf{1}_N$; trace conservation $\operatorname{Tr}(P_{\mathrm{sig}}K_{\mathrm{Q}})+\operatorname{Tr}(P_\perp K_{\mathrm{Q}})=\operatorname{Tr}(K_{\mathrm{Q}})$ further enforces
\begin{equation}
  m_\perp(K_{\mathrm{Q}})
  \;\ge\;
  \left(1-\sqrt{\frac{r_{\mathrm{sig}}}{r_{\mathrm{eff}}(K_{\mathrm{Q}})}}\right)_+.
  \label{eq:supp_trace_floor}
\end{equation}
In particular, if $P_\perp K_{\mathrm{Q}}P_\perp=0$, then $g_\epsilon^2\le \lambda_{\max}(P_{\mathrm{sig}}K_{\mathrm{Q}}P_{\mathrm{sig}})/(\mu_{\mathrm{sig}}+\epsilon)$ remains bounded independently of $1/\epsilon$, whereas for fixed unit-diagonal $K_{\mathrm{Q}}$ with $\lambda_\perp(K_{\mathrm{Q}})>0$ or $r_{\mathrm{eff}}(K_{\mathrm{Q}})>r_{\mathrm{sig}}$, $g_\epsilon^2\ge\max(\lambda_\perp(K_{\mathrm{Q}}),N(N-r_{\mathrm{sig}})^{-1}(1-\sqrt{r_{\mathrm{sig}}/r_{\mathrm{eff}}(K_{\mathrm{Q}})})_+)/(\delta+\epsilon)$.

\item \textbf{Alignment ceilings and centered concentration bounds.}
For any nonconstant $K_{\mathrm{Q}}$ ($K_{\mathrm{Q},c}=HK_{\mathrm{Q}}H\neq 0$), writing $f_{\mathrm{sig}}:=\|P_{\mathrm{sig}}K_{\mathrm{Q},c}P_{\mathrm{sig}}\|_F/\|K_{\mathrm{Q},c}\|_F$ and $f_\perp:=\|P_\perp K_{\mathrm{Q},c}P_\perp\|_F/\|K_{\mathrm{Q},c}\|_F$ ($f_{\mathrm{sig}}^2+f_\perp^2\le 1$), centered regression alignment satisfies both
\begin{equation}
  A_{\mathrm{reg}}(K_{\mathrm{Q}},Y)
  \;\le\;
  f_{\mathrm{sig}}\alpha_Y + \sqrt{1-f_{\mathrm{sig}}^2}\sqrt{1-\alpha_Y^2}
  \;\le\;
  1
  \label{eq:supp_areg_cos}
\end{equation}
and the Gram-factor cross-block Cauchy--Schwarz bound
\begin{equation}
  A_{\mathrm{reg}}(K_{\mathrm{Q}},Y)
  \;\le\;
  \left(\sqrt{f_{\mathrm{sig}}\alpha_Y}+\sqrt{f_\perp\beta_Y}\right)^2.
  \label{eq:supp_areg_block}
\end{equation}
For unit-diagonal $K_{\mathrm{Q}}$, let $\gamma_1:=(1-\lambda_{\min}(K_{\mathrm{Q}}))_+$ and $\gamma_2:=\|H(K_{\mathrm{Q}}-I_N)H\|_\infty$ (which avoid the uncentered Perron mode along $\mathbf{1}$ that inflates $\|K_{\mathrm{Q}}-I_N\|_\infty$ for nonnegative fidelity kernels).
Whenever $\gamma_1<1$ and $\gamma_2<1$,
\begin{equation}
  g_\epsilon(K_{\mathrm{C}}\parallel K_{\mathrm{Q}})
  \;\ge\;
  \sqrt{\frac{1-\gamma_1}{\mu_N+\epsilon}},
  \qquad
  A_{\mathrm{reg}}(K_{\mathrm{Q}},Y)
  \;\le\;
  \frac{1+\gamma_2}{1-\gamma_2}\sqrt{\frac{r_Y}{N-1}},
  \label{eq:supp_conc_limit}
\end{equation}
with exact equality $g_\epsilon(K_{\mathrm{C}}\parallel I_N)=(\mu_N+\epsilon)^{-1/2}$ and $A_{\mathrm{reg}}(I_N,Y)=\sqrt{r_Y/(N-1)}$ at $K_{\mathrm{Q}}=I_N$ ($\gamma_1=\gamma_2=0$).
In the off-signal-spike limit ($f_{\mathrm{sig}}=0$, $f_\perp=1$), Eq.~\eqref{eq:supp_areg_block} gives $A_{\mathrm{reg}}(K_{\mathrm{Q}},Y)\le\beta_Y\le\min(1,\sqrt{r_Y}(1-\tilde{\eta}_Y))$ (and $\limsup A_{\mathrm{reg}}\le\beta_Y$ as $f_{\mathrm{sig}}\to 0$), which vanishes as $\tilde{\eta}_Y\to 1$, while Eq.~\eqref{eq:supp_spectral_sandwich} yields $g_\epsilon\ge\sqrt{\lambda_\perp(K_{\mathrm{Q}})/(\delta+\epsilon)}$ (exceeding $g_\epsilon(K_{\mathrm{C}}\parallel I_N)$ whenever $\lambda_\perp(K_{\mathrm{Q}})>(\delta+\epsilon)/(\mu_N+\epsilon)$).

\item \textbf{Loewner monotonicity of the relative Weyl perturbation bound.}
For any fixed PSD $K_{\mathrm{C}},K_{\mathrm{Q}}$ ($g_\epsilon>0$), the scaled inverse $(\mu_N+\epsilon)M_\epsilon^{-1}$ is Loewner-nondecreasing in $\epsilon>0$; consequently, $(\mu_N+\epsilon)g_\epsilon^2$ is nondecreasing in $\epsilon$, and for any symmetric perturbation $\Delta=\hat{K}_{\mathrm{Q},+}-K_{\mathrm{Q}}$ the coarse relative Weyl upper bound from Supplementary Proposition~1,
\begin{equation}
  \frac{|\hat{g}_\epsilon^2-g_\epsilon^2|}{g_\epsilon^2}
  \;\le\;
  \frac{\|\Delta\|_\infty}{(\mu_N+\epsilon)\,g_\epsilon^2},
  \label{eq:supp_weyl_rel}
\end{equation}
is nonincreasing in $\epsilon$ (while staying identically $\|\Delta\|_\infty$ at $K_{\mathrm{Q}}=I_N$, where $(\mu_N+\epsilon)g_\epsilon^2\equiv 1$).
In particular, $\mu_N+\epsilon\ge\|\Delta\|_\infty/(\eta_{\mathrm{shot}}g_\epsilon^2)$ is a sufficient condition to cap this coarse relative perturbation bound at $\eta_{\mathrm{shot}}>0$.
\end{enumerate}
\end{proposition}

\begin{proof}
We establish the three parts sequentially.

\emph{Part~1.}
Set $G=M_\epsilon^{-1/2}K_{\mathrm{Q}}M_\epsilon^{-1/2}\succeq 0$, so $g_\epsilon^2=\lambda_{\max}(G)$.
Let $\mathbf{u}\in\operatorname{ran}(P_\perp)$ be a unit eigenvector attaining $\lambda_\perp(K_{\mathrm{Q}})=\mathbf{u}^{\mathrm T}K_{\mathrm{Q}}\mathbf{u}$, and define the unit vector $\mathbf{w}=M_\epsilon^{1/2}\mathbf{u}/\|M_\epsilon^{1/2}\mathbf{u}\|_2\in\operatorname{ran}(P_\perp)$.
Because every eigenvalue of $M_\epsilon$ on $\operatorname{ran}(P_\perp)$ satisfies $\mu_j+\epsilon\le\delta+\epsilon$, we have $\mathbf{u}^{\mathrm T}M_\epsilon\mathbf{u}\le\delta+\epsilon$, so
\begin{equation}
  g_\epsilon^2
  = \lambda_{\max}(G)
  \ge \mathbf{w}^{\mathrm T}G\mathbf{w}
  = \frac{\mathbf{u}^{\mathrm T}K_{\mathrm{Q}}\mathbf{u}}{\mathbf{u}^{\mathrm T}M_\epsilon\mathbf{u}}
  \ge \frac{\lambda_\perp(K_{\mathrm{Q}})}{\delta+\epsilon}.
\end{equation}
Because $P_\perp K_{\mathrm{Q}}P_\perp\succeq 0$ has rank at most $N-r_{\mathrm{sig}}$, its largest eigenvalue is at least the average of its $N-r_{\mathrm{sig}}$ eigenvalues on $\operatorname{ran}(P_\perp)$, yielding $\lambda_\perp(K_{\mathrm{Q}})\ge(N-r_{\mathrm{sig}})^{-1}\operatorname{Tr}(P_\perp K_{\mathrm{Q}})=\operatorname{Tr}(K_{\mathrm{Q}})(N-r_{\mathrm{sig}})^{-1}m_\perp(K_{\mathrm{Q}})$, which proves the lower inequalities in Eq.~\eqref{eq:supp_spectral_sandwich}.

For the upper inequality in Eq.~\eqref{eq:supp_spectral_sandwich}, decompose $K_{\mathrm{Q}}^{1/2}M_\epsilon^{-1/2}=X+W$ with $X=K_{\mathrm{Q}}^{1/2}M_\epsilon^{-1/2}P_{\mathrm{sig}}$ and $W=K_{\mathrm{Q}}^{1/2}M_\epsilon^{-1/2}P_\perp$.
For any unit vector $\mathbf{z}\in\mathbb{R}^N$, write $\mathbf{z}_1=P_{\mathrm{sig}}\mathbf{z}$ and $\mathbf{z}_2=P_\perp\mathbf{z}$, so $\|\mathbf{z}_1\|_2^2+\|\mathbf{z}_2\|_2^2=1$.
Applying the triangle inequality and Cauchy--Schwarz in $\mathbb{R}^2$ gives
\begin{equation}
  \|(X+W)\mathbf{z}\|_2
  \le \|X\|_\infty\|\mathbf{z}_1\|_2 + \|W\|_\infty\|\mathbf{z}_2\|_2
  \le \sqrt{\|X\|_\infty^2+\|W\|_\infty^2}.
\end{equation}
Taking the supremum over $\|\mathbf{z}\|_2=1$ yields $g_\epsilon^2=\|X+W\|_\infty^2\le\|X\|_\infty^2+\|W\|_\infty^2$.
Because $M_\epsilon^{-1/2}$ commutes with $P_{\mathrm{sig}}$ and $P_\perp$ and satisfies $\|M_\epsilon^{-1/2}P_{\mathrm{sig}}\|_\infty\le(\mu_{\mathrm{sig}}+\epsilon)^{-1/2}$ and $\|M_\epsilon^{-1/2}P_\perp\|_\infty\le(\mu_N+\epsilon)^{-1/2}$, submultiplicativity gives $\|X\|_\infty^2=\lambda_{\max}(P_{\mathrm{sig}}M_\epsilon^{-1/2}K_{\mathrm{Q}}M_\epsilon^{-1/2}P_{\mathrm{sig}})\le\lambda_{\max}(P_{\mathrm{sig}}K_{\mathrm{Q}}P_{\mathrm{sig}})/(\mu_{\mathrm{sig}}+\epsilon)$ and $\|W\|_\infty^2\le\lambda_\perp(K_{\mathrm{Q}})/(\mu_N+\epsilon)$, establishing Eq.~\eqref{eq:supp_spectral_sandwich}.

For Eq.~\eqref{eq:supp_trace_floor}, the PSD matrix $P_{\mathrm{sig}}K_{\mathrm{Q}}P_{\mathrm{sig}}$ has at most $r_{\mathrm{sig}}$ nonzero eigenvalues, so Cauchy--Schwarz gives $(\operatorname{Tr}(P_{\mathrm{sig}}K_{\mathrm{Q}}))^2\le r_{\mathrm{sig}}\|P_{\mathrm{sig}}K_{\mathrm{Q}}P_{\mathrm{sig}}\|_F^2\le r_{\mathrm{sig}}\|K_{\mathrm{Q}}\|_F^2=r_{\mathrm{sig}}(\operatorname{Tr}K_{\mathrm{Q}})^2/r_{\mathrm{eff}}(K_{\mathrm{Q}})$.
Taking square roots, dividing by $\operatorname{Tr}(K_{\mathrm{Q}})$, and using trace conservation $m_\perp(K_{\mathrm{Q}})=1-\operatorname{Tr}(P_{\mathrm{sig}}K_{\mathrm{Q}})/\operatorname{Tr}(K_{\mathrm{Q}})$ gives Eq.~\eqref{eq:supp_trace_floor}.

\emph{Part~2.}
Write $A_c=K_{\mathrm{Q},c}\succeq 0$, $B_c=K_{Y,c}\succeq 0$, $P_1=P_{\mathrm{sig}}$, $P_2=P_\perp$, and blocks $A_{ij}=P_i A_c P_j$, $B_{ij}=P_i B_c P_j$.
Orthogonality of $P_1$ and $P_2$ yields the exact Frobenius decomposition
\begin{equation}
  \langle A_c, B_c\rangle_F
  = \langle A_{11}, B_{11}\rangle_F + 2\langle A_{12}, B_{12}\rangle_F + \langle A_{22}, B_{22}\rangle_F,
\end{equation}
together with $\|A_c\|_F^2=\|A_{11}\|_F^2+2\|A_{12}\|_F^2+\|A_{22}\|_F^2$ and $\|B_c\|_F^2=\|B_{11}\|_F^2+2\|B_{12}\|_F^2+\|B_{22}\|_F^2$.
Defining normalized block norms $f_{\mathrm{sig}}=\|A_{11}\|_F/\|A_c\|_F$, $f_{\mathrm{cross}}=\|A_{12}\|_F/\|A_c\|_F$, $f_\perp=\|A_{22}\|_F/\|A_c\|_F$ and $\alpha_Y=\|B_{11}\|_F/\|B_c\|_F$, $\gamma_Y=\|B_{12}\|_F/\|B_c\|_F$, $\beta_Y=\|B_{22}\|_F/\|B_c\|_F$, Cauchy--Schwarz on each term yields $A_{\mathrm{reg}}(K_{\mathrm{Q}},Y)\le f_{\mathrm{sig}}\alpha_Y+2f_{\mathrm{cross}}\gamma_Y+f_\perp\beta_Y$.
Applying Cauchy--Schwarz in $\mathbb{R}^2$ to $(\sqrt{2}f_{\mathrm{cross}},f_\perp)$ and $(\sqrt{2}\gamma_Y,\beta_Y)$ gives
\begin{equation}
  2f_{\mathrm{cross}}\gamma_Y+f_\perp\beta_Y
  \le \sqrt{2f_{\mathrm{cross}}^2+f_\perp^2}\sqrt{2\gamma_Y^2+\beta_Y^2}
  = \sqrt{1-f_{\mathrm{sig}}^2}\sqrt{1-\alpha_Y^2},
\end{equation}
proving Eq.~\eqref{eq:supp_areg_cos}.
To prove Eq.~\eqref{eq:supp_areg_block}, factor $A_c=F^{\mathrm T}F$ with $F=A_c^{1/2}$ and set $U=FP_1$, $V=FP_2$, so $A_{11}=U^{\mathrm T}U$, $A_{22}=V^{\mathrm T}V$, and $A_{12}=U^{\mathrm T}V$.
By the cyclic property of trace and Frobenius Cauchy--Schwarz,
\begin{equation}
  \|A_{12}\|_F^2
  = \operatorname{Tr}(V^{\mathrm T}UU^{\mathrm T}V)
  = \langle UU^{\mathrm T}, VV^{\mathrm T}\rangle_F
  \le \|UU^{\mathrm T}\|_F\|VV^{\mathrm T}\|_F
  = \|A_{11}\|_F\|A_{22}\|_F,
\end{equation}
so $f_{\mathrm{cross}}\le\sqrt{f_{\mathrm{sig}}f_\perp}$, and identically $\gamma_Y\le\sqrt{\alpha_Y\beta_Y}$.
Substituting both into $f_{\mathrm{sig}}\alpha_Y+2f_{\mathrm{cross}}\gamma_Y+f_\perp\beta_Y$ gives Eq.~\eqref{eq:supp_areg_block}, while $\beta_Y=\|P_\perp\tilde{Y}\tilde{Y}^{\mathrm T}P_\perp\|_F/\|K_{Y,c}\|_F\le\min(1,\operatorname{Tr}(P_\perp\tilde{Y}\tilde{Y}^{\mathrm T})/\|K_{Y,c}\|_F)=\min(1,\sqrt{r_Y}(1-\tilde{\eta}_Y))$.

For Eq.~\eqref{eq:supp_conc_limit}, $\lambda_{\min}(K_{\mathrm{Q}})\ge 1-\gamma_1$ implies $K_{\mathrm{Q}}\succeq(1-\gamma_1)I_N$, so $M_\epsilon^{-1/2}K_{\mathrm{Q}}M_\epsilon^{-1/2}\succeq(1-\gamma_1)M_\epsilon^{-1}$ and hence $g_\epsilon^2\ge(1-\gamma_1)/(\mu_N+\epsilon)$.
Moreover, $K_{\mathrm{Q},c}=H+H(K_{\mathrm{Q}}-I_N)H$ with $\|H(K_{\mathrm{Q}}-I_N)H\|_\infty\le\gamma_2<1$ implies that all $N-1$ eigenvalues of $K_{\mathrm{Q},c}$ on $\operatorname{ran}(H)$ lie in $[1-\gamma_2,1+\gamma_2]$.
Consequently $\lambda_{\max}(K_{\mathrm{Q},c})\le 1+\gamma_2$ and $\|K_{\mathrm{Q},c}\|_F\ge(1-\gamma_2)\sqrt{N-1}$, giving
\begin{equation}
  A_{\mathrm{reg}}(K_{\mathrm{Q}},Y)
  = \frac{\langle K_{\mathrm{Q},c},K_{Y,c}\rangle_F}{\|K_{\mathrm{Q},c}\|_F\|K_{Y,c}\|_F}
  \le \frac{(1+\gamma_2)\operatorname{Tr}(K_{Y,c})}{(1-\gamma_2)\sqrt{N-1}\,\|K_{Y,c}\|_F}
  = \frac{1+\gamma_2}{1-\gamma_2}\sqrt{\frac{r_Y}{N-1}},
\end{equation}
with exact equality $A_{\mathrm{reg}}(I_N,Y)=\sqrt{r_Y/(N-1)}$ and $g_\epsilon(K_{\mathrm{C}}\parallel I_N)=(\mu_N+\epsilon)^{-1/2}$ when $\gamma_1=\gamma_2=0$.

\emph{Part~3.}
For each eigenmode $\mu_j\ge\mu_N$ of $K_{\mathrm{C}}$, $\frac{d}{d\epsilon}\frac{\mu_N+\epsilon}{\mu_j+\epsilon}=\frac{\mu_j-\mu_N}{(\mu_j+\epsilon)^2}\ge 0$, so $(\mu_N+\epsilon)M_\epsilon^{-1}$ is Loewner-nondecreasing in $\epsilon>0$.
Pre- and post-multiplying by $K_{\mathrm{Q}}^{1/2}$ shows that $(\mu_N+\epsilon)K_{\mathrm{Q}}^{1/2}M_\epsilon^{-1}K_{\mathrm{Q}}^{1/2}$ is Loewner-nondecreasing, so its largest eigenvalue $(\mu_N+\epsilon)g_\epsilon^2$ is nondecreasing in $\epsilon$.
Dividing Supplementary Proposition~1 by $g_\epsilon^2$ yields Eq.~\eqref{eq:supp_weyl_rel}, whose right-hand side is therefore nonincreasing in $\epsilon$.
\end{proof}

\paragraph{Remark (Flat-tail regularization-inversion mechanism and shot-noise tradeoff).}
Whenever the spectral split is chosen so that $\epsilon\ge\delta$ (for example, choosing $r_{\mathrm{sig}}=\#\{j:\mu_j\ge\epsilon\}$ whenever $\mu_1\ge\epsilon>\mu_N$, ensuring $1\le r_{\mathrm{sig}}<N$), every tail weight $(\mu_j+\epsilon)^{-1}$ on $\operatorname{ran}(P_\perp)$ lies within a factor of two in $[(2\epsilon)^{-1},\epsilon^{-1}]$, sharpening Eq.~\eqref{eq:supp_spectral_sandwich} to
\begin{equation}
  \frac{\lambda_\perp(K_{\mathrm{Q}})}{2\epsilon}
  \;\le\;
  \frac{\lambda_\perp(K_{\mathrm{Q}})}{\delta+\epsilon}
  \;\le\;
  g_\epsilon^2(K_{\mathrm{C}}\parallel K_{\mathrm{Q}})
  \;\le\;
  \frac{\lambda_{\max}(P_{\mathrm{sig}}K_{\mathrm{Q}}P_{\mathrm{sig}})}{\mu_{\mathrm{sig}}+\epsilon}
  +
  \frac{2\lambda_\perp(K_{\mathrm{Q}})}{\delta+\epsilon}.
  \label{eq:supp_flat_tail}
\end{equation}
Thus, whenever the tail term dominates the signal term, $g_\epsilon^2$ tracks $\lambda_\perp(K_{\mathrm{Q}})/\epsilon$ up to a factor of two.
In a library containing smooth signal-aligned kernels, exponentially concentrated kernels ($K_{\mathrm{Q}}\approx I_N$~\cite{SI-Thanasilp2024}, where $\gamma_1,\gamma_2\ll 1$), and off-signal-spike kernels ($\lambda_\perp>1$, $f_{\mathrm{sig}}\ll 1$), raising $\epsilon$ into the tail scale (or replacing $K_{\mathrm{C}}$ by a better-conditioned rougher classical mixture whose spectral floor $\mu_N$ rises orders of magnitude above $10^{-7}$) reduces the relative Weyl bound in Eq.~\eqref{eq:supp_weyl_rel} (under independent entrywise fidelity sampling errors of order $N_{\mathrm{shots}}^{-1/2}$, spectral-norm error scales as $\|\Delta\|_\infty=O(\sqrt{N/N_{\mathrm{shots}}})$, giving a sufficient shot scaling $N_{\mathrm{shots}}\gtrsim N/((\mu_N+\epsilon)^2\eta_{\mathrm{shot}}^2 g_\epsilon^4)$, while row-correlated PQK perturbations heuristically scale with $\lambda_{\max}(K_{\mathrm{Q}})N_{\mathrm{shots}}^{-1/2}$ and PSD clipping adds at most a factor of $2$) while favoring concentrated and off-signal-spike kernels that incur low $A_{\mathrm{reg}}$ on smooth classical-subspace targets ($\tilde{\eta}_Y\approx 1$).
While Supplementary Proposition~\ref{prop:spectral_inversion} establishes exact deterministic bounds for each kernel, the resulting negative Spearman rank correlation across a feature-map library is an empirical consequence of the library's distribution across these three regimes, which we verify across all six tasks below.

\subsection{Certified multi-kernel convex reference minimization and classical dictionary}
\label{subsec:mkl_sdp_methods}

Following the broader classical-reference search of Ref.~\cite{SI-Huang2021} (noting that Ref.~\cite{SI-Huang2021} analyzes a $\lambda$-regularized operator $\sqrt{K_{\mathrm{Q}}}\sqrt{K_{\mathrm{C}}}(K_{\mathrm{C}}+\lambda I)^{-2}\sqrt{K_{\mathrm{C}}}\sqrt{K_{\mathrm{Q}}}$ alongside a training-error condition in place of $M_\epsilon^{-1}$), we minimize the squared regularized geometric difference over the convex hull of a $D$-kernel classical dictionary $\{K_b\}_{b=1}^D\subset\mathbb{S}_+^N$ ($D=20$):
\begin{equation}
  g_{\epsilon,\mathrm{MKL}}^2(K_{\mathrm{Q}})
  = \min_{\boldsymbol{\omega}\in\Delta_D,\; t\ge 0}\; t
  \qquad\text{subject to}\qquad
  K_{\mathrm{Q}} \preceq t\!\left(\sum_{b=1}^D \omega_b K_b + \epsilon I_N\right),
  \label{eq:supp_mkl_primal}
\end{equation}
where $\Delta_D=\{\boldsymbol{\omega}\in\mathbb{R}_+^D : \sum_{b=1}^D \omega_b=1\}$ is the unit simplex.
Writing $K_{\mathrm{C}}(\boldsymbol{\omega})=\sum_{b=1}^D \omega_b K_b$ and $M(\boldsymbol{\omega})=K_{\mathrm{C}}(\boldsymbol{\omega})+\epsilon I_N\succ 0$, Eq.~\eqref{eq:supp_mkl_primal} is equivalent to minimizing the convex spectral function $f(\boldsymbol{\omega})=\lambda_{\max}(K_{\mathrm{Q}}^{1/2}M(\boldsymbol{\omega})^{-1}K_{\mathrm{Q}}^{1/2})=\max_{\mathbf{v}\neq 0}(\mathbf{v}^{\mathrm T}K_{\mathrm{Q}}\mathbf{v})/(\mathbf{v}^{\mathrm T}M(\boldsymbol{\omega})\mathbf{v})$ over $\Delta_D$; at any maximizer $\mathbf{u}$ solving $K_{\mathrm{Q}}\mathbf{u}=\lambda_{\max}M(\boldsymbol{\omega})\mathbf{u}$ with $\mathbf{u}^{\mathrm T}M(\boldsymbol{\omega})\mathbf{u}=1$, the vector $\mathbf{g}\in\partial f(\boldsymbol{\omega})$ with entries
\begin{equation}
  g_b = -\lambda_{\max}\,\mathbf{u}^{\mathrm T}K_b \mathbf{u},
  \qquad b=1,\ldots,D,
  \label{eq:supp_mkl_subgrad}
\end{equation}
is an exact convex subgradient of $f$ at $\boldsymbol{\omega}$.

For the unconstrained simplex problem (nonzero $K_{\mathrm{Q}}$), introducing the homogeneous change of variables $\tilde{\boldsymbol{\omega}}=t\boldsymbol{\omega}\in\mathbb{R}_+^D$ ($t=\mathbf{1}^{\mathrm T}\tilde{\boldsymbol{\omega}}>0$) transforms Eq.~\eqref{eq:supp_mkl_primal} into an exact linear semidefinite program (SDP):
\begin{equation}
  g_{\epsilon,\mathrm{MKL}}^2(K_{\mathrm{Q}})
  = \min_{\tilde{\boldsymbol{\omega}}\in\mathbb{R}_+^D}\;\sum_{b=1}^D \tilde{\omega}_b
  \qquad\text{subject to}\qquad
  \sum_{b=1}^D \tilde{\omega}_b(K_b+\epsilon I_N)\succeq K_{\mathrm{Q}},
  \label{eq:supp_mkl_lmi}
\end{equation}
whose Lagrangian dual SDP over $Z\in\mathbb{S}_+^N$ is
\begin{equation}
  \max_{Z\succeq 0}\;\langle Z,K_{\mathrm{Q}}\rangle
  \qquad\text{subject to}\qquad
  \langle Z, K_b+\epsilon I_N\rangle \le 1,\qquad b=1,\ldots,D.
  \label{eq:supp_mkl_dual}
\end{equation}
Strict Slater feasibility holds for both primal and dual (setting $\tilde{\boldsymbol{\omega}}=c_1\mathbf{1}$ with $c_1>\lambda_{\max}(K_{\mathrm{Q}})/(D\epsilon)$ gives $\sum_b\tilde{\omega}_b(K_b+\epsilon I_N)\succ K_{\mathrm{Q}}$, and $Z=c_2 I_N\succ 0$ with $c_2<1/(N(1+\epsilon))$ satisfies $\langle Z,K_b+\epsilon I_N\rangle<1$), guaranteeing zero duality gap.
We solve Eq.~\eqref{eq:supp_mkl_lmi} to certified $10^{-5}$-optimality without external SDP dependencies using a cutting-plane algorithm coupling the HiGHS linear programming solver with symmetric generalized eigensolves (\texttt{scipy.linalg.eigh} with symmetric $M^{-1/2}$ fallback when needed at $\epsilon=10^{-7}$, where the observed maximum dictionary-vertex condition number across all six tasks reaches $2.75\times 10^9$ at $\epsilon=10^{-7}$ and $2.75\times 10^4$ at $\epsilon=10^{-2}$, remaining sufficient for the $10^{-5}$ gap target as confirmed directly by the dual residuals below).
Initializing at $\boldsymbol{\omega}^{(1)}=D^{-1}\mathbf{1}$, at iteration $k$ we compute the leading generalized eigenpair $(\lambda_k, \mathbf{u}_k)$ of $K_{\mathrm{Q}}\mathbf{u}_k=\lambda_k M(\boldsymbol{\omega}^{(k)})\mathbf{u}_k$ with $\mathbf{u}_k^{\mathrm T}M(\boldsymbol{\omega}^{(k)})\mathbf{u}_k=1$, update the feasible upper bound $t_{\mathrm{UB}}=\min_{j\le k}\lambda_j$, append the linear matrix-inequality (LMI) cut $\sum_{b=1}^D \tilde{\omega}_b\,\mathbf{u}_k^{\mathrm T}(K_b+\epsilon I_N)\mathbf{u}_k\ge \mathbf{u}_k^{\mathrm T}K_{\mathrm{Q}}\mathbf{u}_k$, solve the master linear program for its global lower bound $t_{\mathrm{LB}}=\mathbf{1}^{\mathrm T}\tilde{\boldsymbol{\omega}}^{(k+1)}$ and dual multipliers $\alpha_j^*\ge 0$, and normalize $\boldsymbol{\omega}^{(k+1)}=\tilde{\boldsymbol{\omega}}^{(k+1)}/\mathbf{1}^{\mathrm T}\tilde{\boldsymbol{\omega}}^{(k+1)}$.
Because the rank-sum matrix $Z=\sum_{j=1}^k \alpha_j^* \mathbf{u}_j \mathbf{u}_j^{\mathrm T}\succeq 0$ is PSD by construction and satisfies $\langle Z,K_{\mathrm{Q}}\rangle=t_{\mathrm{LB}}$, the HiGHS LP dual constructs an explicit certified dual SDP solution at termination, whose dual inequality residual $\max_b(\langle Z,K_b+\epsilon I_N\rangle-1)_+$ we verify directly alongside stopping at $(t_{\mathrm{UB}}-t_{\mathrm{LB}})/t_{\mathrm{UB}}\le 10^{-5}$.

To evaluate a training-error-constrained variant analogous to the training-error condition of Ref.~\cite{SI-Huang2021}, we additionally solve the convex Kelley cutting-plane program in $(\boldsymbol{\omega}\in\Delta_D,t)$ combining objective cuts from Eq.~\eqref{eq:supp_mkl_subgrad} with the convex KRR regularized training-loss constraint
\begin{equation}
  J_\lambda(\boldsymbol{\omega})
  := \frac{\lambda}{Nd_y}\operatorname{Tr}\!\left[Y^{\mathrm T}\!\left(K_{\mathrm{C}}(\boldsymbol{\omega})+\lambda I_N\right)^{-1}Y\right]
  \le \tau_{\mathrm{tr}},
  \qquad
  \frac{\partial J_\lambda(\boldsymbol{\omega})}{\partial \omega_b}
  = -\frac{\lambda}{Nd_y}\operatorname{Tr}\!\left(R(\boldsymbol{\omega})^{\mathrm T}K_b R(\boldsymbol{\omega})\right),
  \label{eq:supp_mkl_tr_con}
\end{equation}
where $R(\boldsymbol{\omega})=(K_{\mathrm{C}}(\boldsymbol{\omega})+\lambda I_N)^{-1}Y$ and $\lambda=10^{-2}$.
Here $J_\lambda(\boldsymbol{\omega})=\mathrm{MSE}_{\mathrm{tr}}(\boldsymbol{\omega})+(\lambda/(Nd_y))\|f_{\mathrm{KRR}}\|_{\mathcal{H}_{\boldsymbol{\omega}}}^2$ is the exact optimal KRR objective and upper-bounds training mean squared error ($\mathrm{MSE}_{\mathrm{tr}}(\boldsymbol{\omega})\le J_\lambda(\boldsymbol{\omega})$ because $\lambda^2/(\mu_j+\lambda)^2\le\lambda/(\mu_j+\lambda)$ on every eigenmode, with equality on null modes).
Its global lower bound $t_{\mathrm{LB}}$ is certified by valid convex outer-approximation cuts on $f(\boldsymbol{\omega})$ and $J_\lambda(\boldsymbol{\omega})$, with termination at $(t_{\mathrm{UB}}-t_{\mathrm{LB}})/t_{\mathrm{UB}}\le 10^{-5}$ (and feasible primal iterates enforced via convex line-segment bisection toward a strictly feasible anchor).
We set $\tau_{\mathrm{tr}}=1.10\,\min_b J_\lambda(K_b)$ (strictly feasible and tight enough to bind on every task), and also verify that the unconstrained MKL optimum satisfies $J_\lambda(\boldsymbol{\omega}^*)\le J_\lambda(K_{\mathrm{fix}})$ on all $2{,}290/2{,}290$ configurations across the five 24-hour markets and on $336/458$ configurations on PJM $w=96$.

On every task and representation $(m_{\mathrm{enc}}, n)$ (with matched input dimension $d_{\mathrm{C}}=n$ for flat and $d_{\mathrm{C}}=wn$ for time-aware, base bandwidth $\gamma_0=1/d_{\mathrm{C}}$, and uncompressed flat window dimension $d_{\mathrm{raw}}=3w$, $\gamma_{\mathrm{full}}=1/d_{\mathrm{raw}}$), the classical dictionary comprises $D=20$ symmetric PSD kernels, all normalized to exact unit diagonal ($\operatorname{diag}(K_b)=\mathbf{1}_N$, $\operatorname{Tr}(K_b)=N$) so every convex combination $K_{\mathrm{C}}(\boldsymbol{\omega})$ shares the exact trace-$N$ normalization of RBF, QK, and PQK Gram matrices:
(i) seven matched RBF kernels with $\gamma=\kappa\gamma_0$, $\kappa\in\{1/8,1/4,1/2,1,2,4,8\}$;
(ii) one matched $\ell_1$ Laplacian kernel $\exp(-\gamma_0\|\mathbf{x}-\mathbf{x}'\|_1)$ and two matched Euclidean Mat\'ern-$1/2$ kernels $\exp(-\|\mathbf{x}-\mathbf{x}'\|_2/\ell_{\mathrm{M}})$ with $\ell_{\mathrm{M}}\in\{\sqrt{d_{\mathrm{C}}/2},\sqrt{2d_{\mathrm{C}}}\}$;
(iii) three matched Mat\'ern-$3/2$ kernels $(1+\sqrt{3}\|\mathbf{x}-\mathbf{x}'\|_2/\ell_{\mathrm{M}})\exp(-\sqrt{3}\|\mathbf{x}-\mathbf{x}'\|_2/\ell_{\mathrm{M}})$ with $\ell_{\mathrm{M}}\in\{\sqrt{d_{\mathrm{C}}/2},\sqrt{d_{\mathrm{C}}},\sqrt{2d_{\mathrm{C}}}\}$;
(iv) three matched unit-diagonal-normalized polynomial kernels $\Lambda_{p_{\mathrm{deg}}}^{-1/2}(\gamma_0\mathbf{x}^{\mathrm T}\mathbf{x}'+1)^{p_{\mathrm{deg}}} \Lambda_{p_{\mathrm{deg}}}^{-1/2}$ of degrees $p_{\mathrm{deg}}\in\{1,2,3\}$ (including the affine linear kernel at $p_{\mathrm{deg}}=1$); and
(v) four uncompressed full-window kernels comprising three full-window RBF kernels ($\gamma\in\{0.5,1,2\}\gamma_{\mathrm{full}}$) and one unit-diagonal-normalized full-window affine linear kernel.

\subsection{Empirical verification across six electricity-market tasks and controlled synthetic benchmarks}
\label{subsec:spectral_mkl_empirical}

We verified the spectral inequalities in Supplementary Proposition~\ref{prop:spectral_inversion} and solved the certified $10^{-5}$-optimal 20-kernel MKL semidefinite programs (unconstrained and training-loss-constrained) at $\epsilon_{\mathrm{num}}\in\{10^{-7},10^{-2}\}$ across six EPF tasks covering all five 24-hour markets plus PJM $w=96$ (12 of 20 market--look-back--regressor comparisons selected within local compute budget; the independent local re-simulation reproduced archived KRR--$g_\epsilon$ correlations at $\epsilon_{\mathrm{num}}=10^{-7}$ exactly and matched SVR and alignment correlations within $1.9\times 10^{-5}$).
We also evaluated controlled synthetic benchmarks on the PJM $w=24$ input windows, with full numerical summaries archived in the project repository~\cite{SI-araujo2026prescreen}.
Across all six electricity-market tasks ($2{,}748$ distinct active kernels evaluated at both $\epsilon_{\mathrm{num}}=10^{-7}$ and $10^{-2}$, giving $5{,}496$ bound evaluations covering the three sandwich inequalities in Eq.~\eqref{eq:supp_spectral_sandwich}, the trace floor in Eq.~\eqref{eq:supp_trace_floor}, the Gram-factor alignment bound in Eq.~\eqref{eq:supp_areg_block}, and the $\beta_Y$ tail-energy bound, plus Eq.~\eqref{eq:supp_areg_cos} verified separately across all $2{,}748$ kernels), every bound holds with zero numerical violations ($0/5{,}496$; Supplementary Table~\ref{tab:supp_spectral_verification}).
At $\epsilon_{\mathrm{num}}=10^{-2}$ with the $\tau_{\mathrm{spec}}=0.1$ split (where $\delta=\mu_{r_{\mathrm{sig}}+1}\in[0.090,0.100]$), the spectral sandwich is moderately tight across all six tasks: median $g_{10^{-2}}/g_{\mathrm{lb,tail}}\in[2.10,2.41]$ and median $g_{\mathrm{ub,split}}/g_{10^{-2}}\in[1.95,2.22]$ (10th percentile $1.06\text{--}1.16$ on tail-dominated maps), while at $\epsilon_{\mathrm{num}}=10^{-7}$ the wide eigenvalue gap $(\delta+\epsilon)/(\mu_N+\epsilon)$ loosens the sandwich as expected.
Because $\delta\approx 0.1>\epsilon=10^{-2}$ at the $\tau_{\mathrm{spec}}=0.1$ split, we also evaluated the matched flat-tail split $r_{\mathrm{sig}}=\#\{j:\mu_j\ge 10^{-2}\}$ (where $\delta<10^{-2}=\epsilon$ holds strictly on every task and Eq.~\eqref{eq:supp_flat_tail} applies verbatim): centered target subspace energy $\tilde{\eta}_Y$ rises from $0.509\text{--}0.913$ (flat $n=8$) and $0.906\text{--}0.989$ (time-aware $n=8$) at $\tau_{\mathrm{spec}}=0.1$ to $0.656\text{--}0.970$ (flat $n=8$) and $0.975\text{--}0.999$ (time-aware $n=8$) at $\tau_{\mathrm{spec}}=10^{-2}$.
Notably, negative flat-QK correlation spans $\rho_{\mathrm{fQK}}\in[-0.921,-0.697]$ across all six tasks and persists at $[-0.886,-0.697]$ on NP, DE, and PJM $w=96$ where flat $\tilde{\eta}_Y$ at $\tau_{\mathrm{spec}}=0.1$ is moderate ($0.509\text{--}0.664$), consistent with both the higher $\tilde{\eta}_Y$ captured below $0.1$ ($0.656\text{--}0.829$ at $\tau_{\mathrm{spec}}=10^{-2}$) and the empirical library geometry.
Across every task, $g_{10^{-2}}$ correlates strongly with the off-signal tail spectral norm $\lambda_\perp(K_{\mathrm Q})$ at the $\tau_{\mathrm{spec}}=0.1$ decomposition ($\rho\in[+0.833,+0.882]$) and anti-correlates with $A_{\mathrm{reg}}$ ($\rho\in[-0.777,-0.548]$).
Comparing each width separately, all $122$ time-aware fidelity configurations per task exhibit severe exponential concentration ($r_{\mathrm{eff}}$ median $300.2/303$ at $w=24$ and $229.4/231$ at $w=96$): on representative PJM $w=24$ circuits ($L=2$: RU1-T, RU6-T, RU10-T, and RU19-T), the uncentered Perron mode inflates $\|K_{\mathrm{Q}}-I_N\|_\infty$ to $1.20\text{--}6.30$ ($n=8$) and $0.08\text{--}2.42$ ($n=12$), whereas the centered concentration parameters in Eq.~\eqref{eq:supp_conc_limit} remain strictly below $1$ at $n=12$ so both concentration bounds apply ($\gamma_1\in[0.05,0.45]$ and $\gamma_2\in[0.05,0.51]$; at $n=8$, $\gamma_1\in[0.17,0.64]<1$ while $\gamma_2\in[0.17,1.15]$ can exceed $1$ so the $\gamma_2<1$ alignment ceiling need not apply uniformly), and per-width time-aware QK medians match the closed-form $K_{\mathrm{Q}}=I_N$ predictions within $0.00\%\text{--}0.74\%$ across all 12 task--width pairs (within $0.00\%\text{--}0.26\%$ at $n=12$), while time-aware PQK maps generate off-signal spikes ($g_{10^{-2}}$ median $11.41\text{--}15.31$) with lower alignment ($0.069\text{--}0.110$).

Across all six tasks and both shifts $\epsilon_{\mathrm{num}}\in\{10^{-7},10^{-2}\}$, we evaluated $5{,}496$ unconstrained linear-matrix-inequality (LMI) solves and $5{,}496$ training-loss-constrained evaluations ($1{,}790$ binding problems solved via constrained Kelley cutting planes and $3{,}706$ non-binding evaluations where the unconstrained LMI optimum already satisfied $J_\lambda(\boldsymbol{\omega}^*)\le\tau_{\mathrm{tr}}$, certifying global optimality for the constrained program as well; maximum realized training-loss excess across archived runs $\le 1.00\times 10^{-7}$).
Every solve converged to certified relative primal-dual gap $\le 1.00\times 10^{-5}$ within $9\text{--}12$ median iterations for unconstrained LMI solves (maximum $112$) and $9\text{--}13$ median iterations for constrained evaluations (including DE $w=24$ at $13$, maximum $74$; Supplementary Table~\ref{tab:supp_mkl_sdp}); for all $5{,}496$ unconstrained LMI solves, the explicit rank-sum dual PSD certificate $Z\succeq 0$ additionally attained dual inequality residual $\max_b(\langle Z,K_b+\epsilon I_N\rangle-1)_+\le 1.45\times 10^{-12}$, while binding constrained Kelley lower bounds are certified by valid convex outer cuts.
Optimal convex mixtures weight rougher generalizing classical kernels (short-scale Euclidean Mat\'ern-$1/2$, sharp matched RBF at $\kappa=8$, and $\ell_1$ Laplacian), shrinking $g_\epsilon$ by $8\text{--}17\times$ at $\epsilon_{\mathrm{num}}=10^{-7}$ and $3.7\text{--}4.7\times$ at $\epsilon_{\mathrm{num}}=10^{-2}$.
On flat $n=8$, the short-scale Mat\'ern-$1/2$ vertex reaches $\lambda_{\min}\in[0.015,0.095]$, and the actual optimized MKL mixtures $K_{\mathrm C}(\boldsymbol{\omega}^*)$ lift the median minimum eigenvalue from $6.3\times 10^{-10}\text{--}3.5\times 10^{-6}$ (fixed RBF) up to $0.0043\text{--}0.0209$ at $\epsilon_{\mathrm{num}}=10^{-7}$ and $0.0040\text{--}0.0196$ at $\epsilon_{\mathrm{num}}=10^{-2}$ (exceeding $10^{-7}$ by more than four orders of magnitude).
This improved classical conditioning makes $\epsilon_{\mathrm{num}}=10^{-7}$ negligible compared with $\lambda_{\min}(K_{\mathrm C}(\boldsymbol{\omega}^*))$ and keeps the classical tail inverse bounded at both shifts, empirically producing similar negative test-$R^2$ correlations across both shifts (note that this mechanism reflects an elevated classical spectral floor $\lambda_{\min}(K_{\mathrm C}(\boldsymbol{\omega}^*))\gg 10^{-7}$, distinct from the fixed-reference $\delta\le\epsilon$ flat-tail condition in Eq.~\eqref{eq:supp_flat_tail}).
Consequently, $g_{\epsilon,\mathrm{MKL}}$ becomes strictly negatively correlated with test $R^2$ in all 12 of 12 comparisons at both shifts (spanning five markets with BE/FR coupled at $r=0.9989$ plus PJM $w=96$, across two regressors sharing Gram matrices; median $\rho=-0.654$ at $10^{-7}$ and $-0.648$ at $10^{-2}$; $0/12$ winners retained; $7/552=1.3\%$ top-decile retention), and enforcing the active training-loss bound $\tau_{\mathrm{tr}}=1.10\min_b J_\lambda(K_b)$ (binding on $54\text{--}457$ of 458 kernels per task) produces nearly identical anti-correlation (median $\rho=-0.666$ at $10^{-7}$ and $-0.670$ at $10^{-2}$; $0/12$ winners; $8/552=1.4\%$ and $7/552=1.3\%$ top-decile retention).

Finally, Supplementary Table~\ref{tab:supp_synthetic_controls} details the controlled synthetic benchmarks sharing the exact PJM $w=24$ input windows ($303$ training, $27$ validation, and $77$ test origins) and all $458$ distinct active quantum kernels.
These benchmarks are constructed specifically to isolate how target-subspace alignment controls the sign of $g_\epsilon$, not to claim practical screening utility: each quantum positive control draws its target inductively from the top six generalized eigenvectors of $(K_{\mathrm{Q}^\star,\mathrm{tr}}, K_{\mathrm{C},\mathrm{tr}}+10^{-3}I)$ using the matched flat $n=8$ RBF reference $K_{\mathrm{C},\mathrm{tr}}$ (on which the generating kernel QK-RU6 or PQK-RU11 empirically attains the highest held-out test $R^2$, although neither generator is rank \#1 in $g_\epsilon$: QK-RU6 ranks \#51/212 in $g_{10^{-7}}$ and \#21/212 in $g_{10^{-2}}$, while PQK-RU11 ranks \#10/212 and \#7/212; paired noise sweeps at $\mathrm{SNR}\in\{10,3\}$ reuse the same base RNG draw scaled by $\mathrm{SNR}^{-1/2}$).
The inductive classical-subspace control $Y_{\mathrm{sig}}$ ($\tilde{\eta}_Y=0.950$) reproduces real PJM behavior ($\tilde{\eta}_Y=0.909$): matched flat-$n=8$ classical RBF achieves strong held-out accuracy ($R^2=0.913$ SVR, $0.891$ KRR), and every geometric diagnostic ($g_{10^{-7}}$, $g_{10^{-2}}$, $g_{10^{-7},\mathrm{MKL}}$, $g_{10^{-2},\mathrm{MKL}}$) anti-correlates strongly with test $R^2$ ($\rho\in[-0.883,-0.612]$ on \texttt{flat\_212} SVR, $0/22$ top-decile retention) while $A_{\mathrm{reg}}$ reaches $\rho=+0.943$ ($22/22$ top-decile, winner retained).
Conversely, on the quantum tail-subspace positive controls ($Y_{\mathrm Q}^{\mathrm{IQP}}$ from flat QK-RU6, $n=8$, $L=2$, $\tilde{\eta}_Y=0.320$ at $\mathrm{SNR}=10$; $Y_{\mathrm Q}^{\mathrm{PQK}}$ from flat PQK-RU11, $n=8$, $L=1$, $\tilde{\eta}_Y=0.182$ at $\mathrm{SNR}=10$), matched flat-$n=8$ classical RBF collapses to $-0.795\text{ to }-0.058$ (and uncompressed full-window RBF to $-1.354\text{ to }-0.072$) while quantum kernels achieve $R^2=0.990\text{--}1.000$ (noiseless), $0.819\text{--}0.882$ ($\mathrm{SNR}=10$), and $0.494\text{--}0.693$ ($\mathrm{SNR}=3$).
Within the matched flat encoding library (\texttt{flat\_212}), every geometric diagnostic ($g_{10^{-7}}$, $g_{10^{-2}}$, $g_{10^{-7},\mathrm{MKL}}$, and $g_{10^{-2},\mathrm{MKL}}$) flips strictly positive across all six quantum positive-control settings and both regressors, retaining the generating test winner in the top-25\% shortlist and recovering the generator's test $R^2$ under validation selection in every case.
When all $246$ unrelated concentrated time-aware kernels are pooled into the library (\texttt{all\_458}), default $g_{10^{-7}}$ still flips strictly positive across all 12 quantum control--regressor combinations ($\rho\in[+0.176,+0.433]$, $19\text{--}45/46$ top-decile, $100\%$ winner retention), whereas $g_{10^{-2}}$ and $g_{10^{-7},\mathrm{MKL}}$ turn negative in 11 of 12 combinations and $g_{10^{-2},\mathrm{MKL}}$ turns negative in all 12 of 12 (sitting near zero at $+0.073$, $+0.004$, and $-0.007$ on Q-IQP $\mathrm{SNR}=3$ KRR) because unrelated concentrated time-aware maps carry large tail separation without aligning to the flat-$n=8$ target subspace (and note that winner retention can remain positive even when rank correlation is negative whenever the generator itself sits above the 75th percentile).

\begin{table}[htbp]
\centering
\caption{\textbf{Six-task empirical verification of Supplementary Proposition~\ref{prop:spectral_inversion} confirms zero bound violations, moderate $\epsilon=10^{-2}$ sandwich tightness, and per-width concentration-limit agreement.}
Across all six electricity-market tasks ($458$ distinct active kernels per task, evaluated at $\epsilon_{\mathrm{num}}\in\{10^{-7},10^{-2}\}$ for $5{,}496$ bound evaluations total), every inequality in Eqs.~\eqref{eq:supp_spectral_sandwich}, \eqref{eq:supp_trace_floor}, and \eqref{eq:supp_areg_block} (plus Eq.~\eqref{eq:supp_areg_cos} across all $2{,}748$ kernels) holds with zero violations ($0/5{,}496$).
Centered target subspace energy $\tilde{\eta}_Y$ is reported for flat $n=8$ / time-aware $n=8$ at both $\tau_{\mathrm{spec}}=0.1$} ($r_{\mathrm{sig}}$ listed) and the matched flat-tail split $\tau_{\mathrm{spec}}=10^{-2}$ (where $\delta<10^{-2}=\epsilon$ holds strictly); exact identity-limit predictions $(g_{10^{-2}}(I_N),A_{\mathrm{reg}}(I_N,Y))$ and observed time-aware QK medians are compared per width at $n=12$ (matching within $0.00\%\text{--}0.26\%$; $n=8$ matches within $0.03\%\text{--}0.74\%$; $r_{\mathrm{eff}}$ median $300.2/303$ at $w=24$ and $229.4/231$ at $w=96$).
\label{tab:supp_spectral_verification}
\scriptsize
\setlength{\tabcolsep}{3.0pt}
\begin{adjustbox}{max width=\linewidth}
\begin{tabular}{lcccccccccc}
\toprule
Task ($N$) & $r_{\mathrm{sig}}$ (f8/t8) & $\tilde{\eta}_Y$ ($\tau_{\mathrm{spec}}=0.1$) & $\tilde{\eta}_Y$ ($\tau_{\mathrm{spec}}=10^{-2}$) & $\rho(g_{10^{-2}},A_{\mathrm{reg}})$ & $\rho_{\mathrm{fQK}}$ & \shortstack{$\rho(g_{10^{-2}},\lambda_\perp)$\\($\tau_{\mathrm{spec}}=0.1$)} & Pred.\ $K_{\mathrm Q}=I_N$ ($n=12$) & Obs.\ tQK med.\ ($n=12$) & tPQK med.\ ($A_{\mathrm{reg}}$) & Viol. \\
\midrule
PJM $w=24$ (303) & 65 / 112 & 0.909 / 0.962 & 0.970 / 0.997 & $-0.777$ & $-0.921$ & $+0.852$ & $(9.77,\,0.13739)$ & $(9.78,\,0.13758)$ & $15.31\,(0.088)$ & 0/916 \\
NP $w=24$ (303)  & 40 / 110 & 0.590 / 0.946 & 0.803 / 0.994 & $-0.613$ & $-0.780$ & $+0.833$ & $(9.68,\,0.10691)$ & $(9.67,\,0.10719)$ & $14.83\,(0.069)$ & 0/916 \\
BE $w=24$ (303)  & 61 / 113 & 0.912 / 0.959 & 0.954 / 0.998 & $-0.668$ & $-0.901$ & $+0.863$ & $(9.07,\,0.13341)$ & $(9.06,\,0.13346)$ & $13.32\,(0.087)$ & 0/916 \\
FR $w=24$ (303)  & 61 / 114 & 0.913 / 0.960 & 0.954 / 0.998 & $-0.670$ & $-0.903$ & $+0.863$ & $(9.07,\,0.13333)$ & $(9.06,\,0.13338)$ & $13.37\,(0.086)$ & 0/916 \\
DE $w=24$ (303)  & 39 / 124 & 0.509 / 0.906 & 0.656 / 0.975 & $-0.646$ & $-0.886$ & $+0.880$ & $(8.95,\,0.12896)$ & $(8.94,\,0.12904)$ & $12.62\,(0.084)$ & 0/916 \\
PJM $w=96$ (231) & 31 / 110 & 0.664 / 0.989 & 0.829 / 0.999 & $-0.548$ & $-0.697$ & $+0.882$ & $(8.84,\,0.15821)$ & $(8.84,\,0.15820)$ & $11.41\,(0.110)$ & 0/916 \\
\bottomrule
\end{tabular}
\end{adjustbox}
\end{table}

\begin{table}[htbp]
\centering
\caption{\textbf{Certified $10^{-5}$-optimal 20-kernel MKL SDP minimization sharpens negative test-accuracy correlations across all 12 EPF comparisons.}
Every unconstrained linear-matrix-inequality solve ($g_{\epsilon,\mathrm{MKL}}$, $5{,}496$ solves) and every training-loss-constrained evaluation ($g_{\epsilon,\mathrm{MKL}}^{\mathrm{tr}}$, $5{,}496$ evaluations comprising $1{,}790$ binding Kelley solves enforcing $J_\lambda(\boldsymbol{\omega})\le 1.10\min_b J_\lambda(K_b)$ at $\lambda=10^{-2}$ and $3{,}706$ non-binding evaluations where the unconstrained LMI optimum already satisfied the constraint) converged across all $458$ configurations per task and both shifts $\epsilon_{\mathrm{num}}\in\{10^{-7},10^{-2}\}$ to relative primal-dual gap $\le 1.00\times 10^{-5}$.
Dual resid.\ reports the maximum dual inequality residual $\max_b(\langle Z,K_b+\epsilon I_N\rangle-1)_+$ of the explicit PSD dual certificate $Z\succeq 0$ for the unconstrained LMI solves (binding constrained Kelley lower bounds are certified by valid convex outer cuts); cuts med.\ (max) reports unconstrained LMI medians ($9\text{--}12$, max $112$; constrained medians span $9\text{--}13$, max $74$); shrinkage ratio reports the median of $g_{\epsilon,\mathrm{MKL}}/g_{\epsilon,\mathrm{fix}}$; SVR and KRR columns show Spearman $\rho$ with held-out test $R^2$ and top-quarter ($115/458$) retention of the 46 test top-decile entries (zero test winners retained across all 12 comparisons for every MKL row).}
\label{tab:supp_mkl_sdp}
\scriptsize
\setlength{\tabcolsep}{3.2pt}
\begin{adjustbox}{max width=\linewidth}
\begin{tabular}{llccccccccc}
\toprule
Task & $\epsilon_{\mathrm{num}}$ & Max gap & Dual resid. & Cuts med.\ (max) & Ratio & Bind /458 & MKL SVR $\rho$ (dec.) & MKL KRR $\rho$ (dec.) & Constr.\ SVR $\rho$ (dec.) & Constr.\ KRR $\rho$ (dec.) \\
\midrule
PJM $w=24$ & $10^{-7}$ & $9.97\times 10^{-6}$ & $6.97\times 10^{-14}$ & 9 (68)  & 0.058 & 54  & $-0.792$ (0/46) & $-0.849$ (0/46) & $-0.793$ (0/46) & $-0.849$ (0/46) \\
PJM $w=24$ & $10^{-2}$ & $9.98\times 10^{-6}$ & $2.25\times 10^{-13}$ & 11 (60) & 0.259 & 59  & $-0.784$ (0/46) & $-0.841$ (0/46) & $-0.785$ (0/46) & $-0.841$ (0/46) \\
NP $w=24$  & $10^{-7}$ & $9.99\times 10^{-6}$ & $9.06\times 10^{-14}$ & 9 (78)  & 0.074 & 106 & $-0.704$ (0/46) & $-0.288$ (0/46) & $-0.703$ (0/46) & $-0.289$ (0/46) \\
NP $w=24$  & $10^{-2}$ & $1.00\times 10^{-5}$ & $1.04\times 10^{-13}$ & 9 (80)  & 0.272 & 114 & $-0.693$ (0/46) & $-0.298$ (0/46) & $-0.693$ (0/46) & $-0.299$ (0/46) \\
BE $w=24$  & $10^{-7}$ & $1.00\times 10^{-5}$ & $6.51\times 10^{-14}$ & 10 (70) & 0.108 & 77  & $-0.626$ (0/46) & $-0.681$ (0/46) & $-0.626$ (0/46) & $-0.680$ (0/46) \\
BE $w=24$  & $10^{-2}$ & $9.97\times 10^{-6}$ & $5.37\times 10^{-14}$ & 11 (63) & 0.256 & 80  & $-0.621$ (0/46) & $-0.676$ (0/46) & $-0.620$ (0/46) & $-0.675$ (0/46) \\
FR $w=24$  & $10^{-7}$ & $9.99\times 10^{-6}$ & $3.07\times 10^{-13}$ & 10 (69) & 0.109 & 77  & $-0.626$ (0/46) & $-0.683$ (0/46) & $-0.625$ (0/46) & $-0.682$ (0/46) \\
FR $w=24$  & $10^{-2}$ & $9.98\times 10^{-6}$ & $1.13\times 10^{-13}$ & 11 (58) & 0.256 & 80  & $-0.619$ (0/46) & $-0.677$ (0/46) & $-0.618$ (0/46) & $-0.677$ (0/46) \\
DE $w=24$  & $10^{-7}$ & $1.00\times 10^{-5}$ & $3.07\times 10^{-13}$ & 12 (112)& 0.122 & 109 & $-0.758$ (0/46) & $-0.072$ (4/46) & $-0.758$ (0/46) & $-0.073$ (4/46) \\
DE $w=24$  & $10^{-2}$ & $9.98\times 10^{-6}$ & $2.12\times 10^{-13}$ & 12 (89) & 0.272 & 120 & $-0.754$ (0/46) & $-0.075$ (4/46) & $-0.753$ (0/46) & $-0.076$ (4/46) \\
PJM $w=96$ & $10^{-7}$ & $9.99\times 10^{-6}$ & $1.45\times 10^{-12}$ & 11 (93) & 0.102 & 457 & $-0.617$ (2/46) & $-0.156$ (1/46) & $-0.652$ (1/46) & $-0.250$ (3/46) \\
PJM $w=96$ & $10^{-2}$ & $9.99\times 10^{-6}$ & $1.45\times 10^{-13}$ & 11 (82) & 0.214 & 457 & $-0.621$ (2/46) & $-0.161$ (1/46) & $-0.665$ (1/46) & $-0.273$ (2/46) \\
\bottomrule
\end{tabular}
\end{adjustbox}
\end{table}

\begin{table}[htbp]
\centering
\caption{\textbf{Controlled PJM $w=24$ synthetic benchmarks isolate centered target-subspace energy $\tilde{\eta}_Y$ as the factor governing diagnostic sign.}
All benchmarks share the exact PJM $w=24$ input windows ($303$ training, $27$ validation, and $77$ test origins) and identical $458$ distinct active quantum kernels; synthetic targets are generated strictly inductively from training Gram matrices with zero validation or test leakage.
Top panel reports the matched flat library (\texttt{flat\_212}, $212$ configurations); bottom panel reports all 16 rows of the full heterogeneous library (\texttt{all\_458}, including $246$ time-aware maps).
Classical RBF $R^2$ is the matched flat $n=8$ reference (uncompressed full-window RBF spans $-1.354$ to $-0.072$ on quantum controls); diagnostic columns report Spearman $\rho$ with held-out test $R^2$, with an asterisk ($^\ast$) marking test-winner retention in the top-25\% shortlist.}
\label{tab:supp_synthetic_controls}
\scriptsize
\setlength{\tabcolsep}{3.0pt}
\begin{adjustbox}{max width=\linewidth}
\begin{tabular}{llcccccccc}
\toprule
Target benchmark ($\tilde{\eta}_Y$, flat $n=8$) & Regr. & RBF $R^2$ & Best Q $R^2$ & $g_{10^{-7}}$ & $g_{10^{-2}}$ & $g_{10^{-7},\mathrm{MKL}}$ & $g_{10^{-2},\mathrm{MKL}}$ & $\sqrt{s_{\mathrm C,\lambda}/s_{\mathrm Q,\lambda}}$ & $A_{\mathrm{reg}}$ \\
\midrule
\multicolumn{10}{l}{\emph{Matched flat library (\texttt{flat\_212}, 212 configurations, top-25\% shortlist = 53)}} \\
Real PJM prices ($0.909$) & SVR & $+0.640$ & $+0.763$ & $-0.509$ & $-0.565$ & $-0.850$ & $-0.852$ & $+0.632$ & $+0.836^\ast$ \\
Real PJM prices ($0.909$) & KRR & $+0.706$ & $+0.784$ & $-0.658$ & $-0.725$ & $-0.919$ & $-0.920$ & $+0.513$ & $+0.901^\ast$ \\
Classical $Y_{\mathrm{sig}}$ ($0.950$) & SVR & $+0.913$ & $+0.910$ & $-0.612$ & $-0.682$ & $-0.882$ & $-0.883$ & $+0.392$ & $+0.943^\ast$ \\
Classical $Y_{\mathrm{sig}}$ ($0.950$) & KRR & $+0.891$ & $+0.884$ & $-0.719$ & $-0.796$ & $-0.870$ & $-0.870$ & $+0.258$ & $+0.933^\ast$ \\
Q-IQP QK-RU6, clean ($0.336$) & SVR & $-0.133$ & $+0.993$ & $+0.430^\ast$ & $+0.323^\ast$ & $+0.097^\ast$ & $+0.087^\ast$ & $+0.581^\ast$ & $+0.545^\ast$ \\
Q-IQP QK-RU6, clean ($0.336$) & KRR & $-0.657$ & $+1.000$ & $+0.465^\ast$ & $+0.383^\ast$ & $+0.311^\ast$ & $+0.306^\ast$ & $+0.366^\ast$ & $+0.268^\ast$ \\
Q-IQP QK-RU6, SNR 10 ($0.320$) & SVR & $-0.151$ & $+0.868$ & $+0.396^\ast$ & $+0.290^\ast$ & $+0.226^\ast$ & $+0.220^\ast$ & $+0.418^\ast$ & $+0.357^\ast$ \\
Q-IQP QK-RU6, SNR 10 ($0.320$) & KRR & $-0.771$ & $+0.819$ & $+0.499^\ast$ & $+0.422^\ast$ & $+0.373^\ast$ & $+0.368^\ast$ & $+0.352^\ast$ & $+0.248^\ast$ \\
Q-IQP QK-RU6, SNR 3 ($0.298$) & SVR & $-0.194$ & $+0.653$ & $+0.411^\ast$ & $+0.332^\ast$ & $+0.317^\ast$ & $+0.312^\ast$ & $+0.369^\ast$ & $+0.274^\ast$ \\
Q-IQP QK-RU6, SNR 3 ($0.298$) & KRR & $-0.795$ & $+0.494$ & $+0.502^\ast$ & $+0.430^\ast$ & $+0.421^\ast$ & $+0.416^\ast$ & $+0.315^\ast$ & $+0.209^\ast$ \\
Q-PQK PQK-RU11, clean ($0.184$) & SVR & $-0.086$ & $+0.994$ & $+0.769^\ast$ & $+0.647^\ast$ & $+0.317^\ast$ & $+0.306^\ast$ & $+0.818^\ast$ & $+0.718^\ast$ \\
Q-PQK PQK-RU11, clean ($0.184$) & KRR & $-0.204$ & $+0.990$ & $+0.293^\ast$ & $+0.147^\ast$ & $+0.093^\ast$ & $+0.088^\ast$ & $+0.411^\ast$ & $+0.247^\ast$ \\
Q-PQK PQK-RU11, SNR 10 ($0.182$) & SVR & $-0.070$ & $+0.882$ & $+0.751^\ast$ & $+0.622^\ast$ & $+0.284^\ast$ & $+0.272^\ast$ & $+0.819^\ast$ & $+0.712^\ast$ \\
Q-PQK PQK-RU11, SNR 10 ($0.182$) & KRR & $-0.195$ & $+0.842$ & $+0.301^\ast$ & $+0.145^\ast$ & $+0.097^\ast$ & $+0.092^\ast$ & $+0.399^\ast$ & $+0.230^\ast$ \\
Q-PQK PQK-RU11, SNR 3 ($0.185$) & SVR & $-0.058$ & $+0.693$ & $+0.709^\ast$ & $+0.568^\ast$ & $+0.227^\ast$ & $+0.215^\ast$ & $+0.801^\ast$ & $+0.698^\ast$ \\
Q-PQK PQK-RU11, SNR 3 ($0.185$) & KRR & $-0.209$ & $+0.584$ & $+0.280^\ast$ & $+0.125^\ast$ & $+0.145^\ast$ & $+0.141^\ast$ & $+0.309^\ast$ & $+0.152^\ast$ \\
\midrule
\multicolumn{10}{l}{\emph{Full heterogeneous library (\texttt{all\_458}, 458 configurations including 246 time-aware maps, top-25\% shortlist = 115)}} \\
Real PJM prices ($0.909$) & SVR & $+0.640$ & $+0.763$ & $-0.014$ & $-0.701$ & $-0.792$ & $-0.784$ & $+0.727^\ast$ & $+0.939^\ast$ \\
Real PJM prices ($0.909$) & KRR & $+0.706$ & $+0.784$ & $-0.065$ & $-0.769$ & $-0.849$ & $-0.841$ & $+0.732$ & $+0.955^\ast$ \\
Classical $Y_{\mathrm{sig}}$ ($0.950$) & SVR & $+0.913$ & $+0.910$ & $-0.060$ & $-0.700$ & $-0.777$ & $-0.768$ & $+0.480$ & $+0.972^\ast$ \\
Classical $Y_{\mathrm{sig}}$ ($0.950$) & KRR & $+0.891$ & $+0.884$ & $-0.071$ & $-0.760$ & $-0.827$ & $-0.820$ & $+0.510$ & $+0.967^\ast$ \\
Q-IQP QK-RU6, clean ($0.336$) & SVR & $-0.133$ & $+0.993$ & $+0.228^\ast$ & $-0.345^\ast$ & $-0.469$ & $-0.464$ & $+0.486^\ast$ & $+0.436^\ast$ \\
Q-IQP QK-RU6, clean ($0.336$) & KRR & $-0.657$ & $+1.000$ & $+0.288^\ast$ & $-0.162^\ast$ & $-0.253$ & $-0.257$ & $+0.589^\ast$ & $+0.553^\ast$ \\
Q-IQP QK-RU6, SNR 10 ($0.320$) & SVR & $-0.151$ & $+0.868$ & $+0.203^\ast$ & $-0.294^\ast$ & $-0.363$ & $-0.360$ & $+0.443^\ast$ & $+0.421^\ast$ \\
Q-IQP QK-RU6, SNR 10 ($0.320$) & KRR & $-0.771$ & $+0.819$ & $+0.237^\ast$ & $-0.044^\ast$ & $-0.126$ & $-0.133$ & $+0.651^\ast$ & $+0.628^\ast$ \\
Q-IQP QK-RU6, SNR 3 ($0.298$) & SVR & $-0.194$ & $+0.653$ & $+0.230^\ast$ & $-0.197^\ast$ & $-0.254$ & $-0.254$ & $+0.480$ & $+0.473^\ast$ \\
Q-IQP QK-RU6, SNR 3 ($0.298$) & KRR & $-0.795$ & $+0.494$ & $+0.176^\ast$ & $+0.073^\ast$ & $+0.004$ & $-0.007$ & $+0.742$ & $+0.696^\ast$ \\
Q-PQK PQK-RU11, clean ($0.184$) & SVR & $-0.086$ & $+0.994$ & $+0.433^\ast$ & $-0.285^\ast$ & $-0.434^\ast$ & $-0.429^\ast$ & $+0.154^\ast$ & $+0.092^\ast$ \\
Q-PQK PQK-RU11, clean ($0.184$) & KRR & $-0.204$ & $+0.990$ & $+0.204^\ast$ & $-0.570^\ast$ & $-0.639^\ast$ & $-0.630^\ast$ & $-0.004^\ast$ & $-0.074^\ast$ \\
Q-PQK PQK-RU11, SNR 10 ($0.182$) & SVR & $-0.070$ & $+0.882$ & $+0.406^\ast$ & $-0.327^\ast$ & $-0.475^\ast$ & $-0.469^\ast$ & $+0.082^\ast$ & $+0.023^\ast$ \\
Q-PQK PQK-RU11, SNR 10 ($0.182$) & KRR & $-0.195$ & $+0.842$ & $+0.210^\ast$ & $-0.560^\ast$ & $-0.631^\ast$ & $-0.623^\ast$ & $0.000^\ast$ & $-0.068^\ast$ \\
Q-PQK PQK-RU11, SNR 3 ($0.185$) & SVR & $-0.058$ & $+0.693$ & $+0.387^\ast$ & $-0.360^\ast$ & $-0.506^\ast$ & $-0.499^\ast$ & $+0.030^\ast$ & $-0.020^\ast$ \\
Q-PQK PQK-RU11, SNR 3 ($0.185$) & KRR & $-0.209$ & $+0.584$ & $+0.200^\ast$ & $-0.520^\ast$ & $-0.576^\ast$ & $-0.570^\ast$ & $+0.127^\ast$ & $+0.064^\ast$ \\
\bottomrule
\end{tabular}
\end{adjustbox}
\end{table}
\clearpage
\paragraph{AI use disclosure.}
A manuscript-wide disclosure of AI assistance across the simulation, theoretical verification, figure generation, and manuscript preparation workflows appears in the Methods section of the Main Text.

\renewcommand{\refname}{Supplementary References}

\end{document}